\documentclass[aps,prb,twocolumn,superscriptaddress,floatfix,longbibliography]{revtex4-2}

\usepackage{amsmath,amssymb}
\usepackage{bm}
\usepackage{graphicx}
\usepackage{booktabs}
\usepackage{array}
\newcolumntype{L}[1]{>{\raggedright\arraybackslash}p{#1}}
\usepackage{xcolor}
\usepackage{siunitx}
\usepackage[colorlinks=true,allcolors=blue]{hyperref}

\newcommand{\dpar}{d_{\parallel}}
\newcommand{\dperp}{d_{\perp}}
\newcommand{\Sz}{\hat{S}_z}
\newcommand{\Sx}{\hat{S}_x}
\newcommand{\Sy}{\hat{S}_y}
\newcommand{\Evec}{\bm{\mathcal{E}}}
\newcommand{\etaV}{\eta_V}
\newcommand{\etaf}{\eta_f}
\newcommand{\etaB}{\eta_B}
\newcommand{\VpMuM}{\mathrm{V}/\mu\mathrm{m}}
\newcommand{\dS}{d_{\text{Stark}}}

\makeatletter
\def\toclevel@suppsection{10}% contents entry of a Supplementary section only, no extra PDF bookmark
\providecommand\scitation[1]{}
\DeclareRobustCommand{\scite}[1]{%
  \if@filesw\immediate\write\@auxout{\string\scitation{#1}}\fi
  \begingroup\@fileswfalse
  [\def\scite@sep{}\@for\scite@key:=#1\do{\scite@sep S\citenum{S:\scite@key}\def\scite@sep{, }}]%
  \endgroup}
\makeatother
\newcommand{\suppsec}[1]{\section{#1}\addcontentsline{toc}{suppsection}{\protect\numberline{\thesection}#1}}

\begin{document}

\title{A genetically encoded quantum voltage sensor based on a fluorescent-protein spin qubit}

\author{Vishvendra S. Poonia}
\email[Email: ]{vishvendra@ece.iitr.ac.in}
\affiliation{Department of Electronics and Communication Engineering, Indian Institute of Technology Roorkee, Uttarakhand -- 247667, India}

\date{\today}

\begin{abstract}
The transmembrane potential is a primary state variable of living cells. It governs excitability in neurons and cardiac muscle, regulates proliferation in non-excitable cells, and drives ATP synthesis in mitochondria. No established technique measures it on an absolute scale, at a molecularly defined position and without perturbing the cell. Patch electrodes are accurate but invasive and report one cell at a time. Optical indicators image a whole field of view, yet they encode voltage in fluorescence intensity, so their reading also depends on expression level, illumination and photobleaching. We propose a sensor that reports the membrane potential as a spin resonance frequency  where the sensing element is the photoexcited triplet of a fluorescent protein, recently shown to work as an optically addressable spin qubit that can be genetically encoded [Feder \textit{et al.}, Nature \textbf{645}, 73 (2025)]. The transmembrane field shifts the zero-field splitting of this triplet through the Stark effect, and the shift is read out by optically detected magnetic resonance. A frequency is an absolute quantity, so this readout is insensitive to the intensity artifacts that limit present voltage imaging. Exact diagonalization of the spin-1 Stark Hamiltonian shows that the first-order response is odd under inversion of the molecular frame, so it vanishes for any ensemble without polar order, however well that ensemble is aligned. A sum-over-states estimate based on the \SI{1.36}{eV} gap to the second triplet places the Stark coefficient between 0.03 and \SI{0.5}{MHz} per $\VpMuM$, and the measured resonance width gives a consistent upper bound. A Poisson--Boltzmann calculation shows that a docked barrel excludes ions and admits several times more field than one-dimensional screening predicts, yet its chromophore still sees only $10^{-3}$ to $10^{-1}$ of the core field. The optical cycling manifold can supply up to $1/\Phi_{\rm ISC}\approx333$ photons per measurement cycle, more than a nitrogen-vacancy center. Therefore, photon supply is not the limit here. Photostability is the limit as every initialization by intersystem crossing would cost about $\Phi_{\rm fl}/\Phi_{\rm ISC}$ photons and a singlet-cycling readout can turn that into readable signal. At the central coefficient, for an oriented and embedded construct, one action potential is resolved in a single snapshot from a pixel \SI{0.55}{\micro m} across, falling to \SI{0.15}{\micro m} at the top of the estimated range which is well below the diffraction limit. Continuous recording is photon intensive. A pixel \SI{17}{\micro m} across supports about one second at single-action-potential sensitivity, and a \SI{1}{mV} reading of the resting potential needs a pixel about \SI{18}{\micro m} across. Narrowing the resonance to its room-temperature lifetime limit shrinks every pixel by about 27. The proposed sensor is therefore not a faster spike detector than a genetically encoded voltage indicator. It is a route to calibrated voltage imaging from a genetically targeted position, best suited to resting potentials, slow shifts and organelle membranes. %We identify design rules and propose five experiments, two of which measure the Stark coefficient without orientational order or a membrane.
\end{abstract}

\maketitle

\section{Introduction}

%\subsection{The measurement problem}

Every living cell maintains an electrical potential difference across its plasma membrane. This potential is set by the transmembrane gradients of ion concentration and by the selective permeability of the membrane to those ions. In neurons and in cardiac muscle its time course is itself the physiological signal and electrophysiology was developed to measure it. In non-excitable cells the resting potential varies more slowly but is equally significant, and it has been tied to proliferation, differentiation and cell fate~\cite{LazzariDean2021}. Organelles hold their own potentials. The inner mitochondrial membrane of a cultured rat cortical neuron sustains about \SI{140}{mV} at rest, and this potential is regulated over a range of tens of millivolts as the demand for ATP changes~\cite{Gerencser2012}. It drives ATP synthesis and reports the metabolic state of the cell~\cite{Zorova2018}. A useful method would read these potentials in absolute units and at the position of a chosen protein, without disturbing the cell. Such a method would serve neuroscience, cardiac physiology and cell biology alike.

No existing method satisfies all of these requirements simultaneously. The patch electrode is accurate and fast, but it is mechanically invasive, it reports one cell or one site at a time, and it is hard to apply to small processes and to organelles (see Ref.~\cite{Peterka2011} for a review). Optical indicators avoid these problems. Voltage-sensitive dyes and genetically encoded voltage indicators (GEVIs) report the potential as a change in fluorescence, and the best of them resolve single action potentials in single trials~\cite{Jin2012,StPierre2014}. However, the trade-off is that brightness is not an absolute scale. The number of photons that reach the detector depends on how much indicator is present, on the illumination, on the focus, on the local background and on how much of the indicator has already bleached. An indicator therefore reports a change in voltage well and the value of the voltage poorly~\cite{LazzariDean2021}.

This limitation is well recognized and several approaches have been developed to overcome it. If the readout is made into a lifetime or into the shape of a time-domain response, it no longer depends on the number of molecules. Rhodopsin-based reporters read in the time domain give absolute voltage with a reported accuracy near \SI{10}{mV}, obtained by averaging several repeated measurements of about two seconds each~\cite{Hou2014}. Two-photon lifetime imaging of voltage indicating proteins gives absolute voltage independent of expression level and illumination~\cite{Brinks2015}, and fluorescence lifetime imaging of a photoinduced electron transfer indicator reaches a similar accuracy~\cite{LazzariDean2019,LazzariDean2021}. For mitochondria, absolute values in millivolts require a quantitative model of how the probe distributes between compartments~\cite{Gerencser2012}. The lesson from this body of work is therefore clear. Absolute voltage imaging becomes possible when the observable is something other than the number of photons.

\subsection{Quantum Sensing: Spin resonance frequency as an observable}

Quantum sensing offers an observable of exactly this kind. In magnetic resonance, the measured quantity is a frequency. A frequency does not change when the illumination drifts or when half the emitters bleach, because those effects change how long the measurement takes and not where the resonance sits. Ensembles of nitrogen-vacancy (NV) centers in diamond use this property to image magnetic fields over a wide field of view with calibrated accuracy~\cite{Barry2020,Levine2019}, and they have detected the magnetic signature of action potentials from single neurons~\cite{Barry2016,Degen2017}. A nanodiamond inside a cell has measured temperature in the same way~\cite{Kucsko2013}.

However, there are geometric limitation of these demonstrations for voltage sensing. The transmembrane field exists only inside the membrane and within a nanometer or two of it. A diamond chip or a nanodiamond sits outside that region, and no amount of sensitivity moves it inside. A sensor for membrane potential has to be built from something that the cell itself can place in the membrane. Semiconductor nanoparticles answer the same geometric problem from the other direction. Quantum dots and nanorods respond to the membrane field through the quantum-confined Stark effect~\cite{BarElli2018,Kuo2018}, design rules for placing them in a membrane have been worked out~\cite{ParkWeiss2017}, and nanosensors that insert themselves into lipid membranes with a defined orientation have been developed~\cite{Park2018}. They are not genetically encoded, so they cannot be targeted by the cell itself.

\subsection{The fluorescent-protein spin qubit}

Feder \textit{et al.} have now demonstrated an optically addressable spin qubit that is genetically encoded in enhanced yellow fluorescent protein (EYFP)~\cite{Feder2025}. The qubit is the photoexcited spin triplet of the protein chromophore, so it belongs to the class of photoexcited molecular triplets that are now being studied as quantum sensors at room temperature~\cite{Mena2024}. Intersystem crossing (ISC) from the singlet manifold initializes the triplet. Readout uses optically activated delayed fluorescence (OADF). A \SI{912}{nm} pulse lifts the metastable triplet to a higher triplet, and spin-dependent reverse intersystem crossing (RISC) returns the population to the emissive singlet manifold, so the delayed fluorescence carries the spin state~\cite{Feder2025}. Coherent control has been shown at liquid-nitrogen temperature. Optically detected magnetic resonance (ODMR) has been shown at room temperature in bacterial cells, with a contrast of up to \SI{8}{\percent}~\cite{Feder2025}.

This platform is genetically encoded, which is what the aforementioned geometric problem demands. The protein can be targeted to a compartment, fused to a protein of interest and modified by protein engineering. Its chromophore sits near the center of a $\beta$-barrel about \SI{2.4}{nm} across~\cite{Ormo1996}, so the spin can be placed within a few nanometers of a chosen molecular target. The qubit therefore brings the frequency observable of magnetic resonance to a position that only a genetically encoded molecule can reach.

A second genetically encoded spin sensor has since been demonstrated. Abrahams \textit{et al.} engineered magneto-sensitive fluorescent proteins by directed evolution and observed room-temperature ODMR in living cells, which they attribute to a spin-correlated radical pair in a LOV domain rather than to a triplet~\cite{Abrahams2026}. Genetically encoded spin sensing is therefore no longer unique to the FPSQ. The two platforms differ in the physics of the sensing state, and a zero-field-splitting shift gives direct access to a local electric field in a way that a radical-pair yield does not. A relaxometry proposal built on the same EYFP triplet has also been put forward~\cite{Raghuvanshi2026}.

\subsection{The proposed sensor}

\begin{figure*}[!t]
\centering
\includegraphics[width=\textwidth]{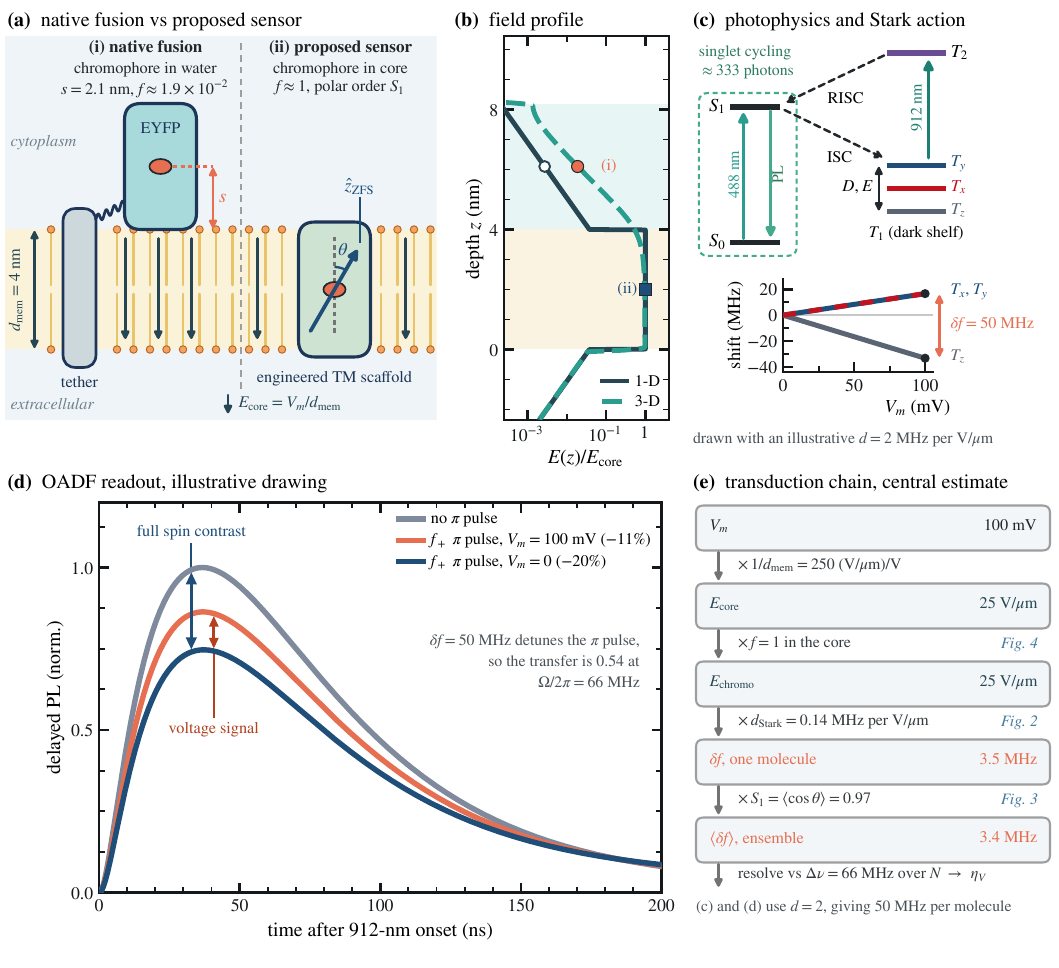}
\caption{\label{fig:concept}Sensor concept, Stark action, readout and transduction chain. (a)~Native fusion (i) and proposed sensor (ii). The potential $V_m$ gives the core field $\mathcal{E}_{\text{core}}=V_m/d_{\text{mem}}$ of \SI{25}{\VpMuM} at \SI{100}{mV}. In (i) the chromophore sits at a standoff $s$ from the core and in (ii) it sits in the core, and the ZFS axis makes the angle $\theta$ with the membrane normal. (b)~Normal field in units of the core field versus position $z$, from the one-dimensional model (1-D) and from the axisymmetric Poisson--Boltzmann solution on the barrel axis (3-D). Yellow marks the membrane core and blue marks the extent of the barrel. The square marks the chromophore of (ii), and the circles mark that of (i) in the 3-D (filled) and 1-D (open) models. (c)~Photophysics. Singlet cycling emits at most $1/\Phi_{\text{ISC}}\approx333$ photons before intersystem crossing (ISC) shelves the molecule in $T_1$, and a \SI{912}{nm} pulse returns it by reverse intersystem crossing (RISC) through $T_2$. The inset gives the exact sublevel shifts for an illustrative coefficient of \SI{2}{MHz} per $\VpMuM$. (d)~Model delayed-fluorescence transient without a microwave pulse (grey) and with a $\pi$ pulse on $f_+$ at $V_m=0$ (blue) and at \SI{100}{mV} (orange), drawn with the same illustrative coefficient. The shift detunes the pulse, so the transfer falls to 0.54 at a Rabi frequency of \SI{66}{MHz}. The double arrows mark the full spin contrast and the voltage signal. (e)~Transduction chain at the central coefficient of \SI{0.14}{MHz} per $\VpMuM$.}
\end{figure*}

We propose to use this spin qubit as a voltage sensor in the following way. The transmembrane potential $V_m$ produces an electric field inside the hydrophobic core of the membrane. For \SI{100}{mV} across a core \SI{4}{nm} thick the field is \SI{25}{\VpMuM}, which is \SI{2.5e7}{V/m}. This is the field that voltage-sensitive dyes and voltage-gated channels respond to. If the chromophore sits in this field, the field mixes the triplet states slightly and shifts the zero-field splitting (ZFS) of the triplet. The shift appears as a displacement of the ODMR line. Reading the line position therefore reads the membrane potential, and it reads it as a frequency. Figure~\ref{fig:concept} shows the geometry, the Stark action on the spin sublevels, the readout and the complete transduction chain.

Three key properties emerge from this design. The readout is insensitive to intensity artifacts because the measured quantity is a line position. The sensing element can be placed by the cell itself because the sensor is a protein. The signal comes from a volume of a few cubic nanometers around the chromophore because the field that drives it exists only there. The combination is what makes the proposal worth examining. The rest of this paper examines this quantitatively.

To our knowledge, and within the literature that we were able to search, no earlier work proposes or demonstrates the sensing of membrane voltage through the Stark shift of the zero-field splitting of a fluorescent-protein triplet. The sensitivity of a molecular triplet to an applied electric field has been studied in other systems~\cite{Sheng1975,Fontana2025}, and this supports the physical premise of the proposal. Section~\ref{sec:estimate} returns to it.

\subsection{Stark susceptibility of the ZFS}

The feasibility of the proposal is dependent on one quantity that has not been measured for this system, namely the Stark susceptibility of the FPSQ triplet ZFS. The NV center provides the natural reference. Its ground-state spin shifts by \SI{0.17}{MHz} per $\VpMuM$ for transverse fields and by \SI{3.5e-3}{MHz} per $\VpMuM$ for axial fields~\cite{VanOort1990,Dolde2011,Doherty2012}. Its optical transition responds far more strongly~\cite{Tamarat2006}, but that is an orbital Stark effect of a degenerate excited state and it should not be confused with the response of a spin.

The protein chromophore also has a large optical dipole change. Electronic Stark spectroscopy on wild-type GFP and its S65T mutant gives a change in dipole moment of order several debye for the chromophore absorption bands at \SI{77}{K}~\cite{Bublitz1998}. Values from that work are reported as the local-field-scaled product $f\lvert\Delta\mu\rvert$, so the bare molecular dipole depends on the local-field factor that is assumed. An analysis of one- and two-photon absorption gives a change in dipole moment of order one to a few debye for the anionic chromophore of citrine and EGFP~\cite{Drobizhev2015}. Electrochromic voltage dyes work because of dipole changes of this kind~\cite{Loew1978,Fromherz2008}. A large optical $\Delta\mu$ does not imply a large spin Stark coefficient, however. The ZFS comes from the magnetic dipolar coupling of two electrons, and a field changes it only by mixing other triplet states into the lowest one. Section~\ref{sec:estimate} estimates the coefficient from that mechanism and then checks the estimate against the measured linewidth. Everywhere else in the paper the coefficient is a swept parameter, so that any measured value can be read off the figures.

%\subsection{What this paper proposes}

We present the voltage sensor proposal together with the supporting analysis. The analysis works at the level of an effective Hamiltonian with parameters reported in the literature. Analytic expressions are used where they were established, and the $3\times3$ spin Hamiltonian is diagonalized where the expressions do not exist. The paper is organized as follows.

Section~\ref{sec:ham} formulates the spin-1 Stark Hamiltonian, gives its eigenfrequencies in closed form, and derives the symmetry restrictions on the linear coupling for a chromophore that is nearly planar. Section~\ref{sec:estimate} estimates the triplet Stark coefficient and bounds it with the linewidth. Section~\ref{sec:orient} shows that the first-order response needs polar orientational order and proposes an electric-field spin echo that measures the coefficient even in a disordered sample. Section~\ref{sec:electro} computes the field at the chromophore from a one-dimensional model and from an axisymmetric Poisson--Boltzmann model that includes the ion exclusion of a docked barrel. Sections~\ref{sec:sens} to \ref{sec:N} bound the readout, first by the number of photons that the optical cycling manifold can emit per cycle and then by photostability, and convert the result into the ensemble size and the pixel size that a measurement needs. Section~\ref{sec:results} shows how many qubits each readout tier needs as a function of the Stark coefficient, works out what the sensor would deliver as a voltage imager, and examines the resonance linewidth as the strongest remaining lever. Section~\ref{sec:discussion} treats the systematic errors of the modality, compares it with dyes and GEVIs, and distils design rules and experimental tests.

\subsection{Key Observations}

Some of the important conclusions hold for any value of the Stark coefficient. The symmetry requirement is one of them. The first-order shift is odd under inversion of the molecular frame, so an ensemble without polar order gives no first-order signal no matter how well it is aligned and no matter how large the coefficient is. The electrostatic hierarchy is another. A chromophore that stays outside the membrane core sees only a small fraction of the field, and the three-dimensional calculation improves this fraction by a factor of a few and not by the two decades that would make embedding unnecessary. The photon-yield result is a third. The chromophore can emit more photons per measurement cycle than an NV center, so the modality is not short of photons, and photostability sets the floor instead.

The conclusions that depend on the coefficient are largely reported in the figures. At the central estimate of \SI{0.14}{MHz} per $\VpMuM$, with the chromophore in the core and with full polar order, a single action potential is resolved in one snapshot from a pixel \SI{0.55}{\micro m} across, and one second of continuous recording at the same sensitivity needs a pixel about \SI{17}{\micro m} across. These two numbers summarize what kind of instrument the proposal leads to. Its spatial resolution in a single snapshot is good and approaches the diffraction limit, while the finite number of photons each molecule can emit before bleaching is consumed by continuous recording. The sensor is therefore not a faster action-potential detector than a GEVI. Its value lies in calibrated measurement of resting potentials, slow shifts and organelle potentials from a genetically targeted position, which is a measurement that current methods do not make well. Table~\ref{tab:claims} lists these and the other main claims and states how each is known.

\begin{table*}[!t]
\caption{\label{tab:claims}Claims of this paper and how each is known. ``Derived'' means obtained analytically or by exact diagonalization within the stated model. ``Computed'' means obtained by numerical solution of a given model. ``Estimated'' means obtained from the assumptions that have not been yet tested for this chromophore. ``To be tested'' means that the claim awaits experiment.}
\begin{ruledtabular}
\begin{tabular}{p{0.50\textwidth}p{0.13\textwidth}p{0.29\textwidth}}
Claim & Status & Where \\
\colrule
The first-order Stark response of the ZFS is odd under inversion of the molecular frame, so an ensemble needs polar order $S_1=\langle\cos\theta\rangle$ and alignment alone does not suffice & Derived & Sec.~\ref{sec:orient}, Supplementary Sec.~\ref{sec:general} \\
For a planar chromophore a field along the molecular normal gives no first-order shift & Derived & Supplementary Sec.~\ref{sec:general} \\
The triplet Stark coefficient lies between 0.03 and \SI{0.5}{MHz} per $\VpMuM$, with \SI{0.14}{MHz} per $\VpMuM$ as the central value & Estimated & Sec.~\ref{sec:estimate}, with Ref.~\cite{Fontana2025} as a measured benchmark for another triplet \\
A docked chromophore sees $10^{-3}$ to $10^{-1}$ of the core field, and a three-dimensional model admits several times more field than one-dimensional screening & Computed & Sec.~\ref{sec:electro}, Fig.~\ref{fig:screen} \\
The optical cycling manifold can supply up to about 333 photons per cycle, so photon supply is not the limit, and photostability is & Estimated & Sec.~\ref{sec:photon} \\
At the central coefficient an oriented and embedded construct resolves one action potential in a \SI{1}{s} record with about $3\times10^{6}$ molecules, which is a pixel of about \SI{17}{\micro m}, for an assumed budget of $10^{4}$ photons per molecule & Estimated (projection) & Secs.~\ref{sec:N} and \ref{sec:results} \\
The sensor is not a faster spike detector than a genetically encoded voltage indicator & Follows from the estimates above & Secs.~\ref{sec:imaging} and \ref{sec:discussion} \\
The Stark coefficient, the photon budget and the burst statistics of the readout & To be tested & Sec.~\ref{sec:predictions}, Supplementary Sec.~\ref{sec:fano} \\
\end{tabular}
\end{ruledtabular}
\end{table*}

\section{Model and methods}
\label{sec:model}

\subsection{Spin Hamiltonian and Stark coupling}
\label{sec:ham}

The sensing degree of freedom is the lowest photoexcited triplet ($S=1$) of the chromophore. In the principal-axis frame of the ZFS tensor the spin Hamiltonian is
\begin{equation}
\hat{H}_0 = D\!\left(\Sz^2-\tfrac{2}{3}\right) + E\!\left(\Sx^2-\Sy^2\right) + \gamma_e\,\bm{B}\!\cdot\!\hat{\bm{S}},
\label{eq:H0}
\end{equation}
with $\gamma_e=\SI{28.025}{GHz/T}$. We set $\hbar=1$ and quote all frequencies as ordinary frequencies. For the FPSQ, $D=\SI{2.356(4)}{GHz}$ and $E=\SI{0.458(3)}{GHz}$~\cite{Feder2025}. At zero magnetic field the eigenstates are the nonmagnetic sublevels
\begin{align}
\lvert T_x\rangle &= \tfrac{1}{\sqrt2}(\lvert+1\rangle-\lvert-1\rangle), & \varepsilon_x &= \tfrac{D}{3}-E,\\
\lvert T_y\rangle &= \tfrac{1}{\sqrt2}(\lvert+1\rangle+\lvert-1\rangle), & \varepsilon_y &= \tfrac{D}{3}+E,\\
\lvert T_z\rangle &= \lvert0\rangle, & \varepsilon_z &= -\tfrac{2D}{3}.
\end{align}
The zero-field lines are therefore $f_+=D+E=\SI{2.814}{GHz}$ between $T_z$ and $T_y$, $f_-=D-E=\SI{1.898}{GHz}$ between $T_z$ and $T_x$, and $2E=\SI{0.916}{GHz}$ between $T_x$ and $T_y$. The names $T_x$ and $T_y$ depend on how the in-plane axes are labeled. Feder \textit{et al.} call the \SI{2.815}{GHz} line the $T_x\leftrightarrow T_z$ transition~\cite{Feder2025}, which is the same line under the opposite labeling. We therefore refer to each line by its frequency. The upper line $f_+$ has the larger contrast, up to \SI{20}{\percent} at \SI{80}{K} against \SI{10}{\percent} for the lower line~\cite{Feder2025}.

The three zero-field sublevels carry no magnetic moment, so a magnetic field shifts the lines only at second order, by about $(\gamma_eB)^2/2E$. In the geomagnetic field this is about \SI{2}{kHz}, which corresponds to about \SI{60}{\micro V} at the central Stark coefficient. A voltage sensor operated at zero field is therefore insensitive to magnetic noise to first order, in the same way as the clock transitions used for electric control of molecular spins~\cite{Liu2021}. This is a practical advantage for a sensor that has to work next to a microscope and inside a living preparation.

An electric field $\Evec$, expressed in the molecular frame, enters through the tensor form established for the NV center~\cite{VanOort1990,Doherty2012,Doherty2013},
\begin{equation}
\begin{split}
\hat{H}_S = {}& \dpar\,\mathcal{E}_z\!\left(\Sz^2-\tfrac{2}{3}\right)\\
&+ \dperp\!\left[\mathcal{E}_x(\Sx^2-\Sy^2)+\mathcal{E}_y(\Sx\Sy+\Sy\Sx)\right],
\end{split}
\label{eq:HS}
\end{equation}
where $\dpar$ and $\dperp$ are the axial and transverse susceptibilities. At zero magnetic field the eigenfrequencies of $\hat H_0+\hat H_S$ follow exactly (Supplementary Sec.~\ref{sec:stark}),
\begin{equation}
f_\pm = D+\dpar\mathcal{E}_z \pm \sqrt{(E+\dperp\mathcal{E}_x)^2+(\dperp\mathcal{E}_y)^2}.
\label{eq:exact}
\end{equation}
An axial field changes $D$ and moves both lines by the same amount,
\begin{equation}
\delta f_\pm^{\text{(axial)}} = +\,\dpar\,\mathcal{E}_z .
\label{eq:axial}
\end{equation}
This is a common-mode response. A transverse field along $x$ adds to $E$ and moves the two lines in opposite directions,
\begin{equation}
\delta f_\pm^{\text{(trans},x)} = \pm\,\dperp\,\mathcal{E}_x .
\label{eq:transx}
\end{equation}
A field along $y$ adds in quadrature and gives only a second-order shift, $\delta f_\pm\approx\pm(\dperp\mathcal{E}_y)^2/2E$. The centroid $(f_++f_-)/2=D+\dpar\mathcal{E}_z$ is exactly linear in $\mathcal{E}_z$ and does not depend on the transverse field. Figure~\ref{fig:stark} shows the exact response for $\dpar=\dperp=\SI{1}{MHz}$ per $\VpMuM$. The two channels are not interchangeable in practice. The common-mode channel carries the axial response, and the differential channel rejects any perturbation that shifts $D$ alone, which is what makes it the preferred readout in Sec.~\ref{sec:systematics}.

\paragraph*{General linear coupling and the symmetry of a planar chromophore.} Equation~\eqref{eq:HS} is the form allowed by $C_{3v}$ symmetry. The protein chromophore has no such symmetry, so the general case has to be checked. Its most general linear coupling is $\delta D_{ij}=\sum_kR_{ijk}\mathcal{E}_k$, where $R$ is symmetric and traceless in $ij$ and has 15 independent components. To first order only the two diagonal ZFS parameters change. We write $\delta D=\bm a\cdot\Evec$ and $\delta E=\bm b\cdot\Evec$. The off-diagonal components rotate the principal axes and enter only at second order (Supplementary Sec.~\ref{sec:general}). The first-order line shifts are then
\begin{equation}
\delta f_\pm=(\bm a\pm\bm b)\cdot\Evec ,
\label{eq:general}
\end{equation}
and Eqs.~\eqref{eq:axial} and \eqref{eq:transx} are the special case $\bm a=\dpar\hat z$ and $\bm b=\dperp\hat x$.

The near planarity of the $\pi$-conjugated chromophore restricts the vectors $\bm a$ and $\bm b$. For a planar molecule the molecular plane is a mirror plane, and one principal axis of the ZFS tensor is normal to it. For $\pi\pi^*$ triplets this normal is usually the unique axis $Z$. Reflection in the plane reverses the out-of-plane component of the polar vector $\Evec$ and leaves its in-plane components unchanged. The spin is an axial vector. Under the same reflection it transforms like a twofold rotation about the normal, which leaves $\hat S_Z^2$, $\hat S_X^2-\hat S_Y^2$ and $\hat S_X\hat S_Y+\hat S_Y\hat S_X$ unchanged. Invariance of the Hamiltonian then requires $a_Z=b_Z=0$. A field normal to the chromophore plane produces no first-order shift, and the first-order response comes from fields in the plane, which can change both $D$ and $E$. The protein breaks the mirror symmetry only weakly, so the out-of-plane response should be small and not strictly zero. This is a design constraint and not a curiosity, because it fixes how the chromophore plane should be oriented with respect to the membrane (design rule DR2).

The figures use the NV form of Eq.~\eqref{eq:HS}. Our conclusions depend only on the magnitude of the projected vector defined in Eq.~\eqref{eq:ensemble_general} and on the odd parity of Eq.~\eqref{eq:general}, which holds for any coupling.

\subsection{Estimate of the triplet Stark coefficient}
\label{sec:estimate}

The ZFS of an organic triplet comes mainly from the magnetic dipolar coupling of the two unpaired electrons. This coupling is a two-electron operator $\hat H_{ss}$ evaluated on the spatial wave function of the triplet. A field changes the ZFS only by mixing other triplets $\lvert T_n\rangle$ into $\lvert T_1\rangle$. To first order in the field,
\begin{equation}
\frac{dD}{d\mathcal{E}}\simeq 2\sum_{n\neq1}\frac{\langle T_1\rvert\hat{\bm\mu}\cdot\hat{\bm e}\lvert T_n\rangle\,\langle T_n\rvert\hat H_{ss}^{(D)}\lvert T_1\rangle}{E_n-E_1},
\label{eq:sos}
\end{equation}
where $\hat{\bm e}$ is the field direction. The numerator contains the transition dipole between $T_1$ and $T_n$ and the off-diagonal element of the spin--spin operator. The permanent dipole of $T_1$ does not enter. This is the reason why the large optical $\Delta\mu$ of the chromophore cannot be carried over to the spin.

The OADF readout fixes the leading term of Eq.~\eqref{eq:sos}. The \SI{912}{nm} pump drives the $T_1\to T_2$ transition~\cite{Feder2025}, so the nearest triplet lies $\Delta E_{12}=\SI{1.36}{eV}$ above $T_1$ and is coupled to it by an allowed optical transition. Let $\lvert\mu_{12}\rvert$ be its transition dipole and let $x\equiv\lvert D_{12}\rvert/D\lesssim1$. The $T_2$ term then gives the fractional response $\beta\equiv D^{-1}dD/d\mathcal{E}\approx2x\lvert\mu_{12}\rvert/\Delta E_{12}$, which is $\beta\approx\SI{3.1e-5}{}\,x\,\tilde\mu$ per $\VpMuM$ with $\tilde\mu$ the transition dipole in debye. For transition dipoles of \SIrange{1}{6}{D} and $x$ between 0.1 and 1, the coefficient $\dS=\beta D$ lies between 0.007 and \SI{0.43}{MHz} per $\VpMuM$. Representative values ($\lvert\mu_{12}\rvert$ from \SIrange{3}{6}{D} and $x=0.3$) give 0.065 to \SI{0.13}{MHz} per $\VpMuM$. Higher triplets lie further away and add contributions of similar or smaller size. The NV ground state is also an orbital singlet with gaps of order \SI{1}{eV}. Its fractional response, $\beta_{\rm gs}=\SI{0.17}{MHz}/\SI{2.87}{GHz}=\SI{5.9e-5}{}$ per $\VpMuM$~\cite{VanOort1990}, falls in the same range. Transferred to the FPSQ it gives $\dS=\beta_{\rm gs}D=\SI{0.14}{MHz}$ per $\VpMuM$.

The measured linewidth provides an independent check, and it is useful because it works in the opposite direction. The chromophore of a GFP-family protein sits in a strong internal electric field. An all-optical analysis of one- and two-photon absorption in fluorescent-protein variants that share the chromophore, based on the quadratic Stark effect, gives internal electric fields of the order of megavolts per centimeter, and these fields differ from variant to variant~\cite{Drobizhev2015}. Any part of this disorder that stays static during a measurement broadens the ODMR line by about $\dS\,\sigma_E$. The observed linewidth $\Delta\nu$ therefore bounds the coefficient,
\begin{equation}
\dS\lesssim\Delta\nu/\sigma_E .
\label{eq:lwbound}
\end{equation}
For $\Delta\nu=\SI{66}{MHz}$ and an assumed static disorder of \SIrange{100}{500}{\VpMuM} (\SIrange{1}{5}{MV/cm}), which is of the same order as the field scale reported for these proteins but has not been measured for this chromophore, the bound is 0.13 to \SI{0.66}{MHz} per $\VpMuM$. A coefficient of several MHz per $\VpMuM$ would require the static disorder at the chromophore to stay below about \SI{20}{\VpMuM}, which is far below the field scale reported for these proteins. The sum over states and the linewidth bound therefore agree, and both place the coefficient in the same decade as the NV ground state. We adopt 0.03 to \SI{0.5}{MHz} per $\VpMuM$ as the estimated range and \SI{0.14}{MHz} per $\VpMuM$ as the central value. All results are also given as functions of $\dS$ from 0.01 to \SI{300}{MHz} per $\VpMuM$, so that they can be read off for any measured value.

A measured benchmark now exists for a triplet with strong charge-transfer character. Fontana \textit{et al.} report an electric-field sensitivity of the zero-field splitting of a photogenerated charge-transfer triplet of an organic donor-acceptor molecule of about \SI{0.5}{MHz} per $\VpMuM$, obtained at \SI{20}{K} by pulsed electron spin resonance on molecules in a polymer film~\cite{Fontana2025}. The upper end of the range adopted here is therefore of the same size as the value reported for that charge-transfer triplet. We take it as the upper end of the range for the locally excited triplet of a protein chromophore, and that is a judgment and not a result. It is not a strict bound. An early Stark study of the lowest triplet state of duraldehyde reports dipole moments that differ between zero-field levels by about $10^{-3}$~D~\cite{Sheng1975}, which is about \SI{5}{MHz} per $\VpMuM$ when it is divided by the Planck constant. That molecule is not a protein chromophore, and we have read only the abstract of that paper, so we do not use the value to set the range. The work of Fontana \textit{et al.} also shows that the Stark shift of a triplet zero-field splitting can be read out with standard magnetic resonance methods. We cite these studies for the existence and the order of magnitude of the effect and not as a measurement for the EYFP chromophore.

The estimate has is a sum over states estimate and not an \textit{ab initio} calculation. Field-induced changes in the geometry of the chromophore and of its hydrogen-bond network could add to the electronic response. Equation~\eqref{eq:lwbound} also assumes that the static disorder projects onto the Stark vector as it does onto $\Delta\mu$. One could instead scale the fractional response by a permanent dipole calibrated on the excited state of the NV center. We do not do so. The large field response of that state comes from its orbital degeneracy, which has no counterpart in the orbitally nondegenerate $T_1$, and the shift reported in Ref.~\cite{Tamarat2006} belongs to the optical transition and not to the ZFS (Supplementary Sec.~\ref{sec:est_supp}). The quadratic contribution from the induced dipole is negligible at physiological fields. The experiments proposed in Sec.~\ref{sec:predictions} test the estimate directly, and both of them are simpler than building the sensor.

\subsection{Optically activated delayed-fluorescence readout}
\label{sec:oadf}

The OADF sequence converts the spin state into a photon number~\cite{Feder2025}. A \SI{488}{nm} pulse initializes the triplet through intersystem crossing, and a microwave pulse then manipulates the spin. A \SI{912}{nm} pulse drives $T_1\to T_2$, and RISC from $T_2$ repopulates the singlet manifold, which emits delayed fluorescence. The contrast arises because the RISC rate depends on the sublevel. We describe this with a nine-level rate model with the levels $S_0$, $S_1$, three $T_1$ sublevels, three $T_2$ sublevels and a photon counter. RISC is fast from the $x$ and $y$ sublevels of $T_2$ and slow from $z$. The rates are illustrative. We fix them only so that the integrated contrast is $-\SI{20}{\percent}$ on $f_+$ and $-\SI{10}{\percent}$ on $f_-$, which reproduces the sign at \SI{80}{K} and the larger contrast of the upper line~\cite{Feder2025} [Fig.~\ref{fig:concept}(d)]. The model carries no further predictive weight, and the sensitivity analysis uses only the contrast $C$, the linewidth $\Delta\nu$ and photon numbers. For room temperature we take $C=\SI{8}{\percent}$, the largest value reported in bacterial cells~\cite{Feder2025}.

\paragraph*{The linewidth used throughout the paper.} Feder \textit{et al.} model the single-molecule resonance by a Lorentzian of the form $a/[1+((\omega-\omega_0)/\gamma)^2]$ and obtain $\gamma=2\pi\times\SI{33(4)}{MHz}$ from a global fit to spectra at five bias fields between 2.1 and \SI{10}{mT} at \SI{80}{K}~\cite{Feder2025}. In that form the Lorentzian falls to half its depth at $\omega=\omega_0\pm\gamma$, so $\gamma$ is a half width and the full width at half maximum is $2\gamma=\SI{66}{MHz}$. Every sensitivity in this work is written in terms of a full width, so we use $\Delta\nu=\SI{66}{MHz}$. The quantity is a single-molecule width rather than an ensemble width. At zero field the three sublevels carry no magnetic moment, so the powder average adds no first-order orientational broadening and the observed zero-field width should be close to this value. A room-temperature measurement of the zero-field width in the target environment would replace this number directly, and $N_{\rm req}$ scales as $\Delta\nu^2$.

\paragraph*{Room-temperature operation.} The pulse sequence that produces contrast at room temperature is not the one used at \SI{80}{K}. Feder \textit{et al.} report that the triplet spin polarization created by the \SI{488}{nm} pulse is destroyed by spin-lattice relaxation within about \SI{100}{ns}, and that room-temperature ODMR is instead obtained by repumping polarization with the \SI{912}{nm} pulse during readout, with the microwave drive applied after it~\cite{Feder2025}. The contrast $C$ and the linewidth $\Delta\nu$ that enter our sensitivity expressions are properties of the measured line and do not depend on which sequence produced it. The coherent readout of Sec.~\ref{sec:coherence} does depend on it, and we flag that dependence there.

The sensitivities below assume slope detection. The microwave frequency sits at the point of steepest slope of a Lorentzian line of full width $\Delta\nu$, which gives the lineshape factor $\mathcal{P}_F=4/(3\sqrt3)$ in Eq.~\eqref{eq:etaf_shot}. Figure~\ref{fig:concept}(d) shows the pulsed equivalent, which makes the transduction visible in the raw signal. The microwave frequency is fixed and the $\pi$ pulse is calibrated at $V_m=0$. A shift $\delta f$ then lowers the transfer probability to $[\Omega^2/(\Omega^2+\delta f^2)]\sin^2[(\pi/2)\sqrt{1+\delta f^2/\Omega^2}]=1-(\delta f/\Omega)^2+\mathcal{O}(\delta f^4)$. The response is quadratic at resonance, so a pulsed measurement has to run at a deliberate detuning, which is the pulsed analog of slope detection. With $\Omega$ matched to $\Delta\nu$ the two give the same leading slope $dC/df\approx C/\Delta\nu$ (Supplementary Sec.~\ref{sec:readout_supp}).

\subsection{Orientational averaging}
\label{sec:orient}

The transmembrane field points along the membrane normal, which we take as the laboratory $z$ axis. A molecule presents its frame at polar angles $(\theta,\phi)$, so $\mathcal{E}_z=\mathcal{E}_0\cos\theta$, $\mathcal{E}_x=\mathcal{E}_0\sin\theta\cos\phi$ and $\mathcal{E}_y=\mathcal{E}_0\sin\theta\sin\phi$, where $\mathcal{E}_0$ is the field at the chromophore. To first order the shift of $f_+$ is
\begin{equation}
\delta f(\theta,\phi) \simeq \dpar\,\mathcal{E}_0\cos\theta + \dperp\,\mathcal{E}_0\sin\theta\cos\phi .
\label{eq:single}
\end{equation}
Over an isotropic ensemble the mean shift vanishes,
\begin{equation}
\langle\delta f\rangle_{\text{iso}} = \dpar\,\mathcal{E}_0\,\langle\cos\theta\rangle + \dperp\,\mathcal{E}_0\,\langle\sin\theta\cos\phi\rangle = 0,
\label{eq:mean0}
\end{equation}
while the second moment survives,
\begin{equation}
\langle\delta f^2\rangle_{\text{iso}} = \frac{\mathcal{E}_0^2}{3}\left(\dpar^2+\dperp^2\right).
\label{eq:var}
\end{equation}
A randomly oriented ensemble therefore shows no first-order shift and only a symmetric broadening. Beyond first order the centroid of $f_+$ and $f_-$ stays exactly fixed [Eq.~\eqref{eq:exact}]. Each line acquires a residual shift of $\pm(\dperp\mathcal{E}_0)^2/6E$, which is \SI{0.23}{MHz} for the parameters of Fig.~\ref{fig:orient}.

A first-order signal requires broken orientational symmetry. Consider the general coupling of Eq.~\eqref{eq:general}, and let $\hat{\bm n}$ be the membrane normal expressed in the molecular frame. The mean shift is $\langle\delta f_\pm\rangle=\mathcal{E}_0(\bm a\pm\bm b)\cdot\langle\hat{\bm n}\rangle$, so the relevant order parameter is the vector $\langle\hat{\bm n}\rangle$ (Supplementary Sec.~\ref{sec:powder}). If $\hat{\bm n}$ is distributed symmetrically about a molecular axis $\hat{\bm u}$, then $\langle\hat{\bm n}\rangle=S_1\hat{\bm u}$ and
\begin{equation}
\langle\delta f_\pm\rangle=\mathcal{E}_0\,S_1\,(\bm a\pm\bm b)\cdot\hat{\bm u},\qquad S_1\equiv\langle\cos\theta\rangle ,
\label{eq:ensemble_general}
\end{equation}
where $\theta$ is the angle between $\hat{\bm u}$ and the normal. This defines the effective coefficient $\dS\equiv\lvert(\bm a+\bm b)\cdot\hat{\bm u}\rvert$ of the readout line, which reduces to $\dpar$ for the NV form with $\hat{\bm u}=\hat z$.

The governing order parameter is the polar $S_1$ and not the usual $S_2=\langle(3\cos^2\theta-1)/2\rangle$, because the shift is odd in $\cos\theta$. The difference matters for the design of a construct. In an apolar (nematic) ensemble a molecule and its inverted copy are equally likely. Such an ensemble has $S_1=0$ for any $S_2$ and shows no first-order shift. When it is aligned it shows a symmetric splitting instead [Fig.~\ref{fig:orient}(b)]. For our sampling we use the von~Mises--Fisher family $p(\theta)\propto\exp(\kappa\cos\theta)$, for which $S_1=\coth\kappa-1/\kappa$ and $S_2=1-3S_1/\kappa$ rise together. At $\kappa=30$ the order parameters are $S_1=0.97$ and $S_2=0.90$. Randomizing the sign of $\cos\theta$ in that sample keeps $S_2$ and removes the mean shift, and the RMS spread rises to about \SI{25}{MHz}. The orientation-averaged spectra are sums of exact single-molecule Lorentzians of width $\Delta\nu$ over about $10^4$ sampled orientations.

A genetic fusion provides the topological polarity that $S_1\neq0$ requires, since every copy sits on the same side of the membrane with the same terminus attached to the membrane. This is one of the advantages of a genetically encoded sensor over a dye, which partitions into both leaflets. Topology alone does not fix the orientation of the chromophore frame, however. Free GFP tumbles in solution with a rotational correlation time of about \SI{20}{ns}~\cite{Swaminathan1997}, and a barrel on a flexible linker can sample a broad distribution of orientations. The value of $S_1$ is therefore an engineering parameter that depends on the rigidity of the attachment. Two-photon polarization microscopy of fluorescent proteins fused to membrane proteins reports their orientation in the cell membrane~\cite{Lazar2011} and offers a way to screen constructs for orientational order. The method measures the alignment of the transition dipole, which is necessary for polar order but does not establish it.

\subsection{Transmembrane field and electrostatic screening}
\label{sec:electro}

A transmembrane potential $V$ drops mainly across the low-dielectric core of thickness $d_{\text{mem}}\approx\SI{4}{nm}$. The core field is $\mathcal{E}_{\text{core}}=V/d_{\text{mem}}$, which is \SI{25}{\VpMuM} at \SI{100}{mV}. In a one-dimensional linearized Poisson--Boltzmann model a slab with $\varepsilon_{\text{mem}}=3$ lies between electrolytes with $\varepsilon_{\text{wat}}=80$ and Debye length $\lambda_D$~\cite{Israelachvili2011}. Continuity of the normal displacement lowers the field outside the core by $\varepsilon_{\text{mem}}/\varepsilon_{\text{wat}}$, and mobile ions screen it over $\lambda_D$,
\begin{equation}
f(z)\equiv\frac{\mathcal{E}_{\text{chromo}}}{V/d_{\text{mem}}} = \begin{cases}
1 & \text{in the core,}\\[4pt]
\dfrac{\varepsilon_{\text{mem}}}{\varepsilon_{\text{wat}}}\,e^{-s/\lambda_D} & \text{in the electrolyte,}
\end{cases}
\label{eq:screen}
\end{equation}
where $s$ is the distance from the nearest face of the core. At physiological ionic strength ($\lambda_D\approx\SI{0.8}{nm}$) a chromophore \SI{1}{nm} into the water sees $f\approx0.011$. At the center of a barrel that rests on the core boundary ($s=\SI{2.1}{nm}$) the factor is $f\approx\num{2.7e-3}$ (Fig.~\ref{fig:screen}).

Equation~\eqref{eq:screen} fills the volume of the barrel with bulk electrolyte, whereas a real barrel excludes ions and has a low permittivity. This matters, because the native protein keeps its chromophore inside such a barrel. We therefore also solve the linearized Poisson--Boltzmann equation, $\nabla\!\cdot(\varepsilon\nabla\psi)=\varepsilon_{\text{wat}}\kappa_D^2(\psi-\psi_{\rm ref})$ with $\kappa_D=1/\lambda_D$ in the electrolyte, and impose the membrane potential through the reference potentials $\psi_{\rm ref}$ of the two baths~\cite{Roux1997,Roux2008}. The geometry is axisymmetric. The barrel is a cylinder of radius \SI{1.2}{nm} and length \SI{4.2}{nm} with $\varepsilon_p=3$ and no ions. Where stated, an ion-free head-group layer \SI{0.8}{nm} thick with $\varepsilon_{\rm hg}=10$ to 30 covers the core (Supplementary Sec.~\ref{sec:pbv}).

Without the barrel the solver reproduces the one-dimensional result to within \SI{2}{\percent}. Halving the grid spacing from 0.05 to \SI{0.025}{nm} changes the upright-contact value by \SI{0.4}{\percent}, and a Richardson extrapolation of the three grids gives $f\approx\num{1.87e-2}$ (Supplementary Sec.~\ref{sec:pbv}). For an upright barrel that touches the core the field at the chromophore is $f=\num{1.9e-2}$, seven times the one-dimensional value. On the head-group layer it is \num{9e-3}, and a \SI{0.5}{nm} hydrated gap brings it back to \num{3e-3}. A barrel lying on its side places the chromophore closer to the core and gives $f\approx0.07$. If its rim penetrates the head-group region, $f$ rises to 0.2 [Fig.~\ref{fig:screen}(c)]. The upright value does not change with expression density up to about \SI{3.5e4}{\micro m^{-2}}, and it varies by about a factor of two across $\varepsilon_p=2$ to 10 and $\lambda_D=0.4$ to \SI{3}{nm} (Fig.~\ref{fig:pbv}).

The three-dimensional field therefore exceeds the one-dimensional estimate by a factor of 2 to 25 at the same depth. This is a real gain and it should be used, but it does not remove the requirement. A docked chromophore still sees only $10^{-3}$ to $10^{-1}$ of the core field, so its position relative to the core remains the most important design variable in the whole proposal.

\subsection{Sensitivity}
\label{sec:sens}

We measure performance by the voltage sensitivity $\etaV$ in units of $\si{V/\sqrt{Hz}}$,
\begin{equation}
\etaV = \frac{\etaf}{\,df/dV\,}, \qquad
\frac{df}{dV} = \dS\,f\,S_1\,\frac{1}{d_{\text{mem}}},
\label{eq:etaV}
\end{equation}
where $\etaf$ is the frequency sensitivity, $f$ is the field factor of Sec.~\ref{sec:electro}, $S_1$ is the polar order parameter and $1/d_{\text{mem}}=\SI{250}{\VpMuM}$ per volt. The target for a single action potential is the sensitivity that resolves \SI{100}{mV} with a signal-to-noise ratio of 3 in a \SI{1}{kHz} bandwidth, $\etaV^{\text{target}}=\SI{1.05}{mV/\sqrt{Hz}}$. The same target can be read as a voltage resolution of \SI{33}{mV} in one millisecond, which is the form used in the imaging analysis of Sec.~\ref{sec:imaging}.

The reference measurement is the room-temperature DC magnetic sensitivity of the device, $\etaB^{0}=\SI{2.7}{mT/\sqrt{Hz}}$ for $N_0=\num{7.73e8}$ molecules~\cite{Feder2025}. It corresponds to $\etaf^{0}=\gamma_e\etaB^{0}=\SI{76}{MHz/\sqrt{Hz}}$. With the standard shot-noise scaling,
\begin{equation}
\etaf(N,C,R) = \etaf^{0}\;\frac{C_0}{C}\;\sqrt{\frac{N_0}{N}}\;\frac{1}{\sqrt{R}},
\label{eq:etaf}
\end{equation}
where $N$ is the number of interrogated qubits, $C_0=\SI{8}{\percent}$ and $R$ is a gain in the detected photon rate per molecule. Feder \textit{et al.} project at least a 500-fold gain in sensitivity from a singlet-cycling readout (about 300 times more photons) together with better collection (810 times more photons)~\cite{Feder2025}. This corresponds to $R\approx2.5\times10^5$, and we call it the projected readout. The identification $\etaf^0=\gamma_e\etaB^0$ holds only to order of magnitude, because the measurement used a \SI{36.5}{mT} bias field on a randomly oriented ensemble. The measured device is also limited by technical noise. Its reported yield of 0.167 detected photons per cycle of about \SI{60}{\micro s} gives a shot-noise floor of \SI{0.43}{mT/\sqrt{Hz}}. This floor lies 6.3 times below the measured value, or 2.4 to 6.3 times for contrasts of 3 to \SI{8}{\percent} (Supplementary Sec.~\ref{app:photon}).

\subsection{Photon yield of the optical cycling manifold}
\label{sec:photon}

The projection of Eq.~\eqref{eq:etaf} is an engineering estimate and it says nothing about what the molecule itself can deliver. The photophysics sets a firmer ceiling~\cite{FederPC}. An optically read spin qubit emits from a cycling manifold until it is shelved in a dark state, so the largest number of photons per measurement cycle is
\begin{equation}
n_{\text{cyc}} = \frac{\tau_{\text{shelve}}}{\tau_{\text{rad}}} ,
\label{eq:ncyc}
\end{equation}
the mean time spent in the cycling manifold divided by its radiative lifetime. In the NV center the triplet cycles and the singlet is dark. With $\tau_{\text{shelve}}\approx\SI{300}{ns}$ and $\tau_{\text{rad}}\approx\SI{12}{ns}$ this gives $n_{\text{cyc}}^{\text{NV}}\approx25$. In the FPSQ the roles are reversed. The singlet manifold cycles, and the triplet is the dark state that carries the spin. The shelving time is the ISC lifetime $\tau_{\rm fl}/\Phi_{\rm ISC}$, where $\tau_{\rm fl}\approx\SI{3}{ns}$ is the fluorescence lifetime, and $\tau_{\rm rad}=\tau_{\rm fl}/\Phi_{\rm fl}$. Equation~\eqref{eq:ncyc} then gives $n_{\rm cyc}=\Phi_{\rm fl}/\Phi_{\rm ISC}$. For unit quantum yield this is the inverse triplet yield,
\begin{equation}
n_{\text{cyc}}^{\text{FPSQ}} = \frac{1}{\Phi_{\text{ISC}}} \approx 333 ,
\label{eq:ncyc_fpsq}
\end{equation}
for $\Phi_{\text{ISC}}\approx0.003$. Feder \textit{et al.} adopt this value in their own photon-budget estimate and support it with references to Rane \textit{et al.}, Peng \textit{et al.} and Ringemann \textit{et al.}~\cite{Feder2025,Rane2023,Peng2021,Ringemann2008}. The provenance matters here. Rane \textit{et al.} measured intersystem-crossing yields of a few tenths of a percent for EGFP and rsEGFP2 at cryogenic temperature, not for EYFP~\cite{Rane2023}. Peng \textit{et al.} studied EYFP and mVenus directly, and we take no specific yield from that work~\cite{Peng2021}. The value \num{0.003} is therefore assumed for EYFP and not measured for it, and the only measurement of this size that we could trace was cryogenic. Equation~\eqref{eq:ncyc_fpsq} scales as $1/\Phi_{\rm ISC}$, so a yield three times larger would lower the ceiling to about 110 photons per cycle and leave the comparison with the NV center intact. With the measured fluorescence quantum yield of EYFP, $\Phi_{\rm fl}=0.61$~\cite{Shaner2005}, the number of emitted photons is about 200. In either case the photon yield per cycle exceeds that of the NV center by an order of magnitude.

This result changes how the platform should be read. The present device is dim, but it is dim because few molecules reach the triplet and because the readout collects at most one delayed photon per molecule per cycle~\cite{Feder2025}. It is not short of photons. Reaching Eq.~\eqref{eq:ncyc_fpsq} requires efficient shelving and a readout that counts the photons of the singlet cycling that follows RISC. In their Methods, Feder \textit{et al.} estimate a gain of $2.75\times10^7/\zeta_0$ in signal photons, where $\zeta_0$ is the present shelving efficiency, which is not known~\cite{Feder2025}. This estimate reaches our ceilings for $\zeta_0$ between $10^{-4}$ and $10^{-3}$ (Supplementary Sec.~\ref{sec:photon_supp}).

At these photon numbers we compute the frequency sensitivity directly from photon statistics,
\begin{equation}
\etaf = \mathcal{P}_F\,\frac{\Delta\nu}{C\sqrt{\dot n}},\qquad
\dot n = \frac{N\,\eta_{\text{det}}\,n}{\tau_c},
\label{eq:etaf_shot}
\end{equation}
with $\mathcal{P}_F=4/(3\sqrt{3})$~\cite{Barry2020}. Here $n$ is the number of photons emitted per molecule per cycle, $\eta_{\text{det}}=\SI{1}{\percent}$ is an end-to-end detection efficiency and $\tau_c=\SI{5}{\micro s}$ is the cycle time. We evaluate an NV-parity tier with $n=25$ and the cycling ceiling with $n=333$. At $N_0$ these give \SI{3.6}{nT/\sqrt{Hz}} and \SI{1.0}{nT/\sqrt{Hz}}. For a contrast that appears as a difference in return probability, the photon shot-noise form of Eq.~\eqref{eq:etaf_shot} holds while $C^2\eta_{\rm det}n\ll1$. Here this product is about 0.02.

\paragraph*{Photostability sets the floor.} A fluorescent protein emits of order $10^{4}$ photons before it bleaches. Photobleaching yields of fluorescent proteins in single-molecule experiments are of the order of $10^{-4}$ to $10^{-5}$ (see, e.g., Ref.~\cite{Harms2001}). Dividing the EYFP fluorescence quantum yield $\Phi_{\rm fl}=0.61$~\cite{Shaner2005} by such yields gives roughly \num{6e3} to \num{6e4} emitted photons before bleaching. For eYFP itself, the same work reports yields of \num{5.5e-5} in a gel and \num{7.2e-5} on a membrane~\cite{Harms2001}, which correspond to about \num{1.1e4} and \num{8e3} emitted photons. We take $n_{\rm bleach}=\num{1e4}$ as the central value and carry the band \num{8e3} to \num{3e4} through every figure as an assumed uncertainty range and not as a measured one. Because initialization proceeds by intersystem crossing, every measurement cycle with shelving probability $\zeta$ costs
\begin{equation}
n_{\rm init}\simeq\zeta\,\frac{\Phi_{\rm fl}}{\Phi_{\rm ISC}}\approx200\,\zeta
\label{eq:init}
\end{equation}
prompt photons, whatever the readout. This is the key point of the photon analysis. The cost is charged at initialization and not at readout, so no change of readout avoids it. For $\zeta\to1$ a molecule therefore survives $n_{\rm bleach}\Phi_{\rm ISC}/\Phi_{\rm fl}\approx49$ cycles, which is about \SI{0.25}{ms} at $\tau_c=\SI{5}{\micro s}$. The as-built protocol pays the same cost. Its molecules survive about $(\SI{3}{ms})/\zeta_0$, which is 0.3 to \SI{3}{s} for $\zeta_0$ between $10^{-2}$ and $10^{-3}$.

A singlet-cycling readout turns these obligatory photons into signal. An OADF readout yields at most one photon per cycle and discards more than \SI{99}{\percent} of them. With singlet cycling, the photons that a molecule contributes over a record of length $T$ are bounded by $n_{\rm bleach}$, and
\begin{equation}
\etaV^{\text{bleach}} = \mathcal{P}_F\,\frac{\Delta\nu}{C}\,
\sqrt{\frac{T}{N\,\eta_{\text{det}}\,n_{\text{bleach}}}}\,\Big/\frac{df}{dV},
\label{eq:etaV_bleach}
\end{equation}
which does not depend on the details of the readout. Reaching $\etaV^{\rm target}$ over a record of length $T$ therefore requires
\begin{equation}
\begin{split}
N_{\rm req}&=\frac{T}{\eta_{\rm det}n_{\rm bleach}}\left(\frac{\mathcal{P}_F\,\Delta\nu}{C\,\etaV^{\rm target}\,df/dV}\right)^{2}\\
&\propto\frac{T\,\Delta\nu^2}{C^2\,\dS^2f^2S_1^2\,\eta_{\rm det}n_{\rm bleach}}
\end{split}
\label{eq:Nreq}
\end{equation}
molecules. The requirement grows linearly with $T$ because the total number of photons that a molecule can emit before bleaching is fixed. It can be relaxed by lateral diffusion, which brings fresh molecules from the pool of the cell into the probed region (Sec.~\ref{sec:N}), by more photostable variants and by near-infrared co-illumination. Such co-illumination lowered the photobleaching of a range of fluorescent proteins by factors of 1.5 to 9.2 through triplet re-excitation and RISC~\cite{Ludvikova2024}. A single triggered event of \SI{1}{ms} is the opposite limit, since a molecule can emit all of its photons within it, which gives about 100 detected photons. Section~\ref{sec:imaging} works out what this means for an imaging measurement.

\subsection{Realizable qubit number and pixel size}
\label{sec:N}

Because $\etaV\propto N^{-1/2}$, the qubit number depends on the expression density and the collection geometry. A barrel \SI{2.4}{nm} across and \SI{4.2}{nm} long~\cite{Ormo1996} occupies 5 to \SI{10}{nm^2} of membrane, so close packing would give about \SI{e5}{\micro m^{-2}}. We take $\sigma\approx10^{3}$ to \SI{e4}{\micro m^{-2}} as the realistic range for a heavily expressed membrane protein. A diffraction-limited spot of about \SI{0.05}{\micro m^2} then holds $N\approx10^{1}$ to $10^{3}$ molecules. The membrane of a neuronal soma \SI{20}{\micro m} in diameter has an area of about \SI{1.3e3}{\micro m^2} and holds $N\approx10^{6}$ to $10^{7}$. Wide-field collection over many cells reaches $N\approx10^{8}$ to $10^{9}$.

For an imaging measurement the natural variable is not $N$ but the pixel size. A square pixel of side $L$ holds $N=\sigma L^2$ molecules, so the requirement of Eq.~\eqref{eq:Nreq} fixes the pixel side,
\begin{equation}
L=\sqrt{N_{\rm req}/\sigma}.
\label{eq:pixel}
\end{equation}
We use $\sigma=\SI{e4}{\micro m^{-2}}$ for the imaging numbers of Sec.~\ref{sec:imaging} and state the scaling, since $L\propto\sigma^{-1/2}$.

Proteins in the plasma membrane diffuse laterally with coefficients that are typically quoted between about 0.01 and \SI{1}{\micro m^2/s}. These values are well below those measured in artificial bilayers, which Kusumi \textit{et al.} attribute to the compartmentalization of the membrane~\cite{Kusumi2005}. Diffusion therefore replaces the molecules in a confocal spot within milliseconds to a few hundred milliseconds. At $\sigma=\SI{e4}{\micro m^{-2}}$ it brings of order $10^3$ to $10^4$ fresh molecules per second into the spot, so a \SI{1}{s} recording from one spot can draw on that many molecules (Supplementary Sec.~\ref{sec:photon_supp}). The pool of a cell, with $N_{\rm cell}$ molecules, can sustain continuous recording for $T_{\max}\approx N_{\rm cell}/N_{\rm req}(\SI{1}{s})$ seconds. Protein turnover refreshes the pool on a timescale of tens of minutes, so a long experiment is a balance between bleaching and expression.

%All numerical results come from a self-contained Python module that uses NumPy~\cite{Harris2020} and SciPy~\cite{Virtanen2020}, and the figures were made with Matplotlib~\cite{Hunter2007}. The spin Hamiltonian is diagonalized exactly at every field and orientation, so Eqs.~\eqref{eq:exact} to \eqref{eq:var} serve as checks and not as inputs. The Poisson--Boltzmann solutions are converged to better than \SI{1}{\percent} (Supplementary Sec.~\ref{sec:repro}).

\section{Results}
\label{sec:results}

\subsection{Single-molecule response}

\begin{figure*}[!t]
\centering
\includegraphics[width=\textwidth]{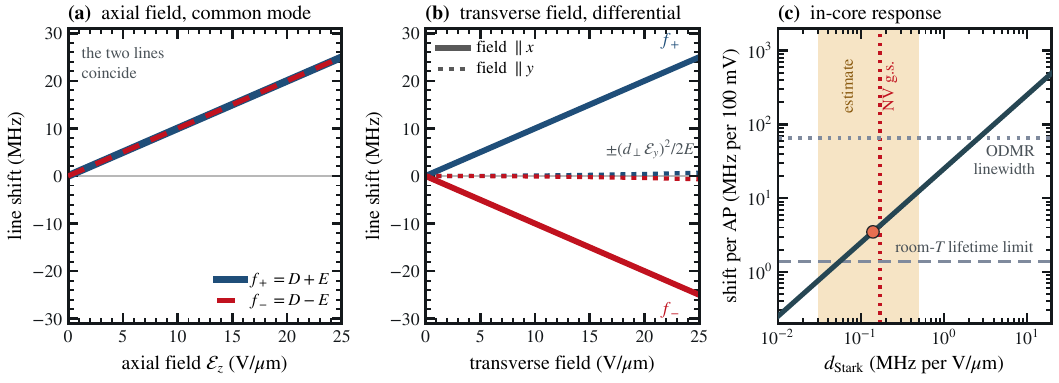}
\caption{\label{fig:stark}Single-molecule Stark response of the triplet ZFS from exact diagonalization of Eqs.~\eqref{eq:H0} and \eqref{eq:HS} with the illustrative values $\dpar=\dperp=\SI{1}{MHz}$ per $\VpMuM$. (a)~An axial field moves both lines together, a common-mode response [Eq.~\eqref{eq:axial}]. (b)~A transverse field along $x$ (solid) splits the lines linearly [Eq.~\eqref{eq:transx}]. A field along $y$ (dotted) splits them quadratically as $\pm(\dperp\mathcal{E}_y)^2/2E$. (c)~Shift per action potential of \SI{100}{mV} for an embedded chromophore versus the coefficient. The shaded band is the estimated range of Sec.~\ref{sec:estimate} with the central value marked, and the dotted line marks the NV ground state. The horizontal lines mark the present ODMR linewidth and its room-temperature lifetime limit.}
\end{figure*}

Figure~\ref{fig:stark} establishes the transduction at the level of one molecule. An axial field moves both lines together at the rate $\dpar$ [Fig.~\ref{fig:stark}(a)]. A transverse field along $x$ splits them at the rate $\dperp$, and a field along $y$ splits them only at second order [Fig.~\ref{fig:stark}(b)]. All responses are linear over the transmembrane range of 0 to \SI{25}{\VpMuM}, as Eq.~\eqref{eq:exact} predicts, so the sensor has no intrinsic nonlinearity in the physiological range.

Figure~\ref{fig:stark}(c) converts the coefficient into the natural unit of the sensor, which is the line shift produced by one action potential. At the central estimate of \SI{0.14}{MHz} per $\VpMuM$ a \SI{100}{mV} action potential shifts the line of an embedded and oriented chromophore by \SI{3.5}{MHz}. This is about one twentieth of the present ODMR linewidth, so a single molecule cannot report one action potential from a single line position. It is more than twice the room-temperature lifetime limit of the width, which is \SI{1.4}{MHz} (Sec.~\ref{sec:coherence}), so the shift is not small in any fundamental sense. The difference between these two statements comes entirely from the width of the present resonance. Section~\ref{sec:coherence} therefore treats that width as a lever.

\subsection{Orientational cancellation and the way out}

\begin{figure*}[!t]
\centering
\includegraphics[width=\textwidth]{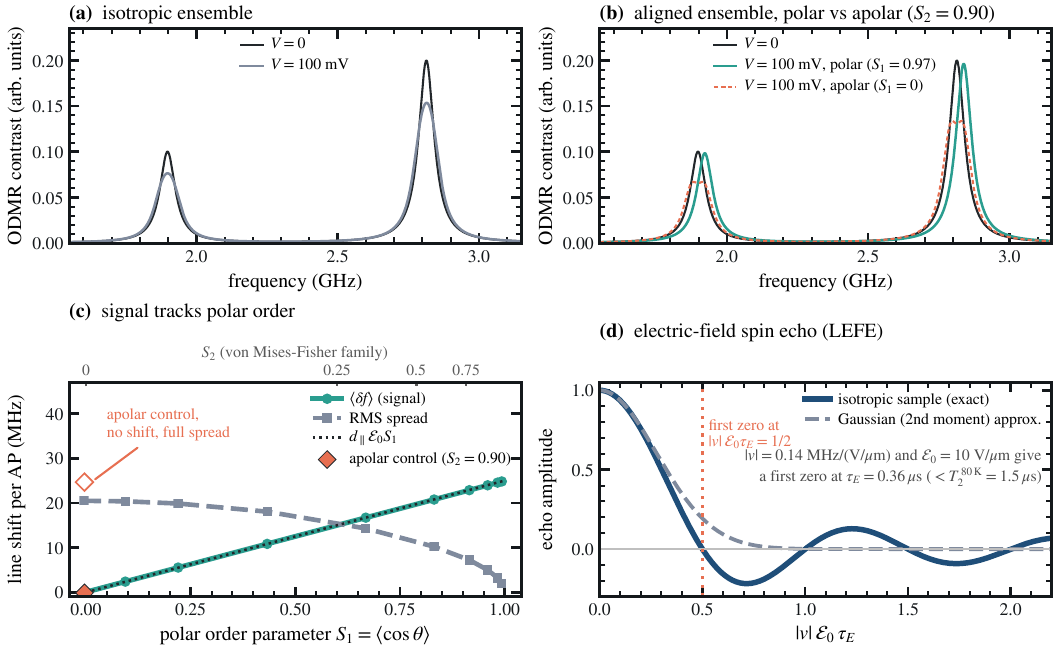}
\caption{\label{fig:orient}Orientational averaging and its measurement. (a)~In an isotropic ensemble the field (\SI{25}{\VpMuM} at the chromophore, $\dpar=\dperp=\SI{1}{MHz}$ per $\VpMuM$) broadens the lines without shifting their centroids [Eq.~\eqref{eq:mean0}]. (b)~Aligned ensembles with $S_2=0.90$. Polar order ($S_1=0.97$) shifts the lines. An apolar ensemble with the same $S_2$ and with $S_1=0$ splits them symmetrically with no net shift. (c)~Mean shift and RMS spread versus the polar order parameter $S_1$. The top axis gives the corresponding $S_2$ of the von~Mises--Fisher family. The mean follows $\dpar\mathcal{E}_0S_1$, and the diamonds show the apolar control. (d)~Electric-field spin echo of an isotropic sample [Eq.~\eqref{eq:lefe}]. The first zero gives the magnitude of the first-order Stark vector without orientational order. The dashed line is the Gaussian approximation based on the second moment.}
\end{figure*}

Figure~\ref{fig:orient} illustrates Eqs.~\eqref{eq:mean0} to \eqref{eq:ensemble_general}. In a randomly oriented ensemble [Fig.~\ref{fig:orient}(a)] the field broadens the lines symmetrically and leaves their centroids in place. In a polar-ordered ensemble [Fig.~\ref{fig:orient}(b)] the same field shifts the lines as a whole. An apolar ensemble with the same $S_2=0.90$ splits each line symmetrically with no net shift. Figure~\ref{fig:orient}(c) plots the signal against $S_1$. The Monte~Carlo mean follows $\dpar\mathcal{E}_0S_1$ over the full range. It is close to zero for the powder, where only the second-order residual of \SI{0.23}{MHz} and sampling noise remain, and it reaches \SI{24.8}{MHz} at high order. The RMS spread falls from the analytic \SI{20.4}{MHz}, and the apolar control stays at zero shift with nearly the powder spread.

The practical consequence is categorical and not a matter of degree. A construct without polar order has no first-order voltage response at all. This holds for any Stark coefficient, any number of molecules and any readout, because it follows from the parity of Eq.~\eqref{eq:general} alone. A sensor design therefore has to secure polar order before anything else is worth optimizing, and an experiment has to demonstrate it before a null result can be interpreted.

The same cancellation makes the Stark coefficient hard to measure in solution, which is a practical difficulty because a first measurement of the coefficient would most naturally be made on a protein solution. A pulsed experiment removes the difficulty. In an isotropic ensemble the first-order shifts have random signs. A field pulse of amplitude $\mathcal{E}_0$ and duration $\tau_E$ during one free-evolution interval of a Hahn echo therefore dephases the spins instead of shifting them. The echo amplitude is
\begin{equation}
A=\big\langle\cos(2\pi\,\bm v\cdot\Evec\,\tau_E)\big\rangle_{\rm iso}=\frac{\sin(2\pi\lvert\bm v\rvert\mathcal{E}_0\tau_E)}{2\pi\lvert\bm v\rvert\mathcal{E}_0\tau_E},
\label{eq:lefe}
\end{equation}
where $\bm v=\bm a\pm\bm b$ is the first-order vector of the driven line. The first zero at $\lvert\bm v\rvert\mathcal{E}_0\tau_E=1/2$ gives $\lvert\bm v\rvert$ without any orientational order [Fig.~\ref{fig:orient}(d)]. This is the linear electric field effect method of pulsed electron paramagnetic resonance~\cite{Mims1976}. It was used to measure the ground-state coefficients of the NV center~\cite{VanOort1990} and has been applied to molecular spins~\cite{Liu2021}. For $\lvert\bm v\rvert=\SI{0.14}{MHz}$ per $\VpMuM$ and $\mathcal{E}_0=\SI{10}{\VpMuM}$ the first zero falls at $\tau_E=\SI{0.36}{\micro s}$. This is within the Hahn-echo time of \SI{1.5(2)}{\micro s} measured for the FPSQ at \SI{80}{K}~\cite{Feder2025}, so the experiment is available with the platform as it stands.

\subsection{Electrostatic screening}

\begin{figure*}[!t]
\centering
\includegraphics[width=\textwidth]{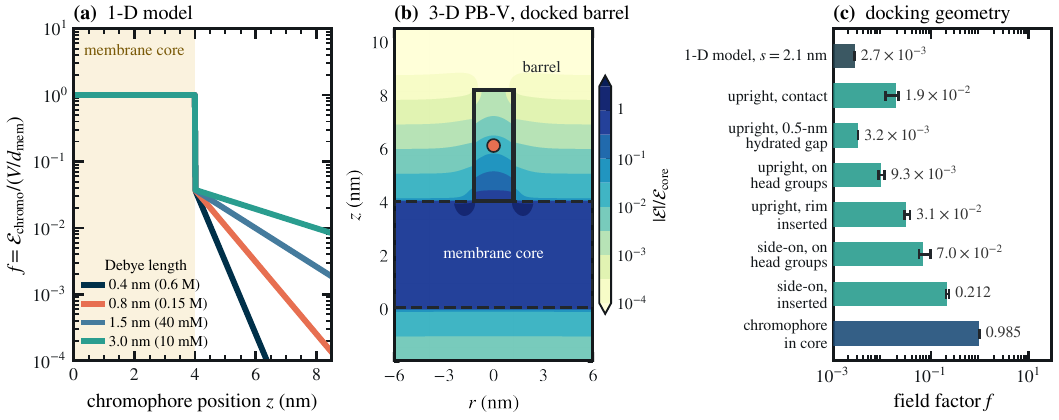}
\caption{\label{fig:screen}Field at the chromophore. (a)~One-dimensional model of Eq.~\eqref{eq:screen} for Debye lengths of 0.4, 0.8, 1.5 and \SI{3.0}{nm}, which correspond to ionic strengths of about \SI{0.6}{M}, \SI{0.15}{M}, \SI{40}{mM} and \SI{10}{mM}. The shaded region is the membrane core. (b)~Axisymmetric linearized Poisson--Boltzmann solution with the membrane potential imposed. The color shows the field magnitude around an upright barrel (radius \SI{1.2}{nm}, length \SI{4.2}{nm}, $\varepsilon_p=3$, no ions) that touches the core at physiological ionic strength. The circle marks the chromophore. (c)~Field factor at the chromophore for several docking geometries. The barrel stands upright or lies on its side, where it is modeled as an axisymmetric disk with the same footprint. It touches the core, sits behind a \SI{0.5}{nm} hydrated gap, rests on an ion-free head-group layer \SI{0.8}{nm} thick, or has its rim inserted to the core boundary. The bars use $\varepsilon_p=3$ and $\varepsilon_{\rm hg}=20$, and the whiskers span $\varepsilon_p=2$ to 10 or $\varepsilon_{\rm hg}=10$ to 30.}
\end{figure*}

Figure~\ref{fig:screen} shows the electrostatic results of Sec.~\ref{sec:electro}. In the one-dimensional model [Fig.~\ref{fig:screen}(a)] the field is full in the core. It drops by the dielectric ratio at the interface and decays over the Debye length, so at physiological salt a chromophore \SI{1}{nm} into the water sees a field about a hundred times weaker. The three-dimensional solution [Fig.~\ref{fig:screen}(b)] shows why this is too pessimistic for a real barrel. Field lines enter the ion-free barrel from the core and leave through its sides into the electrolyte, so the chromophore on the axis sits in a field seven times the one-dimensional value when the barrel touches the core.

Figure~\ref{fig:screen}(c) collects the docking geometries, and the spread between them is the main message. Native fusions span $f\approx\num{3e-3}$ to 0.07, depending on contact and orientation. A side-on barrel that penetrates the head groups reaches 0.2, and only a chromophore in the core reaches $f\approx1$. The factor $f$ enters $df/dV$ linearly and $N_{\rm req}$ quadratically, so a docked chromophore with $f$ between $3\times10^{-3}$ and 0.07 needs about $10^{2}$ to $10^{5}$ times more molecules than an embedded one. Two designs that look similar in a cartoon can therefore differ by four decades in the size of the measurement.

\subsection{The required qubit number}

\begin{figure*}[!t]
\centering
\includegraphics[width=\textwidth]{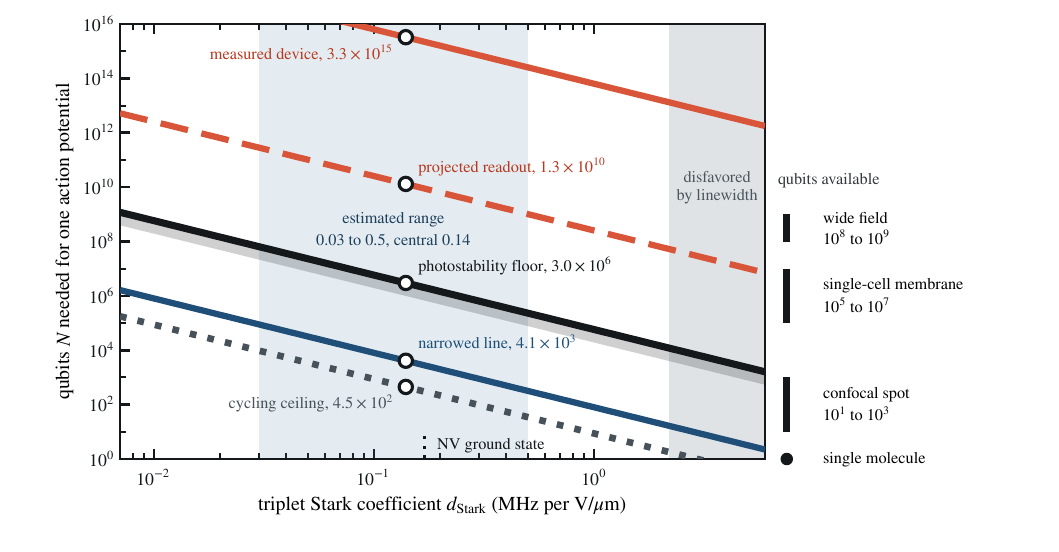}
\caption{\label{fig:map}Number of qubits $N$ that resolves one action potential, as a function of the Stark coefficient, for an oriented ($S_1=1$) and embedded ($f=1$) ensemble at room temperature with $C=\SI{8}{\percent}$ and $\Delta\nu=\SI{66}{MHz}$. Each line is the qubit number at which one case reaches the single-action-potential target $\etaV^{\text{target}}=\SI{1.05}{mV/\sqrt{Hz}}$. The circles mark the central estimate of \SI{0.14}{MHz} per $\VpMuM$, and the number beside each circle is the qubit number there. The solid red line is the measured device [Eq.~\eqref{eq:etaf} with $R=1$] and the dashed red line is the readout projected by Feder \textit{et al.} The black line is the photostability floor of Eq.~\eqref{eq:etaV_bleach} for a \SI{1}{s} record with a singlet-cycling readout ($\eta_{\rm det}=\SI{1}{\percent}$, $n_{\rm bleach}=\num{1e4}$), and the grey band around it spans the photon budget \num{8e3} to \num{3e4}. A record of \SI{60}{s} needs sixty times more qubits. The blue line is the same floor with the linewidth at its room-temperature lifetime limit (Sec.~\ref{sec:coherence}). The dotted line is the photon rate of the cycling ceiling [Eq.~\eqref{eq:etaf_shot} with $n=333$], which applies only within the sub-millisecond survival of a molecule. A point a factor $k$ above the black line has a sensitivity better than the target by a factor $\sqrt{k}$. The pale vertical band marks the estimated coefficient of Sec.~\ref{sec:estimate}, and the short mark at the bottom is the NV ground state. The grey region at the right marks coefficients that would broaden the ODMR line beyond \SI{66}{MHz} for a static disorder of \SI{30}{\VpMuM} or more. The bars at the right show the qubit numbers available at each measurement scale (Sec.~\ref{sec:N}).}
\end{figure*}

Figure~\ref{fig:map} shows how many qubits each readout tier needs to resolve one action potential, as a function of the Stark coefficient, at the most favorable room-temperature operating point with full polar order ($S_1=1$) and an embedded chromophore ($f=1$). Every line is the qubit number at which $\etaV$ of that tier reaches the single-action-potential threshold, and every line falls as $\dS^{-2}$.

The useful result here is the ladder of tiers and not any single line. With the measured device an oriented and embedded ensemble at the central estimate would need $3.3\times10^{15}$ molecules, which is far beyond any preparation. The projected readout of Feder \textit{et al.} lowers this to $1.3\times10^{10}$, which is still more than a tissue volume provides. The photon rate of the cycling ceiling would allow $N\approx4.5\times10^{2}$, but only for the fraction of a millisecond that a molecule survives at that rate. Between these extremes sits the line that actually governs a sustained measurement, which is photostability. At the central estimate a \SI{1}{s} record needs $N\approx3.0\times10^{6}$ molecules, which is a membrane patch of about \SI{300}{\micro m^2} at $\sigma=\SI{e4}{\micro m^{-2}}$. The requirement falls to $2.3\times10^{5}$ at the top of the estimated range and rises to $6.5\times10^{7}$ at its bottom. A \SI{60}{s} record needs sixty times more molecules. The shaded band around the photostability line spans the photon budget from \num{8e3} to \num{3e4} emitted photons, which is a factor of about four in $N$ and two in pixel side.

Two further features of the figure are relevant for the design of the sensor. If the line were narrowed to its room-temperature lifetime limit, the \SI{1}{s} requirement at the central estimate would fall to $4.1\times10^{3}$, which is the scale of a confocal spot. Coefficients above about \SI{1}{MHz} per $\VpMuM$ would bring the requirement below $6\times10^{4}$ without any such narrowing, but coefficients above about \SI{2}{MHz} per $\VpMuM$ conflict with the linewidth bound of Eq.~\eqref{eq:lwbound} unless the static disorder at the chromophore is below about \SI{30}{\VpMuM}. The grey region of the figure marks that conflict. A larger coefficient and a narrow line are therefore not independent wishes, and Sec.~\ref{sec:coherence} returns to the point.

\subsection{What the sensor needs}

\begin{figure*}[!t]
\centering
\includegraphics[width=\textwidth]{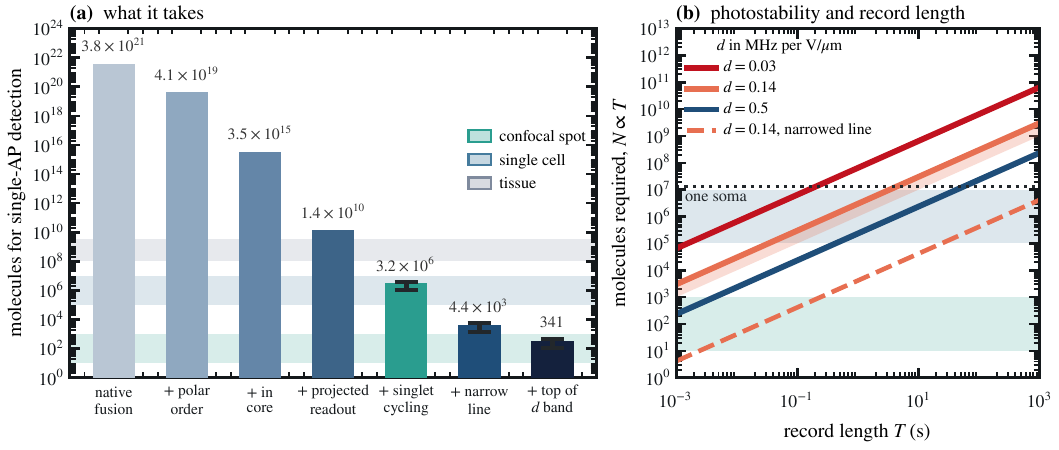}
\caption{\label{fig:path}Requirements. (a)~Molecules needed for single-action-potential detection over a \SI{1}{s} record at the central coefficient $\dS=\SI{0.14}{MHz}$ per $\VpMuM$ after successive improvements. The baseline is a native docked fusion ($f=\num{9e-3}$, the three-dimensional value on the head groups) with weak polar order ($S_1=0.1$) and the measured readout. The first two steps add full polar order ($S_1=0.97$) and move the chromophore into the core ($f=1$). The next two switch to the readout projected by Feder \textit{et al.} and then to a singlet-cycling readout at unit shelving efficiency, which reaches the photostability floor. The last two steps narrow the line to its room-temperature lifetime limit and raise the coefficient to the top of the estimated range. The error bars on the last three steps span the photon budget \num{8e3} to \num{3e4}. The bands mark a confocal spot, a single cell and tissue. (b)~Photostability-limited requirement versus record length [Eq.~\eqref{eq:Nreq}], with the same band on the central curve. The dotted line marks the pool of one soma at \SI{e4}{\micro m^{-2}}.}
\end{figure*}

Figure~\ref{fig:path}(a) breaks down the distance between a native construct and single-action-potential detection at the central estimate. It gives the ensemble size needed for a \SI{1}{s} record after each improvement. A docked fusion with weak polar order ($S_1=0.1$, an assumed baseline) and the measured readout would need about $4\times10^{21}$ molecules, which is a statement that the native protein is not a voltage sensor. Full polar order gains a factor of about 100. Embedding the chromophore gains a further $10^4$, and the projected readout gains $2.5\times10^5$, which still leaves $1.4\times10^{10}$. A singlet-cycling readout at unit shelving efficiency then reaches the photostability floor at $3.2\times10^{6}$. Narrowing the line to its room-temperature limit gives $4.4\times10^{3}$, and a coefficient at the top of the estimated range gives about $3\times10^{2}$.

Three important point to consider: embedding, the readout, and the linewidth. None of them is sufficient on its own and they act multiplicatively. %and not in competition.
This is the practical summary of the proposal. It also explains why the order of work matters. Embedding and polar order are protein engineering, the readout is optics and pulse sequencing, and the linewidth is spin physics. The first two have to be secured before the third is worth pursuing, because a narrow line on a badly placed chromophore buys nothing.

Figure~\ref{fig:path}(b) shows the record-length scaling of Eq.~\eqref{eq:Nreq}. At the central estimate the pool of one soma, which is $1.3\times10^{7}$ molecules, supports about four seconds of continuous recording at single-action-potential sensitivity. Protein turnover refreshes that pool, so the limit is a rate and not a hard stop.

\subsection{The linewidth}
\label{sec:coherence}

\begin{figure*}[!t]
\centering
\includegraphics[width=\textwidth]{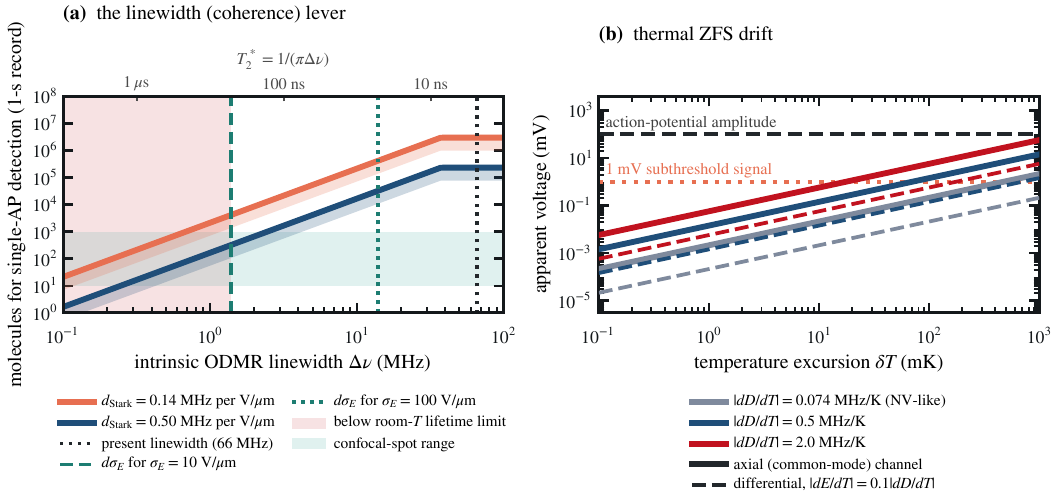}
\caption{\label{fig:limits}Linewidth lever and thermal systematics. (a)~Molecules needed for single-action-potential detection over a \SI{1}{s} record at the photostability floor versus the intrinsic linewidth $1/(\pi T_2^*)$, for two coefficients with $f=1$ and $S_1=1$. Each curve uses the better of slope detection on the present line and a Ramsey readout [Eq.~\eqref{eq:ramsey}], and carries the photon-budget band \num{8e3} to \num{3e4}. Ideal slope detection on a narrowed line would lower the curves by about a factor of three. The dotted line marks the present linewidth. The shaded region lies below the room-temperature lifetime limit set by $T_1\approx\SI{0.11}{\micro s}$. The vertical lines mark the Stark-broadening floor $\dS\sigma_E$ for $\sigma_E=10$ and \SI{100}{\VpMuM} at the central coefficient. The top axis gives $T_2^*$. (b)~Apparent voltage produced by a temperature excursion $\delta T$ at $\dS=\SI{0.14}{MHz}$ per $\VpMuM$. The three values of $\lvert dD/dT\rvert$ span the NV value of \SI{74.2(7)}{kHz/K}~\cite{Acosta2010,Acosta2011erratum} and more temperature-sensitive molecular cases. Solid lines show the axial (common-mode) channel, and dashed lines show the differential channel for an assumed $\lvert dE/dT\rvert=0.1\lvert dD/dT\rvert$.}
\end{figure*}

Every sensitivity above is proportional to the linewidth $\Delta\nu$, so $N_{\rm req}\propto\Delta\nu^2$ [Eq.~\eqref{eq:Nreq}] and the pixel side is proportional to $\Delta\nu$. The linewidth is therefore the strongest remaining lever, and it is worth asking how far it can be pushed. A narrower line can be exploited either by slope detection or by a coherent Ramsey readout. For the FPSQ the cycle time is dominated by initialization and readout, so the number of detected photons per cycle is fixed and not the time. At fixed photon number, a Ramsey fringe read at the optimal free evolution $\tau=T_2^*$ improves on slope detection on the present line by
\begin{equation}
\frac{\etaV^{\text{Ramsey}}}{\etaV^{\text{CW}}}\simeq\frac{e}{2\mathcal{P}_F}\,\frac{T_{2,\text{CW}}^{*}}{\min(T_2^{*},\tau_{\text{sig}})},\qquad
T_{2,\text{CW}}^{*}=\frac{1}{\pi\,\Delta\nu},
\label{eq:ramsey}
\end{equation}
where $T_2^*$ is the intrinsic dephasing time, $T_{2,\rm CW}^*=\SI{4.8}{ns}$ is the value implied by the present line and $\tau_{\rm sig}\approx\SI{1}{ms}$ caps the useful evolution. A coherent readout pays off only if $T_2^*$ exceeds $1.77\,T_{2,\rm CW}^*\approx\SI{8.5}{ns}$. The familiar scaling with $\sqrt{T_{2,\rm CW}^*/T_2^*}$ applies only when the free evolution dominates the cycle (Supplementary Sec.~\ref{sec:ramsey_supp}). Ideal slope detection on a line narrowed to $1/(\pi T_2^*)$ would do better than Eq.~\eqref{eq:ramsey} by the factor $e/2\mathcal{P}_F\approx1.8$ in $\etaV$. We quote the Ramsey estimate because it is the more conservative of the two.

Two physical limits bound this lever at room temperature. The first is spin-lattice relaxation. The relaxation rate measured below room temperature follows $1/T_1=AT+BT^7$ with $A=\SI{43(8)}{s^{-1}K^{-1}}$ and $B=\SI{4.7(7)e-11}{s^{-1}K^{-7}}$~\cite{Feder2025}. Extrapolated to \SI{293}{K} it gives $T_1\approx\SI{0.11}{\micro s}$. Then $T_2^*\leq2T_1\approx\SI{0.23}{\micro s}$, and the line cannot be narrower than about \SI{1.4}{MHz}, which is 48 times below the present width. Feder \textit{et al.} note that the fit reproduces their data only when both amplitudes are free and that the mechanisms are not yet identified, and the fitted form returns \SI{226}{\micro s} at \SI{80}{K} against the measured \SI{141(5)}{\micro s}, so the extrapolation is uncertain by at least a factor of two. At this limit Eq.~\eqref{eq:ramsey} gives a 27-fold gain in $\etaV$ and a 725-fold reduction of $N_{\rm req}$ [Fig.~\ref{fig:limits}(a)]. The second limit is the static electrostatic disorder behind Eq.~\eqref{eq:lwbound}, which adds $\dS\sigma_E$ to the inhomogeneous width. Once this term dominates, $\etaV\propto\Delta\nu/\dS\approx\sigma_E$ no longer depends on the Stark coefficient, and the figure of merit becomes the ratio of the signal field to the disorder field at the chromophore. At $\dS=\SI{0.14}{MHz}$ per $\VpMuM$, narrowing the line to the lifetime limit requires a static disorder below about \SI{10}{\VpMuM} together with suppression of hyperfine broadening. Feder \textit{et al.} expect deuteration of nearby protons to extend the coherence time toward \SI{100}{\micro s} at liquid-nitrogen temperature~\cite{Feder2025}, and the same substitution is the natural first step here.

There is also a tension in the platform that the linewidth makes visible. The highest contrast and the longest coherence have been measured at \SI{80}{K}, while the application lives at physiological temperature. Room-temperature operation gives \SI{8}{\percent} contrast instead of \SI{20}{\percent} and a resonance that is far from its lifetime limit. It also uses a different readout sequence, in which the microwave drive follows the \SI{912}{nm} pulse rather than preceding it (Sec.~\ref{sec:oadf}), so a Ramsey readout at room temperature would need a sequence that does not yet exist. A recent relaxometry analysis of the same platform reaches a related conclusion from the relaxation side, finding that Raman-dominated spin-lattice relaxation is the binding constraint on room-temperature operation~\cite{Raghuvanshi2026}. Our analysis does not treat this as decisive, because the photostability floor is reached with the room-temperature contrast and with slope detection alone, but it does mean that every improvement in the room-temperature line is worth two improvements elsewhere.

Multipulse decoupling does not help with spontaneous activity. An action potential of unknown timing is quasi-static on the time scale of any decoupling sequence, so the pulses would refocus the signal together with the noise. For stimulus-locked events of known timing, an echo with the event confined to one free-evolution interval refocuses static inhomogeneity and keeps the phase acquired from the transient, as in the electric-field echo of Eq.~\eqref{eq:lefe}. The relevant time is then $T_2$, which at room temperature is also bounded by $2T_1$.

\subsection{Performance as a voltage imager}
\label{sec:imaging}

\begin{figure*}[!t]
\centering
\includegraphics[width=\textwidth]{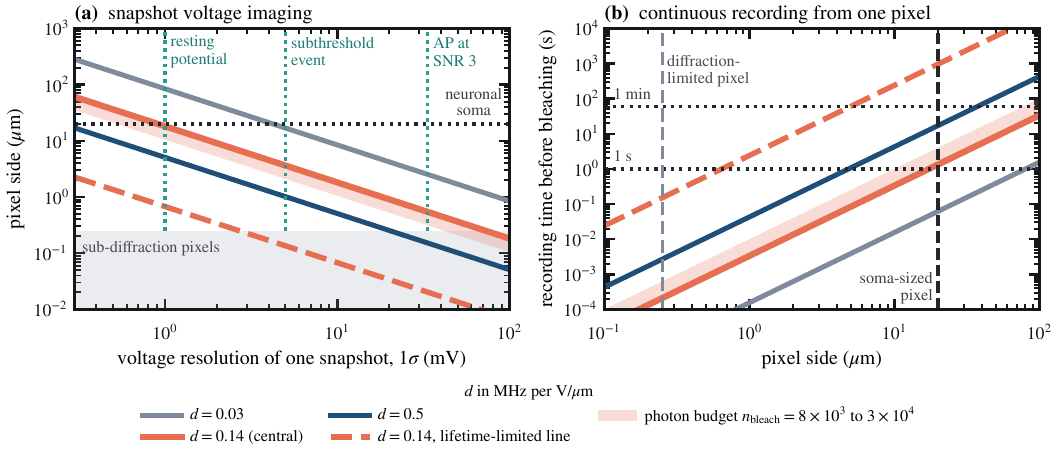}
\caption{\label{fig:imaging}Performance of the proposed sensor as a voltage imager, for an oriented ($S_1=1$) and embedded ($f=1$) construct at an expression density $\sigma=\SI{e4}{\micro m^{-2}}$. Both panels use the singlet-cycling readout and the photostability limit of Eq.~\eqref{eq:etaV_bleach}, and the pixel side follows Eq.~\eqref{eq:pixel}. The shaded band on the central-coefficient curve spans the photon budget \num{8e3} to \num{3e4} emitted photons. (a)~Side of the square pixel whose molecules resolve a given voltage at one standard deviation in a single snapshot in which they emit all of their photons before bleaching. Vertical lines mark the resting potential at \SI{1}{mV} accuracy, a \SI{5}{mV} subthreshold event and one action potential at a signal-to-noise ratio of 3. The shaded horizontal band marks pixels below the diffraction limit, and the dotted line marks the diameter of a neuronal soma. (b)~Seconds of continuous recording at single-action-potential sensitivity that one pixel sustains before its molecules bleach, without replenishment. Curves in both panels are the bottom, center and top of the estimated coefficient range, and the dashed curve is the central coefficient with the linewidth at its room-temperature lifetime limit. All pixel sides scale as $\sigma^{-1/2}$ and all recording times as $\sigma$.}
\end{figure*}

The numbers above are ensemble sizes. For an imaging instrument the same physics is better expressed as a pixel size, a voltage resolution and a recording time. Figure~\ref{fig:imaging} presents the proposal in that form, using Eq.~\eqref{eq:pixel} with $\sigma=\SI{e4}{\micro m^{-2}}$ and an oriented, embedded construct.

Consider first a single snapshot. A triggered event of about \SI{1}{ms} is short enough that a molecule can emit all of its photons before bleaching within it, which gives $\eta_{\rm det}n_{\rm bleach}\approx100$ detected photons. One molecule then resolves \SI{1.8}{V} at one standard deviation at the central coefficient. A single molecule therefore cannot serve as a voltmeter, and a useful measurement must combine the signals of all molecules within a pixel. Because the resolution improves as the square root of the number of molecules, the pixel side scales inversely with the voltage resolution, which is the unit slope of Fig.~\ref{fig:imaging}(a). At the central coefficient a pixel \SI{0.55}{\micro m} across resolves \SI{33}{mV}, which is one action potential at a signal-to-noise ratio of 3. A pixel \SI{3.6}{\micro m} across resolves \SI{5}{mV}, which is the scale of a subthreshold event. A pixel \SI{18}{\micro m} across resolves \SI{1}{mV}, which is the accuracy that an absolute resting-potential measurement needs. The first of these is about twice the diffraction limit, so single-action-potential detection in one snapshot sits just beyond what a conventional microscope resolves.

At the bottom of the estimated range the same three pixels grow to 2.5, 17 and \SI{85}{\micro m}, so a pessimistic coefficient confines resting-potential accuracy to a field of several somata. At the top of the range they shrink to 0.15, 1.0 and \SI{5.1}{\micro m}, and single-action-potential detection then fits inside a diffraction-limited pixel. If the resonance is narrowed to its room-temperature lifetime limit, the central-coefficient numbers become 0.020, 0.14 and \SI{0.68}{\micro m}, so even a \SI{1}{mV} snapshot would approach a diffraction-limited pixel.

A snapshot of this kind consumes the molecules it uses, so the second question is how long a pixel can be read continuously. Figure~\ref{fig:imaging}(b) answers it at single-action-potential sensitivity and without replenishment. At the central coefficient a diffraction-limited pixel lasts a fraction of a millisecond, a pixel \SI{1}{\micro m} across lasts \SI{3.4}{ms}, a pixel \SI{5}{\micro m} across lasts \SI{84}{ms} and a pixel the size of a soma lasts about \SI{1.3}{s}. At the top of the estimated range these times become 43, \SI{1080}{ms} and \SI{17}{s}. With a lifetime-limited line at the central coefficient they become \SI{2.4}{s}, \SI{61}{s} and about \SI{16}{min}. Lateral diffusion extends all of them, since it exchanges the molecules of a confocal spot within milliseconds to a few hundred milliseconds and draws on the whole pool of the cell (Sec.~\ref{sec:N}).

Taken together these two panels describe the instrument that the proposal leads to. Spatial resolution in a single shot is good and is set by the microscope as much as by the sensor. Sustained recording is what costs photons, and the cost is paid in area. A measurement that wants both fine pixels and long records has to buy them with a narrower line, a larger coefficient or a higher expression density, and the required combination can be read directly off Fig.~\ref{fig:imaging}. The natural operating point of the sensor is therefore not fast spiking at micrometer resolution. It is a calibrated reading of a slowly varying potential from a pixel of several micrometers, repeated over a field of view. That is close to what absolute-voltage imaging needs and far from what a GEVI does well.

\section{Discussion}
\label{sec:discussion}

\subsection{Systematic errors and the preferred readout channel}
\label{sec:systematics}

A voltage sensor is only as good as its systematic errors, and three of them are quite specific to this modality.

\paragraph*{Thermal drift of the ZFS.} A change in temperature shifts the ZFS and mimics a voltage, $\delta V_{\rm th}=(dD/dT)\,\delta T/(df/dV)$. At the central coefficient and with the NV value $\lvert dD/dT\rvert=\SI{74.2(7)}{kHz/K}$, measured over \SIrange{280}{330}{K}~\cite{Acosta2010,Acosta2011erratum}, an excursion of \SI{1}{mK} produces \SI{2}{\micro V} and one of \SI{10}{mK} produces \SI{21}{\micro V}. These values are negligible next to an action potential and small even next to a \SI{1}{mV} resting-potential measurement. A scaffold with \SI{2}{MHz/K} and an excursion of \SI{100}{mK} would produce \SI{6}{mV}, which is comparable to subthreshold signals [Fig.~\ref{fig:limits}(b)]. The sensitivity of the ZFS of this protein to temperature has not been measured, so the uncertainty here is real.

The tensor structure of the Stark response provides the remedy. A temperature change that shifts only $D$ displaces both lines together, in the same way as the axial response of Eq.~\eqref{eq:axial}. Reading the splitting $f_+-f_-=2E$ rejects it to first order, and the same rejection applies to hydrostatic pressure and isotropic strain. In a rhombic molecular triplet $E$ also depends on temperature, so the rejection is only partial. Its degree is set by the ratio $\lvert dE/dT\rvert/\lvert dD/dT\rvert$, which has not been measured for the FPSQ. For the NV center the same work reports a fractional dependence $dE/(E\,dT)=\SI{-1.4(3)e-4}{K^{-1}}$ with $E$ between 4 and \SI{11}{MHz}~\cite{Acosta2010}, which puts $\lvert dE/dT\rvert$ near \SI{1}{kHz/K}, or 1 to \SI{2}{\percent} of $\lvert dD/dT\rvert$. Our assumed ratio of \SI{10}{\percent} is therefore conservative by about an order of magnitude if the protein behaves like the NV center. We prefer the differential channel because it rejects common-mode drift and not because its Stark coefficient is necessarily larger. The measurement that separates $\bm a$ from $\bm b$ also shows which channel a given construct realizes.

\paragraph*{The membrane dipole potential.} Lipid bilayers carry a dipole potential that is positive in the hydrocarbon interior and is usually quoted at a few hundred millivolts for phosphatidylcholine. Reported values depend on the method used, so this offset is itself uncertain (see Refs.~\cite{Clarke2001,Gross1994} for a review and a fluorescence measurement). If a few hundred millivolts drop across an interfacial layer about one nanometer thick, the field is of the order of $10^{8}$ to \SI{e9}{V/m}, and we use this range as an order-of-magnitude estimate of our own. A chromophore in the interfacial region therefore sits in a static field four to forty times larger than the action-potential field. At the central coefficient this shifts the ZFS by $\dS\mathcal{E}_{\rm dip}$, which is about \SIrange{14}{140}{MHz}. Near the midplane of the bilayer the dipole potential is nearly flat and the offset is much smaller. The offset is static and does not affect the detection of transients. Its spatial variation broadens the line, however, and its slow drift with cholesterol content and lipid packing appears as a slow apparent voltage. For a sensor whose purpose is absolute measurement this is the systematic error that matters most, and it has to be calibrated and not ignored.

The same effect also offers a calibration that needs no electrode. The ZFS of an embedded construct differs from that of the same construct in solution by $\dS\mathcal{E}_{\rm dip}$, and phloretin or cholesterol changes $\mathcal{E}_{\rm dip}$ in a controlled way. A construct can therefore be calibrated against a field that the membrane itself provides.

\paragraph*{Local charges and the fixed field of the protein.} A single elementary charge at a distance of \SI{1}{nm} in a medium of relative permittivity 4 produces a field of about \SI{360}{\VpMuM}. At the central coefficient this shifts the ZFS by about \SI{50}{MHz}, which equals the shift of about 14 action potentials. Charged side chains, bound ions and the internal field of the protein therefore set a static offset that is much larger than the signal, and its variation between molecules broadens the line. A transient is unaffected by a static offset, but an absolute voltage is not. An absolute reading would need a calibration of that offset for the construct, for example by a measurement at known membrane potential.

\paragraph*{Photobleaching.} In this analysis photobleaching is the resource that ultimately limits the sensor (Sec.~\ref{sec:photon}). Feder \textit{et al.} reach the same conclusion for their own platform and name photobleaching as its biggest limitation~\cite{Feder2025}. Its cost is set by initialization and not by the readout, so every protocol based on intersystem crossing pays it [Eq.~\eqref{eq:init}]. The singlet-cycling readout is valuable because it is the only one that turns this cost into signal. The cost also grows with record length [Eq.~\eqref{eq:Nreq}], which makes long and DC-coupled recordings expensive. At the central coefficient, resolving \SI{1}{mV} once uses all the photons available from about $3\times10^6$ molecules. Some relief may come from the \SI{912}{nm} light that the readout already uses, since near-infrared co-illumination reduces the bleaching of several green and yellow fluorescent proteins in cells by re-exciting the triplet and inducing RISC~\cite{Ludvikova2024}. A joint optimization of brightness, shelving efficiency and bleaching needs photophysical cross sections that are not yet available for this system.

\paragraph*{Further effects that are not quantified here.} Optical heating by the excitation and microwave fields acts through the same temperature coefficient as thermal drift, and it has to be bounded for the chosen construct. Slow drift in the gain of the optical or microwave channel changes the contrast and mimics a signal when the line is read at a single frequency, which is why the two-point readout of Supplementary Sec.~\ref{sec:readout_supp} is attractive. Spectral diffusion, meaning fluctuations of the resonance caused by charges and conformational changes near the chromophore, adds to the linewidth in a way that we do not model. Finally, the polarization of the excitation light and of the microwave field weights the orientation distribution of an ordered sample. This photoselection enters the averages of Sec.~\ref{sec:orient} and the electric-field echo of Supplementary Sec.~\ref{sec:lefe}, so a measurement on an ordered sample has to account for it.

\subsection{Approximations}
\label{sec:approx}

Several approximations enter the analysis and it is useful to state what each one might change in the claims.

The figures use the NV form of the Stark tensor, Eq.~\eqref{eq:HS}. The general coupling of Eq.~\eqref{eq:general} changes how the response divides between the common-mode and differential channels. It does not change the central results, which depend only on the projected magnitude $\dS$ and on the odd parity of the first-order shift.

The OADF rate model is illustrative, and only $C$, $\Delta\nu$ and photon numbers enter $\etaV$. The contrast of a singlet-cycling readout is not known. We keep $C=\SI{8}{\percent}$, and $N_{\rm req}$ scales as $C^{-2}$. The Ramsey estimate of Eq.~\eqref{eq:ramsey} assumes that the measured room-temperature contrast is the depth of a saturated line, so that a coherent fringe swings over twice that value. If the measured contrast already corresponds to full population transfer, the lifetime-limited requirements quoted above are four times larger (Supplementary Sec.~\ref{sec:ramsey_supp}).

The three-dimensional electrostatic model treats the barrel as a uniform and uncharged low-dielectric cylinder. The charges of the protein, internal water and the atomistic structure of the head-group region change the numbers at the level of tens of percent, and the local-field correction at the chromophore is of order one. The hierarchy of Fig.~\ref{fig:screen}(c), which spans two decades, is not sensitive to these details.

The identification $\etaf^0=\gamma_e\etaB^0$ holds to order of magnitude, and the shot-noise floor of the present device depends on its cycle time and contrast. Neither enters the photostability-limited results, which use photon numbers directly. We use $\Delta\nu=\SI{66}{MHz}$, the full width implied by the fitted half width of Ref.~\cite{Feder2025} at \SI{80}{K} (Sec.~\ref{sec:oadf}). A different measured width rescales $N_{\rm req}$ by $\Delta\nu^2$ and the bound of Eq.~\eqref{eq:lwbound} by $\Delta\nu$, and a room-temperature measurement of the zero-field width is the single cheapest way to sharpen every number in this paper. We take $n_{\rm bleach}=\num{1e4}$ emitted photons for every protocol, with the band \num{8e3} to \num{3e4} shown in the figures, and the requirement scales as $1/(\eta_{\rm det}n_{\rm bleach})$. The imaging numbers of Sec.~\ref{sec:imaging} in addition assume $\sigma=\SI{e4}{\micro m^{-2}}$, and they scale as stated in the caption of Fig.~\ref{fig:imaging}.

The largest uncertainty remains the Stark coefficient. The scaling laws that structure our conclusions hold even where a single number is uncertain by an order of magnitude.

The photon shot-noise form used for the sensitivity assumes independent Poisson photon counts. A readout that cycles the singlet manifold emits its photons in bursts, and a simple burst model gives a Fano factor of about 3 to 5 for the detected counts (Supplementary Sec.~\ref{sec:fano}). A Fano factor $F$ raises every molecule number quoted here by the factor $F$ and every pixel side by $\sqrt{F}$, so it is not a small correction. We have not propagated it through the figures and regard it as an open limitation of the present estimate. A direct calculation or measurement of the burst statistics of the chosen readout protocol is needed.

\subsection{Relation to electrochromic dyes and genetically encoded indicators}

The proposed sensor is an electrochromic voltage sensor with a spin readout. Electrochromic dyes of the ANEP and ANNINE families report the membrane potential through a Stark shift of their optical transition. They work because they are amphiphiles that place their chromophore in the field-bearing core with a defined orientation~\cite{Loew1978,Fromherz2008}. Semiconductor nanorods report it through the quantum-confined Stark effect~\cite{BarElli2018,Kuo2018} and rely on insertion into the membrane with a defined orientation to meet the same two conditions~\cite{ParkWeiss2017,Park2018}. An FPSQ sensor has to meet the conditions of embedding and polar order in the same way, and the analysis above is in that sense a translation of dye and nanoparticle design rules into protein engineering. The difference is the observable. A dye reports the field as a change in its optical spectrum, and the FPSQ reports it as a shift of a spin resonance.

Table~\ref{tab:compare} compares the three approaches. For fast detection the established methods are far ahead. Both resolve single action potentials in single trials with a simple optical setup, whereas the FPSQ requires microwaves, a second laser and, at the central coefficient, a pixel of several micrometers for a one-second record. We do not expect the FPSQ to become a better spike detector.

What the FPSQ offers is a different measurement. Its readout is a frequency referenced to the ZFS, so it is insensitive to the intensity artifacts that dominate systematic error in intensity-based imaging, which include bleaching, illumination drift, changes of focus and differences in expression level. This is the same reason that lifetime-based readouts are used for absolute voltage~\cite{Hou2014,Brinks2015,LazzariDean2019}, and a line position is a cleaner version of the same idea. The sensor is also read with the tools of pulsed magnetic resonance, so echoes and decoupling sequences are available for suppressing drift. Its most realistic use is the calibrated measurement of slowly varying potentials, for example resting potentials, subthreshold shifts and the potentials of organelle membranes~\cite{Zorova2018,Gerencser2012,LazzariDean2021}. In these measurements absolute accuracy matters more than bandwidth, which is exactly where the photostability analysis of Sec.~\ref{sec:imaging} places the sensor.

\begin{table*}[t]
\caption{\label{tab:compare}Projected FPSQ Stark sensor compared with established optical voltage indicators. The FPSQ figures are projections of this work for an oriented and embedded construct at room temperature, at the central coefficient $\dS=\SI{0.14}{MHz}$ per $\VpMuM$ (range 0.03 to 0.5), with a singlet-cycling readout at the photostability floor and an expression density $\sigma=\SI{e4}{\micro m^{-2}}$. The other columns summarize established experimental performance.}
\begin{ruledtabular}
\small
\setlength{\tabcolsep}{2pt}
\begin{tabular}{@{}llll@{}}
&
\parbox[t]{0.22\textwidth}{\textbf{FPSQ Stark sensor} (proposed)}
&
\parbox[t]{0.24\textwidth}{\textbf{Electrochromic dye} (ANEP, ANNINE)~\cite{Loew1978,Fromherz2008,KuhnRoome2019}}
&
\parbox[t]{0.24\textwidth}{\textbf{GEVI} (for example ArcLight, ASAP)~\cite{Jin2012,StPierre2014}}
\\
\colrule
\parbox[t]{0.20\textwidth}{Transduction} &
\parbox[t]{0.22\textwidth}{Stark shift of triplet ZFS read as an ODMR frequency} &
\parbox[t]{0.24\textwidth}{Stark shift of optical transition read as intensity or ratio} &
\parbox[t]{0.24\textwidth}{Voltage-driven conformational change read as fluorescence intensity}
\\
\parbox[t]{0.20\textwidth}{Response per \SI{100}{mV}} &
\parbox[t]{0.22\textwidth}{Line shift of about \SI{3.5}{MHz}, about one twentieth of the linewidth} &
\parbox[t]{0.24\textwidth}{Of the order of \SI{10}{\percent} $\Delta F/F$ per \SI{100}{mV} for ANEP-type dyes, and several tens of percent for ANNINE-type dyes under optimized conditions} &
\parbox[t]{0.24\textwidth}{About \SIrange{10}{40}{\percent} $\Delta F/F$}
\\
\parbox[t]{0.20\textwidth}{One action potential} &
\parbox[t]{0.22\textwidth}{Pixel \SI{0.55}{\micro m} across in one snapshot. Pixel \SI{17}{\micro m} across for a \SI{1}{s} record} &
\parbox[t]{0.24\textwidth}{Resolved in a single trial} &
\parbox[t]{0.24\textwidth}{Resolved in a single trial}
\\
\parbox[t]{0.20\textwidth}{Resting potential to \SI{1}{mV}} &
\parbox[t]{0.22\textwidth}{Pixel \SI{18}{\micro m} across in one snapshot, and \SI{0.68}{\micro m} with a lifetime-limited line} &
\parbox[t]{0.24\textwidth}{Needs a calibration against an electrode} &
\parbox[t]{0.24\textwidth}{Needs a calibration for each cell}
\\
\parbox[t]{0.20\textwidth}{Absolute calibration} &
\parbox[t]{0.22\textwidth}{Frequency observable that needs a calibrated $\dS$} &
\parbox[t]{0.24\textwidth}{Needs ratiometric calibration} &
\parbox[t]{0.24\textwidth}{Needs calibration for each cell}
\\
\parbox[t]{0.20\textwidth}{Insensitivity to intensity artifacts} &
\parbox[t]{0.22\textwidth}{Yes, through the frequency readout} &
\parbox[t]{0.24\textwidth}{Partial, through ratiometry} &
\parbox[t]{0.24\textwidth}{No}
\\
\parbox[t]{0.20\textwidth}{Genetic targeting} &
\parbox[t]{0.22\textwidth}{Yes} &
\parbox[t]{0.24\textwidth}{No, exogenous stain} &
\parbox[t]{0.24\textwidth}{Yes}
\\
\parbox[t]{0.20\textwidth}{Instrument} &
\parbox[t]{0.22\textwidth}{Microscope with microwave delivery, \SI{488}{nm} excitation and a \SI{912}{nm} pump} &
\parbox[t]{0.24\textwidth}{Standard fluorescence microscope} &
\parbox[t]{0.24\textwidth}{Standard fluorescence microscope}
\\
\parbox[t]{0.20\textwidth}{Main obstacle} &
\parbox[t]{0.22\textwidth}{Chromophore outside the core, photostability and a small $\dS$} &
\parbox[t]{0.24\textwidth}{Nonspecific staining and internalization} &
\parbox[t]{0.24\textwidth}{Absolute calibration and kinetics}
\\
\end{tabular}
\end{ruledtabular}
\end{table*}

\subsection{What the instrument would look like}

The experimental requirements of the proposed sensor are modest, and every component already exists in quantum-sensing or fluorescence laboratories. The singlet-cycling readout needs excitation intensities of the order of $10^{5}$ to \SI{e6}{W/cm^2}, which are routine in single-molecule microscopy but must be checked against the photobleaching budget, and a $\pi$ pulse across a \SI{66}{MHz} line needs a microwave field of the order of \SI{1}{mT}. Both figures are order-of-magnitude estimates. The sample needs a construct that places the chromophore in or at the membrane with polar order. The microscope needs microwave delivery, which in practice is a stripline or a loop near the sample, and this is standard in wide-field NV magnetometry~\cite{Levine2019,Barry2020}. The excitation path needs \SI{488}{nm} light for initialization and a \SI{912}{nm} pulse for the OADF readout. The detection path is an ordinary fluorescence path, since the signal is delayed fluorescence in the visible. A microwave frequency is parked on the flank of the resonance and the fluorescence is recorded as the potential changes, which is slope detection as described in Sec.~\ref{sec:oadf}. Nothing here needs cryogenics, a vacuum or a diamond. The demanding parts are the protein construct and the shelving efficiency of the readout, which are the subjects of design rules DR1 to DR3 below.

\subsection{Design rules}

The analysis yields six design rules, listed in order of their effect on the required ensemble.

\emph{(DR1) Bring the chromophore into the field-bearing core.} A docked chromophore sees $10^{-3}$ to $10^{-1}$ of the core field, the outer bounds of the geometries and uncertainties examined in Fig.~\ref{fig:screen}(c), which raises $N_{\rm req}$ by a factor of $10^{2}$ to $10^{6}$ ($10^{2}$ to $10^{5}$ for the native fusions shown there). The most direct route is a transmembrane $\beta$-barrel scaffold. De novo transmembrane barrels have been designed~\cite{Vorobieva2021}, and so have de novo barrels that bind and activate an analog of the GFP chromophore~\cite{Dou2018}. Combining the two would place an FPSQ-like chromophore near the midplane of the bilayer. Whether such a construct keeps the triplet yield, ZFS and OADF of EYFP is unknown, and that question is the single most valuable experiment in the whole programme. Transplanting the EYFP fold into a membrane-spanning topology would be a larger task. Placing the chromophore-forming tripeptide in a transmembrane helix is not viable, because maturation of the chromophore requires the folded barrel. An intermediate route follows from Fig.~\ref{fig:screen}(c). A barrel engineered to dock side-on and to penetrate the head-group region partly would recover $f\approx0.1$ to 0.2 without full embedding, and that alone is worth two to four decades in $N_{\rm req}$ over a loosely tethered fusion. The membrane-insertion strategies developed for semiconductor voltage nanosensors are a useful guide to the same problem~\cite{ParkWeiss2017,Park2018}.

\emph{(DR2) Engineer polar order with the chromophore plane containing the membrane normal.} A defined topology is necessary but not sufficient, and a rigid attachment is needed to turn it into $S_1$ close to one (Sec.~\ref{sec:orient}). A field normal to the chromophore plane produces no first-order shift in the planar limit (Sec.~\ref{sec:ham}), so the plane should contain the membrane normal. Polarization microscopy~\cite{Lazar2011} tests the alignment, and the sign-reversal test of P1 below tests the polarity.

\emph{(DR3) Reach the photostability floor with a singlet-cycling readout and efficient shelving.} The present readout is far from the photon ceiling, and the projection of Feder \textit{et al.} alone leaves $N_{\rm req}\approx10^{10}$ at the central coefficient. The floor of Eq.~\eqref{eq:etaV_bleach} is reached only when every initialization photon is counted. This requires both efficient shelving and a readout of the singlet cycling that follows RISC~\cite{Feder2025,FederPC}.

\emph{(DR4) Narrow the line.} The requirement scales as $\Delta\nu^2$, and the room-temperature lifetime limit lies 48 times below the present width. The relevant targets are smaller hyperfine and electrostatic inhomogeneity, through deuteration and a more rigid and homogeneous chromophore pocket, and slower Raman spin-lattice relaxation, which sets $T_1$ at room temperature (Sec.~\ref{sec:coherence}).

\emph{(DR5) Increase photostability and plan the photon yield.} The requirement scales as $T/n_{\rm bleach}$. Photostable variants, near-infrared co-illumination~\cite{Ludvikova2024} and lateral exchange with the pool of the cell all extend the usable record. Experiments should be designed around stimulus-locked events and short records, and a slow measurement should be built as a series of snapshots and not as one long integration.

\emph{(DR6) Seek a larger Stark coefficient only together with a homogeneous pocket.} A larger $\dS$ lowers $N_{\rm req}$ as $\dS^{-2}$ only while the disorder of the protein does not dominate the linewidth. Beyond $\dS\approx\Delta\nu_0/\sigma_E$, where $\Delta\nu_0$ is the linewidth without Stark broadening, the gain disappears (Sec.~\ref{sec:coherence}). Tuning the triplet manifold toward a smaller $T_1$ to $T_2$ gap or a larger transition dipole must therefore go together with a more homogeneous electrostatic environment of the chromophore.

\subsection{Testable predictions}
\label{sec:predictions}

\emph{(P1) Linear response and sign reversal.} An oriented membrane ensemble should show a line shift that is linear in the applied potential and reverses sign with its polarity. A randomly oriented or apolar ensemble of the same construct should show no first-order shift. It should show only a symmetric broadening whose variance grows quadratically with the field [Eqs.~\eqref{eq:mean0} and \eqref{eq:var}], or a symmetric splitting if it is aligned. Sign reversal is the operational signature of polar order and it should be the first test performed on any construct.

\emph{(P2) Measuring the coefficient without orientational order.} Two experiments measure $\dS$ in samples that need no membrane and no living cells. The first is an electric-field spin echo in frozen solution at \SI{80}{K}, which gives $\lvert\bm a\pm\bm b\rvert$ for each line from the first zero of Eq.~\eqref{eq:lefe}. Fields of \SIrange{1}{10}{\VpMuM} and pulses shorter than about \SI{1}{\micro s} fit within the measured Hahn-echo time. Synchronizing the field polarity with a decoupling sequence extends the reach toward the CPMG coherence time of \SI{16(2)}{\micro s}~\cite{Feder2025}. The second is an internal-field calibration. GFP-family variants that share the chromophore have internal fields at the chromophore that an all-optical analysis has estimated and that differ between variants~\cite{Drobizhev2015}. The slope of their triplet ZFS against this field gives the projection of the Stark vector on the direction of $\Delta\mu$. Chemical differences between variants also shift the ZFS, so the calibration needs a series of variants with similar chromophore surroundings, such as the groups defined in Ref.~\cite{Drobizhev2015}. The variation of their ODMR linewidths tests Eq.~\eqref{eq:lwbound} at the same time. A single-crystal sample would also resolve the orientation of the tensor. A calibrated field applied to a solution cannot shift the line centers to first order [Eq.~\eqref{eq:mean0}], and this is worth stating because it is the experiment one would otherwise try first.

\emph{(P3) Depth and docking dependence.} Constructs that place the chromophore at different depths or in different docking geometries should follow Fig.~\ref{fig:screen}. Docked chromophores should show the predicted dependence on ionic strength, and embedded ones should not. This is a clean test of the electrostatics and it also measures $f$ for a real construct, which is otherwise the least certain factor in Eq.~\eqref{eq:etaV}.

\emph{(P4) Room-temperature linewidth and relaxation.} The room-temperature ODMR linewidth, $T_1$ and $T_2^*$ of the FPSQ in its target environment set $N_{\rm req}$ quadratically through Eq.~\eqref{eq:ramsey}. The zero-field width at room temperature is the single measurement that would most improve the projections of this paper, because every requirement here scales as its square and the value we use is extrapolated from a \SI{80}{K} fit. Measuring $T_1(T)$ across the Raman regime tests the extrapolation to \SI{0.11}{\micro s}.

\emph{(P5) Dipole-potential offset.} An oriented and embedded construct should show a static ZFS shift relative to solution of $\dS\mathcal{E}_{\rm dip}$. For an interfacial chromophore this offset is tens of MHz at the central coefficient, and cholesterol or phloretin should modulate it. This prediction doubles as the electrode-free calibration described in Sec.~\ref{sec:systematics}.

\subsection{Falsification}

\emph{Orientation is a hard test.} If a membrane-targeted construct has $S_1\approx0$, its ensemble first-order response vanishes exactly [Eq.~\eqref{eq:mean0}], whatever the coefficient, the qubit number or the readout. This follows from symmetry, and a null result in the sign-reversal test (P1) would establish it. No improvement in photons or in coherence can repair it.

\emph{Embedding is the main practical gate.} Its failure is not a strict falsification, but it changes what the sensor is. At the central coefficient and the photostability floor, a docked chromophore with $f\approx\num{9e-3}$ would need about $3.5\times10^{10}$ oriented molecules for a \SI{1}{s} record. The best side-on geometry, with $f\approx0.2$, would need about $6.7\times10^{7}$, which is the membrane of several somata. A sensor in that condition would still work, but it would read the average potential of a group of cells and not the potential at a chosen position. What a failure to embed forbids is therefore not the measurement in general. It is the measurement that motivates the platform in the first place, which is a calibrated reading from a genetically chosen location.

\emph{The Stark coefficient sets the scale.} A measured coefficient near the bottom of the estimated range, which is about \SI{0.03}{MHz} per $\VpMuM$, would raise $N_{\rm req}$ for a \SI{1}{s} record to about $6.5\times10^{7}$ even at the photostability floor. The sensor would then be restricted to slow measurements over groups of cells, and the pixel for a \SI{1}{mV} snapshot would grow to \SI{85}{\micro m}. A coefficient of \SI{1}{MHz} per $\VpMuM$ or more would lower the requirement below $6\times10^{4}$ and would also point to an unexpectedly homogeneous electrostatic environment [Eq.~\eqref{eq:lwbound}]. Either outcome is informative, and neither experiment of P2 needs membrane insertion or living cells.

\section{Conclusion}
\label{sec:conclusion}

We have proposed a genetically encoded quantum sensor of membrane potential, in which the transmembrane field shifts the zero-field splitting of a fluorescent-protein spin qubit and the shift is read out as an optically detected spin resonance. The motivation is a gap in biomedical imaging. Membrane potential can be imaged well as a change and poorly as a value, because every optical indicator reports it through a brightness. A spin resonance frequency is an absolute observable and does not share that weakness, and a fluorescent protein is a quantum sensor that a cell can place in its own membrane.

Four results of the analysis hold whatever the Stark coefficient turns out to be. The first is a symmetry result. The first-order response is odd under inversion of the molecular frame and vanishes for any apolar ensemble, so polar order $S_1=\langle\cos\theta\rangle$ is required and alignment alone is not enough. For a planar chromophore a field normal to the molecular plane also gives no first-order shift. The second concerns electrostatics. A docked barrel admits several times more field than one-dimensional screening predicts, because it excludes ions, but its chromophore still sees only $10^{-3}$ to $10^{-1}$ of the core field. The chromophore must therefore be brought into the core, or at least docked side-on into the head-group region. The third concerns the readout. Following the photon-yield argument of Feder \textit{et al.}~\cite{Feder2025}, the optical cycling manifold of the chromophore supplies up to $1/\Phi_{\rm ISC}\approx333$ photons per cycle, which is an order of magnitude more than an NV center. Photon supply does not limit the method. Photostability does, because each initialization by intersystem crossing costs about $\Phi_{\rm fl}/\Phi_{\rm ISC}$ photons, and only a singlet-cycling readout turns that cost into signal. The fourth is a scaling law. The required ensemble grows as $T\Delta\nu^2/(C\,\dS fS_1)^2$ divided by the total number of detected photons per molecule, and the pixel side of an imaging measurement follows from it directly.

We estimate the coefficient at 0.03 to \SI{0.5}{MHz} per $\VpMuM$, with \SI{0.14}{MHz} per $\VpMuM$ as the central value. The estimate rests on a sum over states based on the \SI{1.36}{eV} gap between $T_1$ and $T_2$ and on the bound that the observed linewidth places on the coupling to the internal field disorder of the protein. At the central value, and for an oriented and embedded construct at an expression density of \SI{e4}{\micro m^{-2}}, a single action potential is resolved in one snapshot from a pixel \SI{0.55}{\micro m} across, a \SI{1}{mV} reading of the resting potential needs a pixel \SI{18}{\micro m} across, and one second of continuous recording at single-action-potential sensitivity needs a pixel about \SI{17}{\micro m} across. Narrowing the resonance to its room-temperature lifetime limit shrinks every pixel by about 27.

These values show that the proposed sensor is not a competitor to genetically encoded voltage indicators for fast spike detection. It is a candidate for something those indicators do not provide, which is a calibrated voltage read from a genetically chosen position with an observable that does not depend on how many photons arrive. Resting potentials, slow shifts and organelle membranes are the natural targets, and the sensor reaches them with a pixel of several micrometers and with a photon expenditure that has to be planned. We think two measurements would settle the central uncertainty. An electric-field spin echo in frozen solution gives the magnitude of the first-order Stark vector directly. The slope of the triplet ZFS across fluorescent-protein variants of known internal field gives the same quantity by a different route and tests the linewidth bound at the same time. A third measurement, the zero-field linewidth at room temperature, would sharpen every projection here by the square of whatever it returns. Any one of them would fix where the FPSQ sits on the horizontal axis of Fig.~\ref{fig:map} and turn the present proposal into a concrete sensor design. The photon budget also rests on two assumptions that no measurement yet supports for this protein, namely the number of photons that a molecule emits before it bleaches and the statistics of the photon bursts that follow each initialization (Supplementary Sec.~\ref{sec:fano}). The sensitivity estimates should be read with that in mind.
\\

\begin{acknowledgments}
The author gratefully acknowledges financial support from the National Quantum Mission (NQM) of the Department of Science and Technology (DST), Government of India, through Grant No.\ DST/QTC/NQM/QC/2024/1. The author thanks Jacob S.\ Feder for pointing out that the number of photons available from the FPSQ readout is bounded by its optical cycling manifold and can match or exceed that of an NV center. %, and for the estimates that underlie Sec.~\ref{sec:photon}. 
The author also thanks Prof.\ Priyamvada Jadaun (EECS, TU Berlin) for pointing him to Ref.~\cite{Feder2025}. The author acknowledges the use of Claude (Anthropic) for help with literature review, numerical checks and manuscript preparation.
\end{acknowledgments}

%\section*{Conflict of interest}
%The author has no conflicts to disclose.

%\section*{Data availability}
%This is a theory paper and it uses no new experimental data. The numbers and the figures that it computes are generated by the Python programs provided as ancillary files with the arXiv version (Supplementary Sec.~\ref{sec:repro}). The programs and their output are also available from the author upon reasonable request.

% ---------------------------------------------------------------------------
% AI USE DISCLOSURE (commented out in this version, to be enabled by the author).
% APS asks for substantive use of generative AI to be reported under a separate heading.
% When this section is enabled, the author may wish to shorten or remove the sentence on Claude
% in the Acknowledgments above, so that the use of AI is reported in one place.
% The tool name, version and wording below are placeholders for the author to confirm.
% ---------------------------------------------------------------------------
% \section*{AI Use Disclosure}
% The author used [tool name and version to be confirmed by the author] for literature search
% and reference checking, for numerical checking of the values reported here, and for assistance
% with figure generation and manuscript preparation. The author directed its use, reviewed the
% suggestions and the numerical values, and takes full responsibility for the manuscript.

\nocite{apsrev42Control}
\bibliographystyle{apsrev4-2}
\bibliography{refs}

%%% BEGIN SUPPLEMENTARY MATERIAL =================================================================
% Everything from here to END SUPPLEMENTARY MATERIAL is the Supplementary Material. It starts on a
% new page, and its pages are numbered S1, S2, and so on. To submit it as a separate file,
% cut the PDF at the bookmark "Supplementary Material" (tools/split_pdf.py does this).
\clearpage
\onecolumngrid
\pdfbookmark[0]{Supplementary Material}{supplementarymaterial}
\setcounter{page}{1}
\setcounter{section}{0}
\setcounter{subsection}{0}
\setcounter{equation}{0}
\setcounter{figure}{0}
\setcounter{table}{0}
\renewcommand{\thepage}{S\arabic{page}}
\renewcommand{\thesection}{S\arabic{section}}
\renewcommand{\thesubsection}{\thesection.\arabic{subsection}}
\renewcommand{\thesubsubsection}{\thesubsection.\arabic{subsubsection}}
\makeatletter\def\p@subsection{}\def\p@subsubsection{}\makeatother
\renewcommand{\theequation}{S\arabic{equation}}
\renewcommand{\thefigure}{S\arabic{figure}}
\renewcommand{\thetable}{S\arabic{table}}
\def\theHpage{S\arabic{page}}
\def\theHsection{S\arabic{section}}
\def\theHsubsection{S\arabic{section}.\arabic{subsection}}
\def\theHsubsubsection{S\arabic{section}.\arabic{subsection}.\arabic{subsubsection}}
\def\theHequation{S\arabic{equation}}
\def\theHfigure{S\arabic{figure}}
\def\theHtable{S\arabic{table}}

\begin{center}
{\large SUPPLEMENTARY MATERIAL}\\[6pt]
{\LARGE A genetically encoded quantum voltage sensor\\[2pt] based on a fluorescent-protein spin qubit}\\[10pt]
Vishvendra S. Poonia\\[2pt]
{\small\itshape Department of Electronics and Communication Engineering, Indian Institute of Technology Roorkee, Uttarakhand - 247667, India.}
\end{center}
\vspace{4pt}

\noindent This Supplementary Material gives the derivations, the treatment of the photon statistics, the estimate of the Stark coefficient, the parameter tables and the information needed to reproduce the values of various parameters used in the paper. Sections, equations, figures, tables and pages of this file carry the prefix S. Numbers without that prefix, such as Eq.~(5) or Fig.~3, refer to the main text. %The references cited here are listed at the end of this file and are numbered [S1], [S2] and so on.

\begin{center}
\textbf{Contents}
\end{center}
\vspace{-6pt}
{\makeatletter\small
\def\l@section#1#2{}\def\l@subsection#1#2{}\def\l@subsubsection#1#2{}%
\def\l@suppsection#1#2{\@dottedtocline{1}{0em}{2.4em}{#1}{#2}}%
\@starttoc{toc}}
\vspace{6pt}
\suppsec{Spin-1 operators and zero-field eigenstates}
\label{sec:ops}

We work in the triplet ($S=1$) sublevel basis $\{\lvert+1\rangle,\lvert0\rangle,\lvert-1\rangle\}$ of $\Sz$. The spin-1 operators are
\begin{equation}
\Sx=\frac{1}{\sqrt2}\!\begin{pmatrix}0&1&0\\1&0&1\\0&1&0\end{pmatrix},\quad
\Sy=\frac{1}{\sqrt2}\!\begin{pmatrix}0&-i&0\\i&0&-i\\0&i&0\end{pmatrix},\quad
\Sz=\begin{pmatrix}1&0&0\\0&0&0\\0&0&-1\end{pmatrix}.
\end{equation}
The zero-field Hamiltonian $\hat H_{\rm ZFS}=D(\Sz^2-\tfrac23)+E(\Sx^2-\Sy^2)$ is real and symmetric. The operator $\Sx^2-\Sy^2=\tfrac12(\hat S_+^2+\hat S_-^2)$ has only two nonzero matrix elements, $\langle+1\rvert(\Sx^2-\Sy^2)\lvert-1\rangle=\langle-1\rvert(\Sx^2-\Sy^2)\lvert+1\rangle=1$. The Hamiltonian therefore splits into the $\{\lvert+1\rangle,\lvert-1\rangle\}$ block, on which $\Sz^2=1$ contributes a diagonal $D/3$, and the state $\lvert0\rangle$. Diagonalizing the block $\big[\begin{smallmatrix}D/3&E\\E&D/3\end{smallmatrix}\big]$ gives the eigenstates and energies
\begin{align}
\lvert T_x\rangle&=\tfrac1{\sqrt2}(\lvert+1\rangle-\lvert-1\rangle), & \varepsilon_x&=\tfrac{D}{3}-E,\\
\lvert T_y\rangle&=\tfrac1{\sqrt2}(\lvert+1\rangle+\lvert-1\rangle), & \varepsilon_y&=\tfrac{D}{3}+E,\\
\lvert T_z\rangle&=\lvert0\rangle, & \varepsilon_z&=-\tfrac{2D}{3}.
\end{align}
The three magnetic-dipole-allowed zero-field transitions lie at
\begin{equation}
f_+=\varepsilon_y-\varepsilon_z=D+E,\qquad f_-=\varepsilon_x-\varepsilon_z=D-E,\qquad f_0=\varepsilon_y-\varepsilon_x=2E .
\end{equation}
With $D=\SI{2.356}{GHz}$ and $E=\SI{0.458}{GHz}$ these are $f_+=\SI{2.814}{GHz}$, $f_-=\SI{1.898}{GHz}$ and $f_0=\SI{0.916}{GHz}$, and numerical diagonalization reproduces them exactly.

\paragraph*{Labeling convention.} Which in-plane principal axis is called $x$ and which $y$ is a convention. With $E>0$ in the Hamiltonian above, the upper line connects $T_z$ and $T_y$. Feder \textit{et al.} label the \SI{2.815}{GHz} line as the $T_x\leftrightarrow T_z$ transition~\scite{Feder2025}, which corresponds to the opposite assignment of the in-plane axes. Both descriptions refer to the same physical line. In this work every physical statement refers to the lines $f_\pm$ by their frequencies.

\paragraph*{Magnetic insensitivity at zero field.} Each zero-field eigenstate has $\langle T_i\rvert\hat{\bm S}\lvert T_i\rangle=0$, so a magnetic field shifts the lines only at second order. The operator $\Sz$ couples $T_x$ and $T_y$, $\Sx$ couples $T_y$ and $T_z$, and $\Sy$ couples $T_x$ and $T_z$, each with a matrix element of magnitude one. A field along $z$ therefore shifts $f_\pm$ by $\pm(\gamma_eB)^2/2E$, a field along $x$ shifts $f_+$ by $2(\gamma_eB)^2/(D+E)$ and a field along $y$ shifts $f_-$ by $2(\gamma_eB)^2/(D-E)$. In the geomagnetic field of about \SI{50}{\micro T}, $\gamma_eB\approx\SI{1.4}{MHz}$ and all three shifts are 1 to \SI{2}{kHz}. At the central Stark coefficient this corresponds to about \SI{60}{\micro V}, and fluctuations of laboratory fields are smaller still. Operation at zero field therefore removes magnetic noise from the voltage readout to first order. The zero-field lines play the role of the clock transitions that have been used for electric control of molecular spins~\scite{Liu2021}.

\suppsec{Stark tensor, eigenvalues and first-order shifts}
\label{sec:stark}

The linear Stark perturbation in the NV tensor form is
\begin{equation}
\hat H_S=\dpar\,\mathcal{E}_z\!\left(\Sz^2-\tfrac23\right)+\dperp\!\left[\mathcal{E}_x(\Sx^2-\Sy^2)+\mathcal{E}_y(\Sx\Sy+\Sy\Sx)\right].
\label{eq:HS_supp}
\end{equation}
The operator $\Sx\Sy+\Sy\Sx=\tfrac{1}{2i}(\hat S_+^2-\hat S_-^2)$ has the matrix elements $\langle+1\rvert(\Sx\Sy+\Sy\Sx)\lvert-1\rangle=-i$ and $\langle-1\rvert(\Sx\Sy+\Sy\Sx)\lvert+1\rangle=+i$. None of the three operators in Eq.~\eqref{eq:HS_supp} couples $\lvert0\rangle$ to $\lvert\pm1\rangle$. The total Hamiltonian $\hat H_{\rm ZFS}+\hat H_S$ therefore keeps the block structure of Sec.~\ref{sec:ops}. With $D'=D+\dpar\mathcal{E}_z$ and $E'=E+\dperp\mathcal{E}_x$, the $\{\lvert+1\rangle,\lvert-1\rangle\}$ block is
\begin{equation}
\begin{pmatrix}D'/3 & E'-i\dperp\mathcal{E}_y\\ E'+i\dperp\mathcal{E}_y & D'/3\end{pmatrix},
\end{equation}
with eigenvalues $D'/3\pm\sqrt{E'^2+(\dperp\mathcal{E}_y)^2}$, and the state $\lvert0\rangle$ has the energy $-2D'/3$. The eigenfrequencies are therefore, to all orders in the field,
\begin{equation}
f_\pm=D+\dpar\mathcal{E}_z\pm\sqrt{(E+\dperp\mathcal{E}_x)^2+(\dperp\mathcal{E}_y)^2},\qquad
f_0=2\sqrt{(E+\dperp\mathcal{E}_x)^2+(\dperp\mathcal{E}_y)^2},
\label{eq:exact_supp}
\end{equation}
which is Eq.~\eqref{eq:exact} of the main text. Expanding the square root gives the first- and second-order shifts discussed below.

\paragraph*{Axial field.} The term $\dpar\mathcal{E}_z(\Sz^2-\tfrac23)$ is diagonal. It shifts $T_x$ and $T_y$ by $+\tfrac13\dpar\mathcal{E}_z$ and $T_z$ by $-\tfrac23\dpar\mathcal{E}_z$. Both transitions therefore move by the same amount,
\begin{equation}
\delta f_\pm^{\rm(axial)}=\Big(\tfrac13+\tfrac23\Big)\dpar\mathcal{E}_z=+\dpar\mathcal{E}_z ,
\end{equation}
which is the common-mode response of Eq.~\eqref{eq:axial} of the main text.

\paragraph*{Transverse field along $x$.} The operator $\Sx^2-\Sy^2$ maps $\lvert\pm1\rangle$ to $\lvert\mp1\rangle$. It is diagonal in the basis $\{T_x,T_y\}$, with eigenvalue $+1$ on $T_y$ and $-1$ on $T_x$, and it annihilates $T_z$. The first-order shifts are $+\dperp\mathcal{E}_x$ for $T_y$, $-\dperp\mathcal{E}_x$ for $T_x$ and zero for $T_z$, so
\begin{equation}
\delta f_+^{\rm(trans,\,\it x)}=+\dperp\mathcal{E}_x,\qquad \delta f_-^{\rm(trans,\,\it x)}=-\dperp\mathcal{E}_x .
\end{equation}
This is the differential response of Eq.~\eqref{eq:transx} of the main text. The field adds directly to the rhombic parameter, $E\to E+\dperp\mathcal{E}_x$.

\paragraph*{Transverse field along $y$.} The operator $\Sx\Sy+\Sy\Sx$ has no diagonal elements in the basis $\{T_x,T_y\}$, so it gives no first-order shift. It couples $T_x$ and $T_y$ and enters only at second order, where it renormalizes the rhombic splitting,
\begin{equation}
E\to\sqrt{E^2+(\dperp\mathcal{E}_y)^2}\approx E+\frac{(\dperp\mathcal{E}_y)^2}{2E}\qquad(\dperp\mathcal{E}_y\ll E) .
\end{equation}
The transverse response is therefore anisotropic within the rhombic plane. It is linear along the $x$ principal axis and quadratic along $y$.

\suppsec{General linear Stark coupling and the symmetry of a planar chromophore}
\label{sec:general}

\paragraph*{General coupling.} At zero magnetic field the spin Hamiltonian is $\hat H=\hat{\bm S}\cdot\mathsf{D}\cdot\hat{\bm S}$ with a symmetric and traceless tensor $\mathsf D$. In its principal frame $\mathsf D=\mathrm{diag}(D_{XX},D_{YY},D_{ZZ})$, and the sublevel $T_i$ has $\langle\hat S_i^2\rangle=0$ and $\langle\hat S_j^2\rangle=1$ for $j\neq i$. Its energy is therefore $\varepsilon_i=-D_{ii}$, so that $D=\tfrac32D_{ZZ}$ and $E=\tfrac12(D_{XX}-D_{YY})$ in the convention of Sec.~\ref{sec:ops}. The most general linear coupling to a field is
\begin{equation}
\delta D_{ij}=\sum_kR_{ijk}\,\mathcal{E}_k ,
\end{equation}
where $R$ is symmetric and traceless in $ij$. It has five independent tensor components for each of three field components, or 15 in total. To first order the sublevel energies change by $-\delta D_{ii}$. The off-diagonal elements $\delta D_{ij}$ ($i\neq j$) mix $T_i$ and $T_j$ and shift the levels by about $\lvert\delta D_{ij}\rvert^2/(\varepsilon_i-\varepsilon_j)$. For a coupling of \SI{0.14}{MHz} per $\VpMuM$ and the core field of \SI{25}{\VpMuM} this is $(\SI{3.5}{MHz})^2/\SI{0.9}{GHz}\approx\SI{13}{kHz}$, which we neglect. To first order, therefore,
\begin{equation}
\delta D=\tfrac32\,\delta D_{ZZ}\equiv\bm a\cdot\Evec,\qquad
\delta E=\tfrac12(\delta D_{XX}-\delta D_{YY})\equiv\bm b\cdot\Evec,\qquad
\delta f_\pm=(\bm a\pm\bm b)\cdot\Evec,\qquad
\delta f_0=2\,\bm b\cdot\Evec ,
\label{eq:general_supp}
\end{equation}
with $a_k=\tfrac32R_{ZZk}$ and $b_k=\tfrac12(R_{XXk}-R_{YYk})$. The NV form of Eq.~\eqref{eq:HS_supp} is the special case $\bm a=\dpar\hat z$ and $\bm b=\dperp\hat x$, in which the $\mathcal{E}_y$ coupling is purely off-diagonal.

\paragraph*{Mirror symmetry of a planar chromophore.} Let the molecular plane be a mirror plane $\sigma$ with normal $\hat{\bm N}$. A ZFS tensor that is invariant under $\sigma$ has $\hat{\bm N}$ as one of its principal axes. For $\pi\pi^*$ triplets this is usually the axis of largest $\lvert D_{ii}\rvert$, the unique axis $Z$, but the argument below does not depend on which principal axis it is. Take $\hat{\bm N}=\hat Z$ for definiteness. The reflection $\sigma$ changes the sign of the out-of-plane component of a polar vector, so $\mathcal{E}_X\to\mathcal{E}_X$, $\mathcal{E}_Y\to\mathcal{E}_Y$ and $\mathcal{E}_Z\to-\mathcal{E}_Z$. The spin is an axial vector. It transforms as the determinant of the operation times the rotated vector, so $\hat S_X\to-\hat S_X$, $\hat S_Y\to-\hat S_Y$ and $\hat S_Z\to\hat S_Z$. The quadratic forms $\hat S_X^2$, $\hat S_Y^2$, $\hat S_Z^2$ and $\hat S_X\hat S_Y+\hat S_Y\hat S_X$ are therefore even under $\sigma$, while $\hat S_X\hat S_Z+\hat S_Z\hat S_X$ and $\hat S_Y\hat S_Z+\hat S_Z\hat S_Y$ are odd. Invariance of $\hat{\bm S}\cdot\delta\mathsf D\cdot\hat{\bm S}$ requires even tensor components to couple only to $\mathcal{E}_X$ and $\mathcal{E}_Y$ and odd components only to $\mathcal{E}_Z$. Of the 15 components of $R$, eight survive. They are the two traceless diagonal combinations and $R_{XY}$, each coupled to $\mathcal{E}_X$ and $\mathcal{E}_Y$, and $R_{XZ}$ and $R_{YZ}$ coupled to $\mathcal{E}_Z$. The diagonal components that enter Eq.~\eqref{eq:general_supp} couple only to in-plane fields, so
\begin{equation}
a_Z=b_Z=0 .
\end{equation}
A field normal to the chromophore plane produces no first-order shift of any zero-field line. It only rotates the principal axes about an in-plane direction, which shifts the lines at second order. The first-order response comes from in-plane fields, which can change both $D$ and $E$. In the protein the chromophore is nearly but not exactly planar, and its surroundings break the mirror symmetry. The out-of-plane response is therefore small and not strictly zero. For the design of a sensor (design rule DR2) this means that the chromophore plane should contain the membrane normal.

\paragraph*{Measuring the vectors.} The electric-field spin echo of Sec.~\ref{sec:lefe}, applied to each of the three zero-field lines, gives $\lvert\bm a+\bm b\rvert$, $\lvert\bm a-\bm b\rvert$ and $2\lvert\bm b\rvert$ in a disordered sample. These three magnitudes determine $\lvert\bm a\rvert$, $\lvert\bm b\rvert$ and the angle between the two vectors through $\lvert\bm a\rvert^2=\tfrac12(\lvert\bm a+\bm b\rvert^2+\lvert\bm a-\bm b\rvert^2)-\lvert\bm b\rvert^2$ and $\bm a\cdot\bm b=\tfrac14(\lvert\bm a+\bm b\rvert^2-\lvert\bm a-\bm b\rvert^2)$. Their orientation in the molecular frame requires an oriented sample such as a single crystal.

\suppsec{Orientational averaging}
\label{sec:powder}

Let the applied field lie along the laboratory $z$ axis, the membrane normal, with magnitude $\mathcal{E}_0$. A molecule presents its ZFS frame at polar angles $(\theta,\phi)$, so the components of the field in the molecular frame are $\mathcal{E}_z=\mathcal{E}_0\cos\theta$, $\mathcal{E}_x=\mathcal{E}_0\sin\theta\cos\phi$ and $\mathcal{E}_y=\mathcal{E}_0\sin\theta\sin\phi$. To first order the shift of the $f_+$ line is
\begin{equation}
\delta f(\theta,\phi)=\dpar\,\mathcal{E}_0\cos\theta+\dperp\,\mathcal{E}_0\sin\theta\cos\phi .
\label{eq:single_supp}
\end{equation}

\paragraph*{First moment.} Averaging over the isotropic measure $d\Omega=\sin\theta\,d\theta\,d\phi/4\pi$ gives
\begin{equation}
\langle\cos\theta\rangle=\frac{1}{4\pi}\!\int_0^{2\pi}\!\!d\phi\!\int_0^\pi\!\cos\theta\,\sin\theta\,d\theta=0,\qquad
\langle\sin\theta\cos\phi\rangle=\frac{1}{4\pi}\!\int_0^{2\pi}\!\!\cos\phi\,d\phi\!\int_0^\pi\!\sin^2\theta\,d\theta=0,
\end{equation}
so that $\langle\delta f\rangle_{\rm iso}=0$. The first-order Stark shift averages exactly to zero over a randomly oriented ensemble. A solution sample shows no net line shift to linear order in the field and only a symmetric broadening.

\paragraph*{Second moment.} Squaring Eq.~\eqref{eq:single_supp} and averaging gives
\begin{equation}
\langle\delta f^2\rangle_{\rm iso}=\mathcal{E}_0^2\Big[\dpar^2\langle\cos^2\theta\rangle+\dperp^2\langle\sin^2\theta\cos^2\phi\rangle+2\dpar\dperp\langle\cos\theta\sin\theta\cos\phi\rangle\Big]=\frac{\mathcal{E}_0^2}{3}\left(\dpar^2+\dperp^2\right),
\end{equation}
since $\langle\cos^2\theta\rangle=\tfrac13$, $\langle\sin^2\theta\cos^2\phi\rangle=\tfrac23\cdot\tfrac12=\tfrac13$ and the cross term vanishes. The solution line acquires the RMS width $\sigma_{\rm iso}=\mathcal{E}_0\sqrt{(\dpar^2+\dperp^2)/3}$. For $\dpar=\dperp=\SI{1}{MHz}$ per $\VpMuM$ and $\mathcal{E}_0=\SI{25}{\VpMuM}$ this is \SI{20.4}{MHz}, in agreement with the Monte~Carlo value in Fig.~\ref{fig:orient}(c) of the main text.

\paragraph*{Second-order residual.} Expanding Eq.~\eqref{eq:exact_supp} to second order gives $\sqrt{(E+\dperp\mathcal{E}_x)^2+(\dperp\mathcal{E}_y)^2}\approx E+\dperp\mathcal{E}_x+(\dperp\mathcal{E}_y)^2/2E$. The term in $\mathcal{E}_x^2$ cancels between the two contributions to the square root. With $\langle\mathcal{E}_y^2\rangle_{\rm iso}=\mathcal{E}_0^2/3$, each line acquires the isotropic residual
\begin{equation}
\langle\delta f_\pm\rangle_{\rm iso}=\pm\frac{(\dperp\mathcal{E}_0)^2}{6E},
\end{equation}
which is \SI{0.23}{MHz} for the parameters above. The centroid $(f_++f_-)/2$ is exactly unshifted to all orders, because it equals $D+\dpar\mathcal{E}_z$ and $\langle\mathcal{E}_z\rangle_{\rm iso}=0$.

\paragraph*{Oriented ensembles and the polar order vector.} For a general first-order coupling, Eq.~\eqref{eq:general_supp}, a molecule shifts the line by $\delta f_\pm=\mathcal{E}_0(\bm a\pm\bm b)\cdot\hat{\bm n}$, where $\hat{\bm n}$ is the membrane normal expressed in the molecular frame. The ensemble mean is therefore
\begin{equation}
\langle\delta f_\pm\rangle=\mathcal{E}_0\,(\bm a\pm\bm b)\cdot\langle\hat{\bm n}\rangle .
\end{equation}
The governing order parameter is the first-rank vector $\langle\hat{\bm n}\rangle$. Rotations of the molecule about the membrane normal leave $\hat{\bm n}$ unchanged, so the in-plane isotropy of a membrane plays no role. If $\hat{\bm n}$ is distributed symmetrically about a molecular axis $\hat{\bm u}$, then $\langle\hat{\bm n}\rangle=S_1\hat{\bm u}$ with $S_1=\langle\cos\theta\rangle$, which gives Eq.~\eqref{eq:ensemble_general} of the main text. For the von~Mises--Fisher family $p(\theta)\propto e^{\kappa\cos\theta}$ used in our sampling,
\begin{equation}
S_1=\coth\kappa-\frac1\kappa,\qquad S_2=\Big\langle\tfrac12(3\cos^2\theta-1)\Big\rangle=1-\frac{3S_1}{\kappa}.
\end{equation}
Both rise monotonically from zero for $\kappa=0$ to one for $\kappa\to\infty$.

\paragraph*{Polar order is required, and alignment is not enough.} That $S_1$ and $S_2$ rise together is a property of the von~Mises--Fisher family and not a general identity. The difference matters physically. The shift is odd in $\cos\theta$, so the first moment responds only to the polar asymmetry of the distribution. An apolar (nematic) ensemble is invariant under $\cos\theta\to-\cos\theta$, so a molecule and its inverted copy are equally likely. Such an ensemble has $S_1=0$ for any $S_2$ and shows no first-order shift even when it is perfectly aligned. Table~\ref{tab:orient} reports the exact Monte~Carlo averages together with both order parameters. The mean shift follows $S_1$ over the whole range. The parameter $S_2$ underestimates it by a factor of two at $\kappa=3$ and by a factor of five at $\kappa=1$. The last row is an apolar control, made by randomizing the sign of $\cos\theta$ in a sample with $\kappa=30$. Its $S_2$ is unchanged at 0.90, while $S_1$ and the mean shift vanish and the RMS spread rises to \SI{24.6}{MHz}. The strongest experimental test of orientational order is therefore the reversal of the sign of the shift when the applied potential is reversed. Only a polar ensemble can show it (prediction P1 of Sec.~\ref{sec:predictions} of the main text).

\begin{table}[!htb]
\centering
\caption{\label{tab:orient}Orientational averages of the exact shift of the $f_+$ line from Eq.~\eqref{eq:exact_supp}, for $6\times10^{4}$ Monte~Carlo orientations with $\dpar=\dperp=\SI{1}{MHz}$ per $\VpMuM$ and $\mathcal{E}_0=\SI{25}{\VpMuM}$, so that $\delta f_{\max}=\dpar\mathcal{E}_0=\SI{25}{MHz}$. The statistical uncertainty of each mean is the RMS spread divided by $\sqrt{6\times10^4}$, which is at most \SI{0.08}{MHz}. The isotropic row also contains the second-order residual of \SI{0.23}{MHz}. The last row is the apolar control described in the text.}
\begin{ruledtabular}
\begin{tabular}{lccccc}
Distribution & $S_1$ (sample) & $S_1$ (exact) & $S_2$ (sample) & $\langle\delta f\rangle$ (MHz) & RMS spread (MHz) \\
\colrule
$\kappa=0$ (isotropic) & $0.000$ & $0$ & $-0.004$ & $0.17$ & $20.4$ \\
$\kappa=1$ & $0.313$ & $0.313$ & $0.058$ & $7.93$ & $19.2$ \\
$\kappa=3$ & $0.670$ & $0.672$ & $0.328$ & $16.98$ & $14.3$ \\
$\kappa=10$ & $0.900$ & $0.900$ & $0.729$ & $22.52$ & $7.9$ \\
$\kappa=30$ & $0.967$ & $0.967$ & $0.903$ & $24.15$ & $4.6$ \\
$\kappa=100$ & $0.990$ & $0.990$ & $0.971$ & $24.75$ & $2.5$ \\
\colrule
Apolar control ($\kappa=30$) & $0.000$ & $0$ & $0.904$ & $0.00$ & $24.6$ \\
\end{tabular}
\end{ruledtabular}
\end{table}

\paragraph*{Rotational diffusion.} Free GFP rotates on a time scale of tens of nanoseconds in solution~\scite{Swaminathan1997}, and a barrel tethered by a flexible linker is expected to reorient on a comparable time scale. This is short compared with the readout cycle, so the spin samples a broad orientational distribution during each measurement, and the effective $S_1$ is the time average over that distribution. A rigid attachment is needed to keep $S_1$ close to one.

\suppsec{Electric-field spin echo}
\label{sec:lefe}

The cancellation of Sec.~\ref{sec:powder} prevents a static field from shifting the lines of a disordered sample, but it does not prevent the field from dephasing the spins. Consider a Hahn echo $\pi/2$--$\tau$--$\pi$--$\tau$ on one of the zero-field lines, with a field pulse of amplitude $\mathcal{E}_0$ and duration $\tau_E\leq\tau$ applied during the first free-evolution interval. A molecule whose first-order vector for this line is $\bm v$ acquires the phase $\varphi=2\pi\,\bm v\cdot\Evec\,\tau_E=2\pi\lvert\bm v\rvert\mathcal{E}_0\tau_E\cos\alpha$, where $\alpha$ is the angle between $\bm v$ and the laboratory field. The $\pi$ pulse refocuses static inhomogeneity but not this phase, because the field is absent in the second interval. For an isotropic sample $\cos\alpha$ is uniform on $[-1,1]$, and the echo amplitude relative to its value without the field is
\begin{equation}
A=\langle\cos\varphi\rangle=\frac12\int_{-1}^{1}\cos(x\,c)\,dc=\frac{\sin x}{x},\qquad x=2\pi\lvert\bm v\rvert\mathcal{E}_0\tau_E ,
\label{eq:lefe_supp}
\end{equation}
which is Eq.~\eqref{eq:lefe} of the main text. The first zero lies at $x=\pi$, that is at $\lvert\bm v\rvert\mathcal{E}_0\tau_E=1/2$. For small $x$, Eq.~\eqref{eq:lefe_supp} agrees with the Gaussian $\exp(-\langle\varphi^2\rangle/2)=\exp(-x^2/6)$ that follows from the second moment. Applying the field with opposite polarity in the two intervals doubles the phase and halves the required $\tau_E$. The second-order shifts are even in the field. For $\lvert\bm v\rvert=\SI{0.14}{MHz}$ per $\VpMuM$ and $\mathcal{E}_0=\SI{10}{\VpMuM}$ they amount to about \SI{2}{kHz}, which adds a phase of about \num{5e-3} at the first zero, and we neglect them.

This is the linear electric field effect method of pulsed electron paramagnetic resonance~\scite{Mims1976}. Van~Oort and Glasbeek used it to measure the ground-state Stark coefficients of the NV center~\scite{VanOort1990}, and it has been applied to molecular spin qubits~\scite{Liu2021}. Applied to the three zero-field lines, it gives $\lvert\bm a+\bm b\rvert$, $\lvert\bm a-\bm b\rvert$ and $2\lvert\bm b\rvert$ (Sec.~\ref{sec:general}).

\paragraph*{Practical numbers.} At the central coefficient of \SI{0.14}{MHz} per $\VpMuM$ and $\mathcal{E}_0=\SI{10}{\VpMuM}$ the first zero falls at $\tau_E=\SI{0.36}{\micro s}$. The echo then lasts about \SI{0.8}{\micro s}, which is within the Hahn-echo time of \SI{1.5}{\micro s} measured for the FPSQ at \SI{80}{K}~\scite{Feder2025}. A field of \SI{10}{\VpMuM} across a frozen sample \SI{100}{\micro m} thick requires pulses of about \SI{1}{kV}, which is standard for this method. At the bottom of the estimated range, \SI{0.03}{MHz} per $\VpMuM$, the first zero moves to $\tau_E=\SI{1.7}{\micro s}$. It can still be reached with a field of \SI{30}{\VpMuM}, with bipolar field pulses or with a train of refocusing pulses whose field polarity alternates in step with the train, which extends the reach toward the CPMG coherence time of \SI{16}{\micro s}~\scite{Feder2025}. The field inside the frozen glass differs from the applied field by a local-field factor of order one, which has to be calibrated or bracketed. This sets the systematic uncertainty of the method at the level of tens of percent.

\suppsec{Transmembrane field in one dimension}
\label{sec:electro_supp}

We model the bilayer as a planar slab of thickness $d_{\rm mem}$ and permittivity $\varepsilon_{\rm mem}$ occupying $0\le z\le d_{\rm mem}$. It lies between symmetric monovalent electrolytes with permittivity $\varepsilon_{\rm wat}$ and Debye length $\lambda_D$. In the linearized (Debye--H\"uckel) regime the potential $\psi$ obeys
\begin{equation}
\frac{d^2\psi}{dz^2}=0\ \ (\text{membrane}),\qquad
\frac{d^2\psi}{dz^2}=\frac{\psi-\psi_\infty}{\lambda_D^2}\ \ (\text{electrolyte}),
\end{equation}
where $\psi_\infty$ is the bulk potential of the bath on that side. The field is uniform in the membrane, and in each electrolyte the deviation from the bulk decays exponentially over $\lambda_D$. At each face $\psi$ and the normal displacement are continuous,
\begin{equation}
\varepsilon_{\rm wat}\,\frac{d\psi}{dz}\Big|_{\rm wat}=\varepsilon_{\rm mem}\,\frac{d\psi}{dz}\Big|_{\rm mem} .
\end{equation}
Solving these equations for a total potential difference $V$ between the two baths gives the core field
\begin{equation}
\mathcal{E}_{\rm core}=\frac{V}{d_{\rm mem}+2\lambda_D\varepsilon_{\rm mem}/\varepsilon_{\rm wat}}\approx0.985\,\frac{V}{d_{\rm mem}}
\end{equation}
for the parameters of Table~\ref{tab:membrane}. About \SI{1.5}{\percent} of the potential drops across the two diffuse layers, so essentially all of it drops across the core. Just outside the core, continuity of the displacement reduces the normal field by the dielectric ratio, $\mathcal{E}_{\rm wat}(0^+)=(\varepsilon_{\rm mem}/\varepsilon_{\rm wat})\,\mathcal{E}_{\rm core}$, and Debye screening then attenuates it over $\lambda_D$. Relative to $V/d_{\rm mem}$, the field at the chromophore is therefore
\begin{equation}
f(z)=\frac{\mathcal{E}_{\rm chromo}(z)}{V/d_{\rm mem}}\simeq
\begin{cases}
1 & \text{for } 0\le z\le d_{\rm mem},\\[4pt]
\dfrac{\varepsilon_{\rm mem}}{\varepsilon_{\rm wat}}\,e^{-s/\lambda_D} & \text{in the electrolyte},
\end{cases}
\label{eq:screen_supp}
\end{equation}
where $s$ is the distance from the nearest face of the core. At physiological ionic strength ($\lambda_D=\SI{0.8}{nm}$) a chromophore \SI{1}{nm} into the aqueous phase sees $f=(3/80)\,e^{-1.25}\approx\num{1.1e-2}$, and one at \SI{2.5}{nm} sees $f\approx\num{1.6e-3}$.

\begin{table}[!htb]
\centering
\caption{\label{tab:membrane}Membrane and electrostatic parameters.}
\begin{ruledtabular}
\begin{tabular}{L{0.40\columnwidth}L{0.26\columnwidth}L{0.24\columnwidth}}
Quantity & Symbol & Value \\
\colrule
Thickness of the bilayer core & $d_{\rm mem}$ & \SI{4}{nm} \\
Permittivity of the core and of the barrel & $\varepsilon_{\rm mem}$, $\varepsilon_p$ & 3, 3 (range 2 to 10) \\
Permittivity of water & $\varepsilon_{\rm wat}$ & 80 \\
Debye length at physiological ionic strength & $\lambda_D$ & \SI{0.8}{nm} \\
Thickness and permittivity of the head-group layer & & \SI{0.8}{nm}, 20 (range 10 to 30) \\
Barrel radius and length~\scite{Ormo1996} & & \SI{1.2}{nm}, \SI{4.2}{nm} \\
Action-potential amplitude & $V_{\rm AP}$ & \SI{100}{mV} \\
Core field per action potential & $\mathcal{E}_{\rm core}$ & \SI{25}{\VpMuM} \\
Expression density & $\sigma$ & $10^3$ to \SI{e4}{\micro m^{-2}} \\
Expression density assumed for the imaging numbers & $\sigma$ & \SI{e4}{\micro m^{-2}} \\
Lateral diffusion coefficient in the plasma membrane~\scite{Kusumi2005} & $D_{\rm lat}$ & 0.01 to \SI{1}{\micro m^2/s} \\
Rotational correlation time of GFP in solution~\scite{Swaminathan1997} & & tens of ns \\
Membrane dipole potential (see Refs.~\scite{Clarke2001,Gross1994}) & $\psi_d$ & a few hundred mV \\
\end{tabular}
\end{ruledtabular}
\end{table}

Equation~\eqref{eq:screen_supp} fills the whole aqueous half-space with bulk electrolyte, including the volume occupied by a docked $\beta$-barrel. A barrel excludes ions and has a low permittivity, so the one-dimensional model underestimates the field at a chromophore inside it. Section~\ref{sec:pbv} quantifies this correction.

\suppsec{Axisymmetric Poisson--Boltzmann model with membrane potential}
\label{sec:pbv}

\paragraph*{Equation and boundary conditions.} We solve the linearized Poisson--Boltzmann equation with the membrane potential imposed through the reference potentials of the two baths~\scite{Roux1997,Roux2008},
\begin{equation}
\nabla\!\cdot\!\big[\varepsilon(\bm r)\nabla\psi\big]=\varepsilon_{\rm wat}\,\kappa_D^2(\bm r)\,\big[\psi-\psi_{\rm ref}(z)\big],
\label{eq:pbv}
\end{equation}
where $\kappa_D=1/\lambda_D$ in the electrolyte and $\kappa_D=0$ in the membrane, in the barrel and in the head-group layer. The reference potential $\psi_{\rm ref}$ equals the bulk potential of the bath on each side of the membrane, and the two values differ by $V=\SI{100}{mV}$. The geometry is axisymmetric about the barrel axis. The computational cell is a cylinder of radius $R_{\rm cell}$, which represents the Wigner--Seitz cell of a barrel at the surface density $\sigma=1/(\pi R_{\rm cell}^2)$. We use $R_{\rm cell}=\SI{17.8}{nm}$, which corresponds to $\sigma=\SI{1e3}{\micro m^{-2}}$. The radial boundary at $R_{\rm cell}$ has a zero normal field, which reproduces a periodic array of barrels, and the axis is a symmetry boundary. The planes $z=\SI{-12}{nm}$ and $z=\SI{24}{nm}$ are held at the bath potentials.

\paragraph*{Geometry and discretization.} The membrane core ($\varepsilon_{\rm mem}=3$) occupies $0\le z\le d_{\rm mem}=\SI{4}{nm}$. The barrel is a cylinder of radius \SI{1.2}{nm} and length \SI{4.2}{nm} with permittivity $\varepsilon_p=3$ and no mobile ions. The chromophore sits on the barrel axis at its geometric center. Where stated, an ion-free head-group layer \SI{0.8}{nm} thick with permittivity $\varepsilon_{\rm hg}$ between 10 and 30 covers both faces of the core. A barrel lying on its side is not axisymmetric about the membrane normal. We represent it by an axisymmetric disk with the same footprint and height (radius \SI{1.79}{nm}, height \SI{2.4}{nm}), which places the chromophore \SI{1.2}{nm} above the surface on which the barrel rests. Equation~\eqref{eq:pbv} is discretized by finite volumes on a cell-centered $(r,z)$ grid with spacing $h=\SI{0.05}{nm}$ and harmonic averaging of the permittivity on cell faces. The resulting sparse linear system is solved directly. The field factor is $f=-\partial_z\psi/(V/d_{\rm mem})$ on the axis at the chromophore.

\begin{figure}[!htb]
\centering
\includegraphics[width=\textwidth]{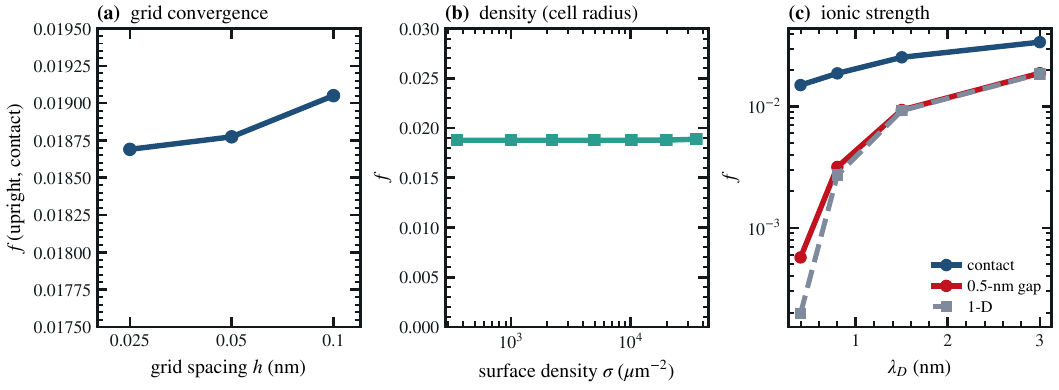}
\caption{\label{fig:pbv}Numerical checks of the Poisson--Boltzmann model for the upright barrel in contact with the core. (a)~Field factor versus grid spacing. (b)~Field factor versus surface density, varied through the radius of the Wigner--Seitz cell. (c)~Field factor versus Debye length for the contact geometry and for a \SI{0.5}{nm} hydrated gap, compared with the one-dimensional model at the standoff of the contact geometry ($s=\SI{2.1}{nm}$).}
\end{figure}

\paragraph*{Validation and convergence.} Without the barrel the solver reproduces the one-dimensional result. At the chromophore position of the upright contact geometry ($s=\SI{2.1}{nm}$) it gives $f=\num{2.68e-3}$. The analytic value, including the diffuse-layer correction of Sec.~\ref{sec:electro_supp}, is $0.985\times\num{2.72e-3}=\num{2.68e-3}$, so the two agree to within \SI{2}{\percent}. For an embedded chromophore the solver gives $f=0.985$, the analytic in-core value. With the barrel in contact with the core, halving the grid spacing from 0.1 to 0.05 to \SI{0.025}{nm} gives $f=\num{1.905e-2}$, \num{1.877e-2} and \num{1.869e-2} [Fig.~\ref{fig:pbv}(a)]. The step from $h=0.05$ to \SI{0.025}{nm} changes $f$ by \SI{0.4}{\percent}, and a Richardson extrapolation of the three values gives $f\approx\num{1.87e-2}$. The value at $h=\SI{0.05}{nm}$ is therefore converged to better than \SI{1}{\percent}. Changing $R_{\rm cell}$ from 30 to \SI{3}{nm}, which spans surface densities from 350 to \SI{3.5e4}{\micro m^{-2}}, changes $f$ by less than \SI{1}{\percent} [Fig.~\ref{fig:pbv}(b)].

\paragraph*{Results.} Table~\ref{tab:pbv} lists the field factor for the docking geometries of Fig.~\ref{fig:screen}(c) of the main text, together with the one-dimensional value at the same depth. The ion-free barrel channels the core field to the chromophore, and the effect grows when the chromophore comes closer to the core or when the ion-free region widens. At the same depth the three-dimensional field exceeds the one-dimensional estimate. The factor is about 2 for an upright barrel behind a hydrated gap and 7 to 11 for an upright barrel in contact with the core or the head groups. It reaches 20 to 25 for a barrel lying on its side. The result depends weakly on the material parameters. For the upright contact geometry, $f$ changes from \num{2.2e-2} to \num{1.2e-2} as $\varepsilon_p$ rises from 2 to 10, is \num{1.4e-2} for $\varepsilon_{\rm mem}=2$, and rises from \num{1.5e-2} to \num{3.4e-2} as $\lambda_D$ rises from 0.4 to \SI{3}{nm} [Fig.~\ref{fig:pbv}(c)]. A hydrated gap of \SI{0.5}{nm} restores electrolyte between the barrel and the core and removes most of the gain.

\paragraph*{Limitations.} The model treats the barrel as a uniform and uncharged dielectric body and the head groups as a uniform ion-free layer. The fixed charges of the protein, the water inside the barrel and the molecular structure of the interface change the local field at the level of tens of percent. The disk representation of the side-on barrel is an approximation to a fully three-dimensional geometry. The local-field (cavity) factor of the chromophore inside the barrel is of order one and is not included. None of these effects changes the hierarchy of Table~\ref{tab:pbv}, which spans two decades.

\begin{table}[!htb]
\centering
\caption{\label{tab:pbv}Field factor $f$ at the chromophore from the axisymmetric Poisson--Boltzmann model of Eq.~\eqref{eq:pbv} at physiological ionic strength ($\lambda_D=\SI{0.8}{nm}$). The central values use $\varepsilon_p=3$ and $\varepsilon_{\rm hg}=20$. The range column varies $\varepsilon_{\rm hg}$ from 10 to 30 for geometries with a head-group layer and $\varepsilon_p$ from 2 to 10 otherwise. The one-dimensional value is Eq.~\eqref{eq:screen_supp} at the same distance $s$ from the core.}
\begin{ruledtabular}
\begin{tabular}{lcccc}
Geometry & $s$ (nm) & $f$ (3-D) & Range & $f$ (1-D) \\
\colrule
Upright, in contact with the core & 2.1 & \num{1.88e-2} & \num{1.16e-2} to \num{2.17e-2} & \num{2.72e-3} \\
Upright, \SI{0.5}{nm} hydrated gap & 2.6 & \num{3.18e-3} & \num{3.17e-3} to \num{3.18e-3} & \num{1.45e-3} \\
Upright, \SI{1}{nm} hydrated gap & 3.1 & \num{1.60e-3} & \num{1.60e-3} to \num{1.62e-3} & \num{7.8e-4} \\
Upright, on the head-group layer & 2.9 & \num{9.27e-3} & \num{8.27e-3} to \num{1.12e-2} & \num{1.0e-3} \\
Upright, rim inserted to the core & 2.1 & \num{3.12e-2} & \num{2.88e-2} to \num{3.71e-2} & \num{2.72e-3} \\
Side-on, in contact with the core & 1.2 & 0.180 & 0.084 to 0.218 & \num{8.4e-3} \\
Side-on, on the head-group layer & 2.0 & 0.070 & 0.057 to 0.097 & \num{3.1e-3} \\
Side-on, rim inserted to the core & 1.2 & 0.212 & 0.203 to 0.234 & \num{8.4e-3} \\
Chromophore in the core & ... & 0.985 & ... & 0.985 \\
\end{tabular}
\end{ruledtabular}
\end{table}

\suppsec{Microwave readout by slope detection and by a detuned \texorpdfstring{$\pi$}{pi} pulse}
\label{sec:readout_supp}

The sensitivity expressions of Sec.~\ref{sec:sens} of the main text assume slope detection. The microwave frequency is held at the point of steepest slope of the ODMR line. A Stark shift $\delta f$ moves the line under the fixed probe, and the resulting change in delayed fluorescence is read out. For a Lorentzian dip of full width $\Delta\nu$ and depth $C$ the steepest slope lies $\Delta\nu/2\sqrt3$ from the line center. There the slope is $(3\sqrt3/4)\,C/\Delta\nu$ in units of the off-resonant signal, which is the origin of the factor $\mathcal{P}_F=4/(3\sqrt3)$ in Eq.~\eqref{eq:etaf_shot} of the main text.

\paragraph*{The linewidth used throughout.} Feder \textit{et al.} fit the single-molecule resonance with a Lorentzian of the form $a/[1+((\omega-\omega_0)/\gamma)^2]$ and report $\gamma=2\pi\times\SI{33(4)}{MHz}$ from a global fit to spectra at 2.1, 4.5, 6.1, 8.2 and \SI{10}{mT} at \SI{80}{K}~\scite{Feder2025}. That Lorentzian falls to half its depth at $\omega=\omega_0\pm\gamma$, so $\gamma$ is a half width at half maximum and the full width at half maximum is $2\gamma=\SI{66}{MHz}$. All sensitivity expressions here are written for a full width, so $\Delta\nu=\SI{66}{MHz}$ throughout. The fitted quantity is a single-molecule width. At zero field the three sublevels carry no magnetic moment, so the powder average contributes no first-order orientational broadening and the zero-field ensemble width should be close to it.

Figure~\ref{fig:concept}(d) of the main text shows the pulsed equivalent, which makes the transduction visible in the raw signal. The microwave carrier is held at a fixed frequency, and the pulse area is calibrated so that the pulse is a $\pi$ pulse on the $f_+$ line at $V_m=0$. A Stark shift then detunes the pulse. For a rectangular pulse with Rabi frequency $\Omega$ the transfer probability is
\begin{equation}
P(\delta f)=\frac{\Omega^2}{\Omega^2+\delta f^2}\,
\sin^2\!\left[\frac{\pi}{2}\sqrt{1+\frac{\delta f^2}{\Omega^2}}\,\right],
\label{eq:rabi_supp}
\end{equation}
with $P(0)=1$. After the pulse the sublevel populations become $p_y+P(p_z-p_y)$ and $p_z+P(p_y-p_z)$, and the integrated contrast follows from the rate model. For $\Omega/2\pi=\Delta\nu=\SI{66}{MHz}$ and the shift $\delta f=\SI{50}{MHz}$ produced by a \SI{100}{mV} action potential at $\dS=\SI{2}{MHz}$ per $\VpMuM$ in the core field, Eq.~\eqref{eq:rabi_supp} gives $P=0.54$, and the contrast falls from $-\SI{19.7}{\percent}$ to $-\SI{10.6}{\percent}$.

Near resonance $P\simeq1-(\delta f/\Omega)^2+\mathcal{O}\!\left[(\delta f/\Omega)^4\right]$. The sine factor deviates from one only at fourth order in $\delta f/\Omega$, so the leading correction comes from the Lorentzian prefactor. The pulsed scheme is therefore quadratic at exact resonance and has to be operated at a deliberate detuning, in the same way as a slope-detection probe is placed on the flank of the line and not at its center. Operated in this way and with $\Omega$ matched to $\Delta\nu$, the two schemes have leading slopes $dC/df$ of the same order, $C/\Delta\nu$, and therefore the same $\etaV$ up to a factor of order one. We quote the slope-detection value throughout.

A frequency-locked readout that alternates between two points on the line needs two measurements per sample. It costs a factor of about 2 in the number of molecules relative to the single-point slope estimate used in this paper.

\suppsec{Photon statistics of the readout}
\label{sec:photon_supp}\label{app:photon}

\subsection{Shot-noise floor at the as-built photon flux}

For slope detection on an ODMR line of full width $\Delta\nu$ with contrast $C$ and detected photon rate $\dot n$, the shot-noise-limited frequency sensitivity is~\scite{Barry2020}
\begin{equation}
\eta_f\simeq\mathcal{P}_F\,\frac{\Delta\nu}{C\sqrt{\dot n}},\qquad \mathcal{P}_F=\frac{4}{3\sqrt3}\approx0.77 .
\label{eq:cwodmr}
\end{equation}
The device of Ref.~\scite{Feder2025} detects about 0.167 photons per cycle from the whole ensemble of $N_0=\num{7.73e8}$ molecules, which is $n_0=\num{2.16e-10}$ detected photons per molecule per cycle. Each cycle contains an initialization pulse and a readout pulse of about \SI{30}{\micro s} each~\scite{Feder2025}, so the cycle time is $\tau_{c,0}\approx\SI{60}{\micro s}$ and the ensemble detects $\dot n\approx\SI{2.8e3}{s^{-1}}$. With $\Delta\nu=\SI{66}{MHz}$ and $C=\SI{8}{\percent}$, Eq.~\eqref{eq:cwodmr} gives
\begin{equation}
\eta_f^{\rm shot}\approx0.77\times\frac{\SI{6.6e7}{Hz}}{0.08\times\sqrt{\SI{2.8e3}{s^{-1}}}}\approx\SI{1.2e7}{Hz/\sqrt{Hz}},
\end{equation}
or $\eta_B^{\rm shot}=\eta_f^{\rm shot}/\gamma_e\approx\SI{0.43}{mT/\sqrt{Hz}}$. This lies a factor of 6.3 below the measured \SI{2.7}{mT/\sqrt{Hz}}. The factor depends on the assumed cycle time and contrast. It scales as $\tau_{c,0}^{-1/2}$, so it ranges from 8.9 to 4.4 for cycle times of 30 to \SI{120}{\micro s}, and it falls to 2.4 for $C=\SI{3}{\percent}$. The as-built readout is therefore limited by technical noise by a factor of about 6, and the reference sensitivity used in Sec.~\ref{sec:sens} of the main text is conservative by the same factor.

\subsection{Ceiling set by the optical cycling manifold}

The headroom above is technical and says nothing about how many photons the molecule can supply. That number follows from the photophysics~\scite{FederPC}. An optically read spin qubit cycles in a bright manifold until it is shelved into a dark state, so the largest number of photons per measurement cycle is
\begin{equation}
n_{\rm cyc}=\frac{\tau_{\rm shelve}}{\tau_{\rm rad}} ,
\label{eq:ncyc_supp}
\end{equation}
the mean time spent in the cycling manifold divided by its radiative lifetime. In the NV center the triplet cycles and the singlet is dark. With $\tau_{\rm shelve}\approx\SI{300}{ns}$ and $\tau_{\rm rad}\approx\SI{12}{ns}$ this gives $n_{\rm cyc}^{\rm NV}\approx25$. In the FPSQ the singlet cycles and the triplet is dark. Each excitation ends in the triplet with probability $\Phi_{\rm ISC}$, so the mean number of excitations before shelving is $1/\Phi_{\rm ISC}$, and each excitation yields a photon with probability $\Phi_{\rm fl}$. In terms of lifetimes, $\tau_{\rm shelve}=\tau_{\rm fl}/\Phi_{\rm ISC}\approx\SI{1}{\micro s}$ for a fluorescence lifetime $\tau_{\rm fl}\approx\SI{3}{ns}$, and $\tau_{\rm rad}=\tau_{\rm fl}/\Phi_{\rm fl}$. Equation~\eqref{eq:ncyc_supp} then gives
\begin{equation}
n_{\rm cyc}^{\rm FPSQ}=\frac{\Phi_{\rm fl}}{\Phi_{\rm ISC}} ,
\label{eq:ncyc_fpsq_supp}
\end{equation}
which is $1/\Phi_{\rm ISC}\approx333$ in the best case of unit quantum yield and about 200 with the measured quantum yield of EYFP, $\Phi_{\rm fl}=0.61$~\scite{Shaner2005}. The photon yield of the chromophore per cycle therefore exceeds that of the NV center by a factor of 8 to 13, or 2.9 to 3.7 in sensitivity. Reaching Eq.~\eqref{eq:ncyc_fpsq_supp} requires a high triplet population and a readout that lets the population returned by RISC cycle in the singlet manifold and counts its photons. In the present readout each RISC event yields about one delayed photon.

We evaluate two tiers, NV parity ($n=25$) and the cycling ceiling ($n=333$), with unit shelving efficiency, an end-to-end detection efficiency $\eta_{\rm det}=\SI{1}{\percent}$ and a cycle time $\tau_c=\SI{5}{\micro s}$. The detected photon rates per molecule then exceed the as-built rate $n_0/\tau_{c,0}$ by $\num{1.4e10}$ and $\num{1.9e11}$. Substituting $\dot n=N\eta_{\rm det}n/\tau_c$ into Eq.~\eqref{eq:cwodmr} gives, at the reference ensemble $N_0$,
\begin{equation}
\eta_f^{\rm NV}\approx\SI{102}{Hz/\sqrt{Hz}}\ \ (\eta_B\approx\SI{3.6}{nT/\sqrt{Hz}}),\qquad
\eta_f^{\rm cyc}\approx\SI{28}{Hz/\sqrt{Hz}}\ \ (\eta_B\approx\SI{1.0}{nT/\sqrt{Hz}}).
\end{equation}
With the measured quantum yield the cycling tier gives \SI{36}{Hz/\sqrt{Hz}}. Table~\ref{tab:photon} collects the tiers.

\begin{table}[!htb]
\caption{\label{tab:photon}Readout tiers. The photon number $n$ is emitted per molecule per cycle, and $R$ is the detected photon rate per molecule relative to the as-built device. The sensitivity $\etaB$ is evaluated at $N_0$ with $C=\SI{8}{\percent}$ and $\Delta\nu=\SI{66}{MHz}$. The last column gives the time a molecule lasts before it bleaches ($n_{\rm bleach}=\num{1e4}$), as set by the initialization cost of Eq.~\eqref{eq:init} of the main text.}
\begin{ruledtabular}
\begin{tabular}{lcccc}
Tier & $n$ & $R$ & $\etaB$ & Lifetime \\
\colrule
Measured device & unknown & 1 & \SI{2.7}{mT/\sqrt{Hz}} & $(\SI{3}{ms})/\zeta_0$ \\
As-built, shot noise & unknown & 1 & \SI{0.43}{mT/\sqrt{Hz}} & $(\SI{3}{ms})/\zeta_0$ \\
Projected~\scite{Feder2025} & unknown & $2.5\times10^{5}$ & \SI{5.4}{\micro T/\sqrt{Hz}} & unknown \\
NV parity & 25 & \num{1.4e10} & \SI{3.6}{nT/\sqrt{Hz}} & \SI{0.25}{ms} \\
Cycling ceiling & 333 & \num{1.9e11} & \SI{1.0}{nT/\sqrt{Hz}} & \SI{0.25}{ms} \\
\end{tabular}
\end{ruledtabular}
\end{table}

\subsection{Relation to the Methods estimate of Feder \textit{et al.}}

Feder \textit{et al.} estimate that an improved optical readout would raise the signal photons by a factor of $2.75\times10^7/\zeta_0$, where $\zeta_0$ is the present triplet population, which is not known~\scite{Feder2025}. This factor is the product of a cyclicity gain of 333, a collection gain of 810, a numerical-aperture gain of 3.4 and a duty-cycle gain of 30. Our NV-parity and cycling tiers correspond to rate gains of $\num{1.4e10}$ and $\num{1.9e11}$. They equal the Methods estimate for $\zeta_0\approx\num{2e-3}$ and \num{1.5e-4}, respectively. The two approaches therefore agree if the present triplet population is of order $10^{-4}$ to $10^{-3}$. The headline projection of Ref.~\scite{Feder2025}, a sensitivity at least 500 times better than the measured one, is a gain in sensitivity. It corresponds to a factor of about $2.5\times10^5$ in detected photons, about 300 from the singlet-cycling readout and 810 from better collection. We call it the projected readout and use $R=2.5\times10^5$ in Eq.~\eqref{eq:etaf} of the main text.

\subsection{Initialization cost and survival}

Every protocol that initializes the triplet by intersystem crossing pays for the initialization in prompt fluorescence. A cycle with shelving probability $\zeta$ costs on average
\begin{equation}
n_{\rm init}=\zeta\,\frac{\Phi_{\rm fl}}{\Phi_{\rm ISC}}\approx200\,\zeta
\label{eq:init_supp}
\end{equation}
emitted photons before the molecule is shelved. Over its life a molecule emits $n_{\rm bleach}$ photons. Photobleaching yields of fluorescent proteins in single-molecule experiments are of the order of $10^{-4}$ to $10^{-5}$ (see, e.g., Ref.~\scite{Harms2001}). Dividing $\Phi_{\rm fl}=0.61$ by such yields gives roughly \num{6e3} to \num{6e4} emitted photons before bleaching. For eYFP itself, Harms \textit{et al.} report yields of \num{5.5e-5} in a gel and \num{7.2e-5} on a membrane~\scite{Harms2001}, which correspond to about \num{1.1e4} and \num{8e3} emitted photons. The same authors report a maximum emission rate of \num{3100} photons per ms and bleaching times of \SI{3.5}{ms} in the gel and \SI{2.6}{ms} on the membrane at saturating intensity, and the products of these numbers give the same photon counts within \SI{10}{\percent}. We adopt $n_{\rm bleach}=\num{1e4}$ and carry the band \num{8e3} to \num{3e4} through the figures as an assumed uncertainty range and not as a measured one. A molecule therefore completes about $n_{\rm bleach}/n_{\rm init}\approx49/\zeta$ cycles. At unit shelving efficiency and $\tau_c=\SI{5}{\micro s}$ it lasts about \SI{0.25}{ms}. With unit quantum yield the initialization costs 333 photons and the molecule lasts 30 cycles, or \SI{0.15}{ms}. The as-built protocol pays the same cost with its own $\zeta_0$. At its \SI{60}{\micro s} cycle a molecule lasts $(\SI{3}{ms})/\zeta_0$, which is about \SI{0.3}{s} for $\zeta_0=10^{-2}$ and \SI{3}{s} for $\zeta_0=10^{-3}$.

The OADF readout yields at most one photon per cycle and therefore discards more than \SI{99}{\percent} of the photons that initialization costs. A readout that counts the singlet cycling after RISC turns the initialization photons into signal, because the returned population cycles in the same manifold. The NV-parity tier would use only 25 of the roughly 200 photons spent per cycle. This is why we take the singlet-cycling readout as the reference for the photostability floor.

\subsection{Photostability floor}

With a singlet-cycling readout the total number of detected photons that a molecule can contribute is $\eta_{\rm det}n_{\rm bleach}$, independent of the readout rate. Over a record of length $T$ the detected photon rate of an ensemble of $N$ molecules is therefore at most $N\eta_{\rm det}n_{\rm bleach}/T$, and Eq.~\eqref{eq:cwodmr} gives
\begin{equation}
\eta_V^{\rm bleach}=\mathcal{P}_F\,\frac{\Delta\nu}{C}\sqrt{\frac{T}{N\eta_{\rm det}n_{\rm bleach}}}\Big/\frac{df}{dV} .
\label{eq:etaV_bleach_supp}
\end{equation}
Setting $\eta_V^{\rm bleach}$ equal to the target gives Eq.~\eqref{eq:Nreq} of the main text. We take $T=\SI{1}{s}$, $\eta_{\rm det}=0.01$, $n_{\rm bleach}=\num{1e4}$ and an oriented and embedded ensemble. The single-action-potential target $\etaV=\SI{1.05}{mV/\sqrt{Hz}}$ is then reached at $N\approx\num{3.0e6}$ for the central coefficient. The requirement is \num{6.5e7} at \SI{0.03}{MHz} per $\VpMuM$, \num{2.3e5} at \SI{0.5}{MHz} per $\VpMuM$ and \num{5.8e4} at \SI{1}{MHz} per $\VpMuM$. A record of \SI{60}{s} needs sixty times more molecules. Taking $n_{\rm bleach}$ at the ends of the band \num{8e3} to \num{3e4} multiplies every one of these numbers by 1.25 and 0.33 respectively.

\subsection{Single events and the supply of fresh molecules}

For a single transient the relevant quantity is the number of photons detected within the event. At unit shelving efficiency a molecule emits all of its photons before bleaching in about \SI{0.25}{ms}, so within an action potential of \SI{1}{ms} it can deliver all of its $\eta_{\rm det}n_{\rm bleach}\approx100$ detected photons. The single-shot resolution of one molecule is then
\begin{equation}
\delta V_1=\mathcal{P}_F\,\frac{\Delta\nu}{C\sqrt{\eta_{\rm det}n_{\rm bleach}}}\Big/\frac{df}{dV}\approx\SI{1.8}{V}
\label{eq:dv1_supp}
\end{equation}
at the central coefficient, and about \num{3e+03} molecules resolve a \SI{100}{mV} event with a signal-to-noise ratio of 3. At \SI{0.5}{MHz} per $\VpMuM$ about \num{2.3e+02} molecules suffice. Such a measurement uses up the molecules, so it can be repeated only as fast as fresh molecules arrive.

Lateral diffusion supplies them. A diffraction-limited spot of radius $r\approx\SI{0.13}{\micro m}$ exchanges its molecules on the time scale $r^2/4D_{\rm lat}$. Proteins in the plasma membrane diffuse with $D_{\rm lat}$ between about 0.01 and \SI{1}{\micro m^2/s} (see Ref.~\scite{Kusumi2005} for a review), so the exchange time lies between 4 and \SI{400}{ms}. A molecule entering the spot is shelved and bleached within about \SI{0.25}{ms}, well before it leaves. At $\sigma=\SI{e4}{\micro m^{-2}}$ the spot holds about 500 molecules, so diffusion delivers of order $10^3$ to $10^4$ fresh molecules per second. A \SI{1}{s} recording from one spot can therefore draw on that many molecules. This falls short of the photostability requirement of $3.0\times10^6$ at the central coefficient and approaches the requirement of $2.3\times10^5$ at the top of the estimated range. The bleached molecules return to the pool of the cell, which sets the overall duration. A soma of \SI{20}{\micro m} diameter at $\sigma=\SI{e4}{\micro m^{-2}}$ holds about $1.3\times10^7$ molecules and supports about \SI{4}{s} of recording at the central coefficient.

\subsection{Pixel requirements for voltage imaging}
\label{sec:pixel_supp}

An imaging measurement is described by three numbers, which are the pixel side, the voltage resolution and the recording time. They follow from the photostability floor of Eq.~\eqref{eq:etaV_bleach_supp} and from the expression density $\sigma$.

A square pixel of side $L$ holds $N=\sigma L^2$ molecules. Consider first one snapshot that is short enough for a molecule to emit all of its photons before bleaching within it, which means shorter than about \SI{0.25}{ms} at unit shelving efficiency. The resolution of $N$ molecules improves as $N^{-1/2}$, so
\begin{equation}
\delta V(L)=\frac{\delta V_1}{\sqrt{\sigma}\,L},\qquad
L(\delta V)=\frac{\delta V_1}{\sqrt{\sigma}\,\delta V},
\label{eq:pixel_supp}
\end{equation}
with $\delta V_1$ the single-molecule snapshot resolution of Eq.~\eqref{eq:dv1_supp}. The pixel side is therefore inversely proportional to the voltage resolution, which is the unit slope seen in Fig.~\ref{fig:imaging}(a) of the main text, and it scales as $\sigma^{-1/2}$. At $\sigma=\SI{e4}{\micro m^{-2}}$ and the central coefficient, $\delta V_1=\SI{1.8}{V}$ gives $L=\SI{0.546}{\micro m}$ for $\delta V=\SI{33}{mV}$, $L=\SI{3.64}{\micro m}$ for \SI{5}{mV} and $L=\SI{18.2}{\micro m}$ for \SI{1}{mV}. The same three pixels are 2.54, 16.9 and \SI{84.7}{\micro m} at \SI{0.03}{MHz} per $\VpMuM$, and 0.152, 1.02 and \SI{5.08}{\micro m} at \SI{0.5}{MHz} per $\VpMuM$. With the linewidth at its room-temperature lifetime limit and the central coefficient they are 0.020, 0.135 and \SI{0.676}{\micro m}.

Now consider continuous recording at the single-action-potential sensitivity $\etaV^{\rm target}$. Equation~\eqref{eq:Nreq} of the main text gives the number of molecules $N_{\rm req}(T)$ that a record of length $T$ needs, and it is proportional to $T$. A pixel of side $L$ supplies $\sigma L^2$ molecules, so the record it can sustain without replenishment is
\begin{equation}
T_{\max}(L)=\frac{\sigma L^{2}}{N_{\rm req}(\SI{1}{s})}\times\SI{1}{s}.
\label{eq:trec_supp}
\end{equation}
The recording time therefore grows as the area of the pixel and as $\sigma$. At the central coefficient, $N_{\rm req}(\SI{1}{s})=\num{2.98e+06}$ gives \SI{3.4}{ms} for $L=\SI{1}{\micro m}$, \SI{84}{ms} for $L=\SI{5}{\micro m}$ and \SI{1.34}{s} for $L=\SI{20}{\micro m}$. At \SI{0.03}{MHz} per $\VpMuM$ the same pixels give \SI{0.15}{ms}, \SI{3.9}{ms} and \SI{62}{ms}. At \SI{0.5}{MHz} per $\VpMuM$ they give \SI{43}{ms}, \SI{1.08}{s} and \SI{17.2}{s}. With a lifetime-limited line at the central coefficient they give \SI{2.43}{s}, \SI{60.7}{s} and \SI{972}{s}.

Three points qualify these numbers. The snapshot result assumes the cycling-ceiling photon rate, since all photons have to be emitted within the event. The recording result assumes no replenishment, so lateral diffusion and protein turnover extend it as described above. Both assume that the molecules in a pixel are oriented and embedded, so a real construct multiplies the pixel side by $1/(fS_1)$ and divides the recording time by $(fS_1)^2$.

\subsection{Validity of the photon shot-noise form}

The contrast of an OADF or singlet-cycling readout is a difference in the expected number of photons from the two spin states. If a molecule yields $n_{\rm det}=\eta_{\rm det}n$ detected photons per cycle, the measurement is limited by photon shot noise as long as $C^2n_{\rm det}\ll1$, and Eq.~\eqref{eq:cwodmr} then holds. For $C=\SI{8}{\percent}$, $\eta_{\rm det}=\SI{1}{\percent}$ and $n=333$ the product is 0.02. At much larger detection efficiencies the spin-projection noise of each molecule would add to the photon noise, and the readout fidelity would have to be included.

\subsection{Burst statistics and the Fano factor}
\label{sec:fano}

Equation~\eqref{eq:cwodmr} treats the detected photons as independent Poisson events. A singlet-cycling readout emits its photons in bursts, because each excitation that does not end in the triplet returns the molecule to the same cycling manifold. In a simple model every excitation shelves the molecule with the probability $\Phi_{\rm ISC}$, independently of the others. The number of detected photons per shelving event is then geometrically distributed with mean $\mu=\eta_{\rm det}\,n_{\rm cyc}$, which is about 2 for $\eta_{\rm det}=\SI{1}{\percent}$ and $n_{\rm cyc}\approx200$. Shelving events occur as a Poisson process, so the total count is a compound Poisson variable and its Fano factor is $F=\langle K^2\rangle/\langle K\rangle=1+2\mu$ for a geometric burst size $K$. This gives $F\approx5$ at $\mu=2$ and $F\approx3$ at $\mu=1$.

A Fano factor $F$ enlarges the frequency noise by $\sqrt{F}$ relative to Eq.~\eqref{eq:cwodmr}. At fixed sensitivity it multiplies the molecule number of Eq.~\eqref{eq:Nreq} in the main text by $F$ and the pixel side by $\sqrt{F}$. The numbers in Secs.~\ref{sec:sens} to \ref{sec:results} of the main text assume $F=1$. The model above is a simplified picture. It ignores correlations between bursts, the finite readout window and the dark counts of the detector, and the factor that applies to a real device has to be calculated for the chosen protocol or measured. We have not propagated $F$ through the figures, and we regard it as an open limitation of the estimate.

\suppsec{Estimate of the triplet Stark coefficient}
\label{sec:est_supp}

\paragraph*{Mechanism.} The ZFS of an organic triplet comes mainly from the magnetic dipolar interaction of the two unpaired electrons,
\begin{equation}
\hat H_{ss}=\frac{\mu_0g^2\mu_B^2}{4\pi}\,\frac{r_{12}^2\,\hat{\bm s}_1\!\cdot\hat{\bm s}_2-3(\hat{\bm s}_1\!\cdot\bm r_{12})(\hat{\bm s}_2\!\cdot\bm r_{12})}{r_{12}^5},
\end{equation}
a two-electron operator. Projected onto a triplet with spatial wave function $\Psi_n$ it gives a ZFS tensor that is an expectation value over the pair density of $\Psi_n$. An electric field affects the ZFS only by polarizing this wave function. To first order in the field it mixes other triplets $\lvert T_n\rangle$ into $\lvert T_1\rangle$ with amplitudes $\langle T_n\rvert\hat{\bm\mu}\cdot\Evec\lvert T_1\rangle/(E_1-E_n)$. Spin--orbit coupling is weak in this light-atom chromophore and does not change the argument. The resulting change in $D$ is
\begin{equation}
\frac{dD}{d\mathcal{E}}\simeq2\sum_{n\neq1}\frac{\langle T_1\rvert\hat{\bm\mu}\cdot\hat{\bm e}\lvert T_n\rangle\,\langle T_n\rvert\hat H_{ss}^{(D)}\lvert T_1\rangle}{E_n-E_1},
\label{eq:sos_supp}
\end{equation}
where $\hat H_{ss}^{(D)}$ is the part of the spin--spin operator that sets $D$ and $\hat{\bm e}$ is the field direction. The same expression with the $E$ part of the operator gives $dE/d\mathcal{E}$. The numerator contains the transition dipole between $T_1$ and $T_n$ and the off-diagonal element of the spin--spin operator between the two spatial states. The permanent dipole of $T_1$ does not appear. An expression of this form is the triplet analog of the sum-over-states treatment of the ground-state Stark effect of the NV center~\scite{Doherty2012}.

\paragraph*{Leading term.} The OADF readout drives $T_1\to T_2$ at \SI{912}{nm}~\scite{Feder2025}. The nearest triplet therefore lies $\Delta E_{12}=hc/\SI{912}{nm}=\SI{1.36}{eV}$ above $T_1$, and the transition between the two is optically allowed. Let $\lvert\mu_{12}\rvert$ be its transition dipole and $x\equiv\lvert D_{12}\rvert/D$ the ratio of the off-diagonal spin--spin element to the ZFS. The off-diagonal element involves the same pair of unpaired electrons and cannot exceed the diagonal scale by much, so $x\lesssim1$. The $T_2$ term gives the fractional response
\begin{equation}
\beta\equiv\frac{1}{D}\frac{dD}{d\mathcal{E}}\approx\frac{2x\,\lvert\mu_{12}\rvert}{\Delta E_{12}}
\approx\num{3.06e-5}\,x\,\tilde\mu\ \text{per}\ \VpMuM ,
\end{equation}
where $\tilde\mu$ is the transition dipole in debye and we used $\SI{1}{D}\times\SI{1}{\VpMuM}=\SI{2.08e-5}{eV}$. Table~\ref{tab:sos} lists the resulting coefficient $\dS=\beta D$ for a range of transition dipoles and values of $x$. Higher triplets lie further away. They add terms of similar or smaller size whose signs are not known, so the $T_2$ term sets the scale but not a strict bound.

\begin{table}[!htb]
\centering
\caption{\label{tab:sos}Triplet Stark coefficient $\dS=\beta D$ (MHz per $\VpMuM$) from the $T_2$ term of Eq.~\eqref{eq:sos_supp} with $\Delta E_{12}=\SI{1.36}{eV}$ and $D=\SI{2.356}{GHz}$.}
\begin{ruledtabular}
\begin{tabular}{lccc}
& $x=0.1$ & $x=0.3$ & $x=1$ \\
\colrule
$\lvert\mu_{12}\rvert=\SI{1}{D}$ & 0.007 & 0.022 & 0.072 \\
$\lvert\mu_{12}\rvert=\SI{3}{D}$ & 0.022 & 0.065 & 0.22 \\
$\lvert\mu_{12}\rvert=\SI{6}{D}$ & 0.043 & 0.13 & 0.43 \\
\end{tabular}
\end{ruledtabular}
\end{table}

\paragraph*{Transfer from the NV ground state.} The NV ground state is also an orbital singlet with optical gaps of order \SI{1}{eV}. Its transverse coefficient $\dperp=\SI{0.17}{MHz}$ per $\VpMuM$~\scite{VanOort1990} and its ZFS of \SI{2.87}{GHz} give the fractional response $\beta_{\rm gs}=\num{5.9e-5}$ per $\VpMuM$. This lies within the range of Table~\ref{tab:sos}. Transferred to the FPSQ it gives $\dS=\beta_{\rm gs}D=\SI{0.14}{MHz}$ per $\VpMuM$, which we take as the central value.

\paragraph*{Why the NV excited state is not a reference.} An earlier heuristic scaled the fractional response by a permanent dipole and calibrated it on the excited state of the NV center. We do not use it, for two reasons. First, the large field response of the NV excited state comes from its orbital degeneracy. A field mixes the two components of the $E$ orbital doublet directly and to first order. The FPSQ triplet $T_1$ is orbitally nondegenerate, and its response arises only through the second-order mixing of Eq.~\eqref{eq:sos_supp}. Second, the shift of Ref.~\scite{Tamarat2006} belongs to the optical transition. It reflects a change in permanent dipole between ground and excited states and is not a response of the ZFS. A permanent dipole does not enter Eq.~\eqref{eq:sos_supp}, so there is no physical basis for a scaling with it.

\paragraph*{Bound from the linewidth.} The chromophore of a GFP-family protein sits in a strong internal field. Drobizhev \textit{et al.} studied fluorescent-protein variants that share the same anionic chromophore with one- and two-photon absorption and report internal fields at the chromophore of the order of megavolts per centimeter that differ between variants~\scite{Drobizhev2015}. We use $\sigma_E=30$, 100 and \SI{500}{\VpMuM} as illustrative values of the static disorder, and we do not treat them as measured. Any part of this disorder that is static on the time scale of the ODMR measurement broadens the line by $\dS\sigma_E$, where $\sigma_E$ is its projection onto the Stark vector. The observed width therefore bounds the coefficient, $\dS\lesssim\Delta\nu/\sigma_E$. For $\Delta\nu=\SI{66}{MHz}$ and $\sigma_E=30$, 100 and \SI{500}{\VpMuM} the bound is 2.2, 0.66 and \SI{0.13}{MHz} per $\VpMuM$. The fraction of the optical disorder that is static during a microsecond measurement is not known, which is why we quote a range. The bound becomes stronger if other mechanisms, such as hyperfine coupling, account for part of the width.

\paragraph*{Quadratic term.} A field-induced dipole $\mu_{\rm ind}=4\pi\varepsilon_0\alpha'\mathcal{E}$ with an aromatic polarizability volume $\alpha'\approx\SI{30}{\angstrom^3}$ is about \SI{0.025}{D} in the core field of \SI{25}{\VpMuM}. This is two orders of magnitude below the transition dipoles in Table~\ref{tab:sos}. The quadratic contribution to the ZFS shift is therefore negligible at physiological fields, in agreement with the strict linearity of the exact diagonalization over 0 to \SI{25}{\VpMuM}. The protein's internal field of several hundred $\VpMuM$ is a different matter. It enters as a static bias that is already part of the measured ZFS.

\paragraph*{What the estimate does not establish.} The argument fixes a decade and not a value. It assumes that the $T_2$ term is representative and that higher triplets do not add coherently. It does not include changes in the geometry of the chromophore or of its hydrogen bonds that a field might induce, and these could add to the electronic response. The linewidth bound assumes that the static disorder projects onto the Stark vector as it does onto $\Delta\mu$. The electric-field spin echo and the internal-field calibration of prediction P2 test the estimate directly.

\suppsec{Coherent readout and the linewidth}
\label{sec:ramsey_supp}

\paragraph*{Fixed photon number per cycle.} The FPSQ cycle is dominated by initialization and readout, which take microseconds, while the free evolution is limited to tens of nanoseconds at room temperature. The resource is therefore the number $n$ of detected photons per molecule per cycle and not the evolution time. For slope detection on a Lorentzian line of width $\Delta\nu=1/(\pi T_{2,\rm CW}^*)$ and depth $C$, the frequency uncertainty per cycle is $\delta f_{\rm CW}=\mathcal{P}_F\Delta\nu/(C\sqrt n)$. In a Ramsey sequence the phase accumulated in the free evolution $\tau$ is $2\pi\,\delta f\,\tau$. We assume that the measured room-temperature contrast $C$ is the depth of a saturated line, in which the populations of the two sublevels are equalized. A coherent fringe then swings over $2C$. The signal is $n[1-C(1-e^{-\tau/T_2^*}\cos\phi)]$, its largest slope with respect to frequency is $2\pi\tau\,nCe^{-\tau/T_2^*}$, and the uncertainty per cycle is $\delta f_{\rm R}=e^{\tau/T_2^*}/(2\pi C\tau\sqrt n)$. This is smallest at $\tau=T_2^*$, where $\delta f_{\rm R}=e/(2\pi CT_2^*\sqrt n)$. The ratio of the two uncertainties at equal photon number is
\begin{equation}
\frac{\etaV^{\rm Ramsey}}{\etaV^{\rm CW}}=\frac{e}{2\mathcal{P}_F}\,\frac{T_{2,\rm CW}^*}{\min(T_2^*,\tau_{\rm sig})},
\label{eq:ramsey_supp}
\end{equation}
which is Eq.~\eqref{eq:ramsey} of the main text. The cap $\tau\leq\tau_{\rm sig}\approx\SI{1}{ms}$ applies because evolution longer than the signal averages over its variation. A Ramsey readout helps only if $T_2^*>(e/2\mathcal{P}_F)T_{2,\rm CW}^*\approx1.77\,T_{2,\rm CW}^*$, and we cap the gain at one below that point. If instead the measured contrast already corresponds to full population transfer, the fringe swings over $C$, and the Ramsey uncertainty is twice as large. The lifetime-limited requirements of Sec.~\ref{sec:coherence} in the main text then increase by a factor of four, for example from $4.1\times10^3$ to $1.6\times10^4$ at the central coefficient. The familiar ratio $\sqrt{T_{2,\rm CW}^*/T_2^*}$ applies in the opposite regime, in which the free evolution dominates the cycle time and the resource is time.

\paragraph*{Comparison with slope detection on a narrowed line.} If the intrinsic line narrows to $1/(\pi T_2^*)$, slope detection on that line would give $\delta f=\mathcal{P}_F/(\pi CT_2^*\sqrt n)$, a factor $e/2\mathcal{P}_F\approx1.8$ better than Eq.~\eqref{eq:ramsey_supp} under the same contrast convention. Reaching the intrinsic width in slope detection requires weak driving, which lowers the contrast, so the two approaches differ by a factor of order one in practice. We quote the Ramsey estimate as the more conservative one.

\paragraph*{Room-temperature limit.} Feder \textit{et al.} describe the spin-lattice relaxation of the FPSQ below room temperature by a direct term and a Raman term, $1/T_1=AT+BT^7$~\scite{Feder2025}. With $A=\SI{43(8)}{s^{-1}K^{-1}}$ and $B=\SI{4.7(7)e-11}{s^{-1}K^{-7}}$ the relaxation time extrapolates to $T_1\approx\SI{0.11}{\micro s}$ at \SI{293}{K}. This extrapolation goes beyond the measured range. Feder \textit{et al.} obtain the fit only with both amplitudes free and do not identify the mechanisms, and the fitted form returns \SI{226}{\micro s} at \SI{80}{K} against the measured \SI{141(5)}{\micro s}, so the extrapolation is uncertain by at least a factor of two. It implies $T_2^*\leq2T_1\approx\SI{0.23}{\micro s}$ and a lifetime-limited width $1/(2\pi T_1)\approx\SI{1.4}{MHz}$, which is 48 times below the present width. At this limit Eq.~\eqref{eq:ramsey_supp} gives $\etaV^{\rm Ramsey}/\etaV^{\rm CW}=0.037$, a 27-fold gain in sensitivity and a 725-fold reduction of the required ensemble.

\paragraph*{Disorder floor.} The static field disorder of Sec.~\ref{sec:est_supp} adds $\dS\sigma_E$ to the inhomogeneous width. Once it dominates, $\Delta\nu\approx\dS\sigma_E$ and $\etaV\propto\Delta\nu/\dS\approx\sigma_E$, which no longer depends on the Stark coefficient. At \SI{0.14}{MHz} per $\VpMuM$ a disorder of \SI{10}{\VpMuM} gives \SI{1.4}{MHz}, equal to the lifetime limit. A disorder of \SI{100}{\VpMuM} gives \SI{14}{MHz}. Reaching the lifetime limit therefore requires an electrostatically homogeneous chromophore pocket in addition to the suppression of hyperfine broadening.

\paragraph*{Why dynamical decoupling does not help with spontaneous activity.} For a periodic signal at frequency $f_{\rm AC}$, a CPMG sequence with pulse spacing $1/(2f_{\rm AC})$ refocuses environmental dephasing while it accumulates the signal phase, which extends the usable time from $T_2^*$ to $T_2$. This requires the signal to be periodic and synchronous with the pulse train. A spontaneous action potential is a single slow transient of unknown timing. On the time scale of any pulse spacing short enough to decouple the environment it is quasi-static, so the pulses refocus the signal along with the noise. The filter function of a decoupling sequence has no weight at zero frequency, while the spectral content of an action potential lies below about \SI{1}{kHz}. For stimulus-locked events a Hahn echo with the event confined to one free-evolution interval refocuses static inhomogeneity and keeps the phase from the event, as in Sec.~\ref{sec:lefe}. The relevant time is then $T_2$, which at room temperature is also bounded by $2T_1$.

\suppsec{Systematic errors}
\label{sec:syst_supp}

\paragraph*{Thermal drift of the ZFS.} A temperature excursion $\delta T$ shifts the ZFS by $(dD/dT)\,\delta T$, which the sensor reports as the apparent voltage
\begin{equation}
\delta V_{\rm th}=\frac{(dD/dT)\,\delta T}{df/dV},\qquad \frac{df}{dV}=\dS f S_1\frac{1}{d_{\rm mem}} .
\end{equation}
For an embedded and oriented sensor at the central coefficient, $df/dV=\SI{34.9}{MHz/V}$. With the NV value $\lvert dD/dT\rvert=\SI{74.2(7)}{kHz/K}$, measured over \SIrange{280}{330}{K}~\scite{Acosta2010,Acosta2011erratum}, an excursion of \SI{1}{mK} gives \SI{2.1}{\micro V} and one of \SI{10}{mK} gives \SI{21}{\micro V}, far below an action potential. A scaffold with \SI{2}{MHz/K} and an excursion of \SI{100}{mK} would give \SI{5.7}{mV}. The same work reports $dE/(E\,dT)=\SI{-1.4(3)e-4}{K^{-1}}$ with $E$ between 4 and \SI{11}{MHz} for the NV centre~\scite{Acosta2010}, so $\lvert dE/dT\rvert$ is near \SI{1}{kHz/K}, which is 1 to \SI{2}{\percent} of $\lvert dD/dT\rvert$. The ratio of \SI{10}{\percent} assumed in Fig.~\ref{fig:limits}(b) of the main text is therefore conservative by about an order of magnitude if the protein behaves like the NV centre. A change of $D$ alone displaces both zero-field lines together, so the differential observable $f_+-f_-=2E$ rejects it to first order. Any perturbation that acts only on $D$, such as temperature, hydrostatic pressure or isotropic strain, is rejected in this channel. For a rhombic molecular triplet $E$ also changes with temperature, so the rejection is partial and set by $\lvert dE/dT\rvert/\lvert dD/dT\rvert$, which has not been measured for the FPSQ.

\paragraph*{Membrane dipole potential.} A phosphatidylcholine bilayer has an intrinsic dipole potential that is positive in the interior and is usually quoted at a few hundred millivolts, with values that depend on the method (see Refs.~\scite{Clarke2001,Gross1994}). If it drops across an interfacial layer about one nanometer thick, it produces fields of $10^{8}$ to \SI{e9}{V/m} there, which is an estimate of our own and is four to forty times the action-potential field. At the central coefficient a field of \SI{1e8}{V/m} shifts the ZFS by about \SI{14}{MHz}, half the present linewidth, and a field of \SI{e9}{V/m} by \SI{140}{MHz}. The shift is static and does not affect the detection of transients. Its spatial variation broadens the line, and slow changes of the dipole potential with cholesterol content or lipid packing appear as slow apparent voltages. The offset also suggests a calibration without electrodes. Comparing the ZFS of an embedded construct with that of the same construct in solution gives $\dS\mathcal{E}_{\rm dip}$, and modulating the dipole potential with cholesterol or phloretin provides a controlled variation. Other effects of the membrane environment on the ZFS have to be separated from the Stark shift in such a comparison.

\paragraph*{Photobleaching.} Section~\ref{sec:photon_supp} treats photobleaching as the resource that limits the sensor. Two points matter for the design of experiments. The cost of a measurement grows linearly with the record length, so recordings should be short and triggered. The \SI{912}{nm} light of the readout may reduce triplet-mediated bleaching, since near-infrared co-illumination reduced the photobleaching of a range of fluorescent proteins by factors of 1.5 to 9.2 through triplet re-excitation and RISC~\scite{Ludvikova2024}. A joint optimization of brightness, shelving efficiency and bleaching needs photophysical cross sections that are not yet available for this system.

\suppsec{Parameter tables}
\label{sec:tables}

This section lists the inputs with their sources and the main derived quantities. The membrane and electrostatic parameters are in Table~\ref{tab:membrane} of Sec.~\ref{sec:electro_supp}. All inputs are taken from the cited literature or are stated assumptions. The only calibration is that of the illustrative OADF rate model to the reported contrast. Table~\ref{tab:platform} lists the parameters of the fluorescent-protein spin qubit.

\begin{table}[!htb]
\centering
\caption{\label{tab:platform}Parameters of the fluorescent-protein spin qubit. Values are from Feder \textit{et al.}~\scite{Feder2025} unless another source is given.}
\begin{ruledtabular}
\begin{tabular}{L{0.43\columnwidth}L{0.16\columnwidth}L{0.31\columnwidth}}
Quantity & Symbol & Value \\
\colrule
Axial and rhombic ZFS & $D$, $E$ & \SI{2.356(4)}{GHz}, \SI{0.458(3)}{GHz} \\
Zero-field transitions & $D+E$, $D-E$, $2E$ & \SI{2.814}{GHz}, \SI{1.898}{GHz}, \SI{0.916}{GHz} \\
Electron gyromagnetic ratio & $\gamma_e$ & \SI{28.025}{GHz/T} \\
ODMR linewidth, full width at half maximum ($2\gamma$, see Sec.~\ref{sec:readout_supp}) & $\Delta\nu$ & \SI{66(8)}{MHz} \\
Spin contrast at \SI{80}{K} on $f_+$ & $C$ & \SI{20}{\percent} \\
Spin contrast at \SI{80}{K} on $f_-$ (illustrative value in the rate model) & $C$ & \SI{10}{\percent} \\
Spin contrast at room temperature in bacterial cells & $C_0$ & \SI{8}{\percent} \\
Room-temperature DC magnetic sensitivity at \SI{36.5}{mT} & $\eta_B^0$ & \SI{2.7}{mT/\sqrt{Hz}} \\
Reference ensemble size & $N_0$ & \num{7.73e8} \\
Detected photons per cycle, whole ensemble & & \num{0.167} \\
Detected photons per molecule per cycle, as built & $n_0$ & \num{2.16e-10} \\
As-built cycle time (initialization plus readout) & $\tau_{c,0}$ & about \SI{60}{\micro s} \\
Projected gain in sensitivity & & at least 500 \\
Methods estimate of the gain in signal photons & & $2.75\times10^7/\zeta_0$ \\
Readout pump ($T_1\to T_2$) & $\lambda$, $\Delta E_{12}$ & \SI{912}{nm}, \SI{1.36}{eV} \\
Hahn-echo and CPMG coherence times at \SI{80}{K} & $T_2$ & \SI{1.5(2)}{\micro s}, \SI{16(2)}{\micro s} \\
Spin-lattice relaxation & $1/T_1$ & $AT+BT^7$, $A=\SI{43(8)}{s^{-1}K^{-1}}$, $B=\SI{4.7(7)e-11}{s^{-1}K^{-7}}$ \\
Fluorescence lifetime~\scite{Feder2025} & $\tau_{\rm fl}$ & about \SI{3}{ns} \\
Triplet yield, assumed for EYFP~\scite{Feder2025,Rane2023,Peng2021,Ringemann2008} & $\Phi_{\rm ISC}$ & about 0.003 \\
Fluorescence quantum yield of EYFP~\scite{Shaner2005} & $\Phi_{\rm fl}$ & 0.61 \\
Photons emitted before bleaching, inferred~\scite{Harms2001,Shaner2005} & $n_{\rm bleach}$ & \num{1e4} (band \num{8e3} to \num{3e4}) \\
Photons per cycle from the cycling manifold, FPSQ~\scite{Feder2025,Shaner2005} & $\Phi_{\rm fl}/\Phi_{\rm ISC}$ & 333 at unit yield, 203 with $\Phi_{\rm fl}=0.61$ \\
Photons per cycle from the cycling manifold, NV center~\scite{FederPC} & $\tau_{\rm shelve}/\tau_{\rm rad}$ & 25 \\
Detection efficiency and cycle time (assumed) & $\eta_{\rm det}$, $\tau_c$ & \SI{1}{\percent}, \SI{5}{\micro s} \\
\end{tabular}
\end{ruledtabular}
\end{table}

Table~\ref{tab:stark} collects the reference values for the Stark coefficient that frame the estimated range.

\begin{table}[!htb]
\centering
\caption{\label{tab:stark}Reference values for the Stark coefficient.}
\begin{ruledtabular}
\begin{tabular}{L{0.46\columnwidth}L{0.26\columnwidth}L{0.18\columnwidth}}
Quantity & Value & Source \\
\colrule
NV ground state, transverse coefficient $\dperp$ & \SI{0.17}{MHz} per $\VpMuM$ & Refs.~\scite{VanOort1990,Doherty2012} \\
NV ground state, axial coefficient $\dpar$ & \SI{3.5e-3}{MHz} per $\VpMuM$ & Ref.~\scite{VanOort1990} \\
NV ground state, fractional response $\dperp/D_{\rm NV}$ & \num{5.9e-5} per $\VpMuM$ & Ref.~\scite{VanOort1990} \\
FPSQ, sum-over-states estimate (Table~\ref{tab:sos}) & 0.007 to \SI{0.43}{MHz} per $\VpMuM$ & This work \\
FPSQ, bound from the linewidth & 0.13 to \SI{0.66}{MHz} per $\VpMuM$ & This work, field scale from Ref.~\scite{Drobizhev2015} \\
FPSQ, adopted range and central value & 0.03 to 0.5, central \SI{0.14}{MHz} per $\VpMuM$ & This work \\
Swept range & 0.01 to \SI{300}{MHz} per $\VpMuM$ & This work \\
Optical $f\lvert\Delta\mu\rvert$, wild-type GFP and S65T at \SI{77}{K} (not a ZFS response) & several debye & Ref.~\scite{Bublitz1998} \\
Optical $\lvert\Delta\mu\rvert$, anionic chromophore in citrine and EGFP & of order one to a few D & Ref.~\scite{Drobizhev2015} \\
\end{tabular}
\end{ruledtabular}
\end{table}

Table~\ref{tab:derived} gives the main derived quantities at the operating point of the main text.

\begin{table}[!htb]
\centering
\caption{\label{tab:derived}Main derived quantities. Equation numbers without the prefix S refer to the main text. Unless stated otherwise the operating point is an oriented ($S_1=1$) and embedded ($f=1$) ensemble at room temperature with the central coefficient $\dS=\SI{0.14}{MHz}$ per $\VpMuM$.}
\begin{ruledtabular}
\begin{tabular}{L{0.40\columnwidth}L{0.22\columnwidth}L{0.28\columnwidth}}
Quantity & Expression or source & Value \\
\colrule
Reference frequency sensitivity & $\gamma_e\eta_B^0$ & \SI{76}{MHz/\sqrt{Hz}} \\
Shot-noise floor of the as-built readout & Sec.~\ref{sec:photon_supp} & \SI{0.43}{mT/\sqrt{Hz}}, 6.3 times below $\eta_B^0$ \\
Powder RMS broadening ($\dpar=\dperp=\SI{1}{MHz}$ per $\VpMuM$) & $\mathcal{E}_0\sqrt{(\dpar^2+\dperp^2)/3}$ & \SI{20.4}{MHz} \\
Isotropic second-order residual (same $d$) & $(\dperp\mathcal{E}_0)^2/6E$ & \SI{0.23}{MHz} \\
Field factor, upright barrel in contact, 3-D & Table~\ref{tab:pbv} & \num{1.9e-2} \\
Field factor, side-on barrel with rim inserted, 3-D & Table~\ref{tab:pbv} & 0.21 \\
Single-action-potential target & $V_{\rm AP}/(3\sqrt{\SI{1}{kHz}})$ & \SI{1.05}{mV/\sqrt{Hz}} \\
Transduction slope & $\dS fS_1/d_{\rm mem}$ & \SI{34.9}{MHz/V} \\
Line shift per action potential & & \SI{3.5}{MHz} \\
Sensitivity at $N_0$, NV parity and cycling ceiling & Eq.~\eqref{eq:cwodmr} & \SI{3.6}{nT/\sqrt{Hz}}, \SI{1.0}{nT/\sqrt{Hz}} \\
Initialization cost per cycle & Eq.~\eqref{eq:init_supp} & about $200\zeta$ photons \\
Survival at unit shelving efficiency & $n_{\rm bleach}/n_{\rm init}$ & about 49 cycles, \SI{0.25}{ms} \\
$N$ for one action potential, measured device & Eq.~\eqref{eq:etaf} & \num{3.3e15} \\
$N$ for one action potential, projected readout & Eq.~\eqref{eq:etaf}, $R=2.5\times10^5$ & \num{1.3e10} \\
$N$ for one action potential, photostability floor, \SI{1}{s} record & Eq.~\eqref{eq:etaV_bleach_supp} & \num{3.0e6} (\num{6.5e7} to \num{2.3e5} over the range) \\
$N$ for one action potential, lifetime-limited line, \SI{1}{s} record & Eq.~\eqref{eq:ramsey_supp} & \num{4.1e3} \\
Single-shot resolution of one molecule in a \SI{1}{ms} event & Eq.~\eqref{eq:dv1_supp} & \SI{1.8}{V} \\
Pixel side for one action potential in one snapshot & Eq.~\eqref{eq:pixel_supp} & \SI{0.546}{\micro m} \\
Pixel side for \SI{1}{mV} in one snapshot & Eq.~\eqref{eq:pixel_supp} & \SI{18.2}{\micro m} \\
Recording time of a \SI{5}{\micro m} pixel at single-AP sensitivity & Eq.~\eqref{eq:trec_supp} & \SI{84}{ms} \\
Recording time of a \SI{20}{\micro m} pixel at single-AP sensitivity & Eq.~\eqref{eq:trec_supp} & \SI{1.3}{s} \\
Linewidth-equivalent dephasing time & $1/(\pi\Delta\nu)$ & \SI{4.8}{ns} \\
Extrapolated $T_1$ at \SI{293}{K} and lifetime-limited width & Sec.~\ref{sec:ramsey_supp} & \SI{0.11}{\micro s}, \SI{1.4}{MHz} \\
Apparent voltage from \SI{1}{mK} with NV-like $dD/dT$ & Sec.~\ref{sec:syst_supp} & \SI{2.1}{\micro V} \\
First zero of the field echo ($\mathcal{E}_0=\SI{10}{\VpMuM}$) & Eq.~\eqref{eq:lefe_supp} & $\tau_E=\SI{0.36}{\micro s}$ \\
\end{tabular}
\end{ruledtabular}
\end{table}

\begingroup
\makeatletter
\def\bibnumfmt#1{[S#1]}%
\let\label\@gobble
%\section*{References for the Supplementary Material}
\section*{References}
\IfFileExists{supplement_references.tex}{%apsrev4-2.bst 2019-01-14 (MD) hand-edited version of apsrev4-1.bst
}{\typeout{No supplement reference list yet.}}
\endgroup
%%% END SUPPLEMENTARY MATERIAL

\end{document}